\documentclass[10pt,twocolumn]{article}

\usepackage[letterpaper,top=0.72in,bottom=0.78in,left=0.65in,right=0.65in,columnsep=0.24in]{geometry}
\usepackage[T1]{fontenc}
\usepackage[utf8]{inputenc}
\usepackage[tt=false,type1=true]{libertine}
\usepackage[varqu]{zi4}
\usepackage{amsmath,amsthm}
\usepackage[libertine]{newtxmath}
\usepackage{microtype}
\usepackage[numbers,sort&compress]{natbib}
\usepackage{booktabs}
\usepackage{array}
\usepackage{graphicx}
\usepackage{needspace}
\usepackage{caption}
\usepackage{algorithm}
\usepackage{algorithmic}
\usepackage{xcolor}
\usepackage[colorlinks=true,linkcolor=blue!55!black,citecolor=blue!55!black,urlcolor=blue!55!black]{hyperref}

\theoremstyle{plain}
\newtheorem{theorem}{Theorem}
\newtheorem{lemma}[theorem]{Lemma}
\newtheorem{proposition}[theorem]{Proposition}

\newtheorem{definition}{Definition}
\theoremstyle{remark}
\newtheorem{remark}{Remark}
\newtheorem{example}{Example}
\theoremstyle{plain}

\newcommand{\E}{\mathbb{E}}
\newcommand{\SW}{\mathrm{SW}}
\newcommand{\OPT}{\mathrm{OPT}}
\newcommand{\ESV}{\mathrm{ESV}}
\newcommand{\eps}{\varepsilon}
\newcommand{\prem}{\eta}
\DeclareMathOperator*{\argmax}{arg\,max}

\graphicspath{{fig/}}
\title{\texorpdfstring{\textbf{The Welfare-Stability Equilibrium:\\Escaping the Prisoner's Dilemma via Individual Subsidies}}{The Welfare-Stability Equilibrium: Escaping the Prisoner's Dilemma via Individual Subsidies}}

\author{Huaiguang Cai\\[1pt]\small\texttt{caihuaiguang@gmail.com}}

\date{}

\begin{document}

\twocolumn[
\begin{@twocolumnfalse}
\maketitle
\vspace{-1.2em}
\begin{abstract}
\noindent In the Prisoner's Dilemma, rational agents converge to mutual
defection even though cooperation benefits everyone. We introduce a
new solution concept, the \emph{Welfare-Stability Equilibrium} (WSE):
a coordinator commits to a public rule that pays conditional subsidies
to offset players' unilateral deviation gains. Under this rule,
complying with any recommended or independently chosen strategy
profile becomes each player's best response. A single parameter
$\alpha\ge1$, the empirically measured marginal cost of public funds
(MCPF), trades a profile's welfare gain against the subsidy needed to
sustain it. We develop a basic theory of WSE: a WSE exists for every
finite game; a Nash equilibrium is a WSE exactly when the MCPF meets
or exceeds a profile-dependent threshold; and a WSE is a Nash
equilibrium of the induced exact potential game. Exploiting that
structure, our BlockAscent algorithm finds an $\eps$-WSE from any
initialization in polynomial time, and from a Nash start it never
regresses in welfare. Unlike the search for an approximate Nash
equilibrium, which is PPAD-complete, an approximate WSE is an
approximate block-coordinate maximum, found by simple coordinate
ascent. We demonstrate WSE on the Braess paradox, a two-player matrix
game, and smart-grid demand response, tracing BlockAscent's
computation and the welfare gains over Nash.

\end{abstract}
\vspace{1.4em}
\end{@twocolumnfalse}
]

\section{Introduction}
\label{sec:intro}

\begin{figure*}[t]
\centering
\includegraphics[width=0.88\textwidth]{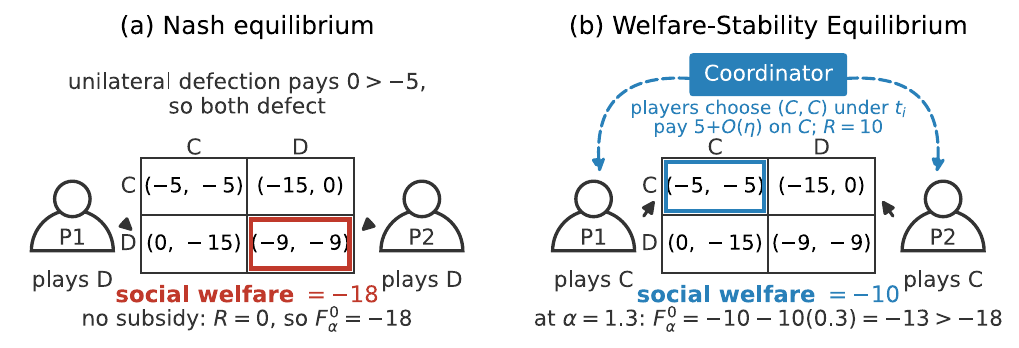}
\caption{The two regimes in the Prisoner's Dilemma.
(a) At the Nash equilibrium, defection is each player's best response and
welfare is $-18$. (b) A coordinator commits publicly to a conditional
subsidy rule $t_i$: under this rule, players choose $(C,C)$, comply with
their realized actions, and receive deviation-gain transfers of $5$ each
(minimal stabilizing subsidy $R{=}10$, plus an arbitrarily small
compliance bonus $O(\prem)$); baseline net social value
$F_\alpha^0{=}\SW{-}(\alpha{-}1)R$ rises from $-18$ to $-13$ at
$\alpha{=}1.3$ (matching $F_\alpha$ as $\prem{\to}0^+$), so subsidizing
cooperation pays off (Section~\ref{sec:framework}).}
\label{fig:pd_roles}
\end{figure*}

In the Prisoner's Dilemma, mutual cooperation yields payoffs $(-5,-5)$
and welfare $-10$, whereas mutual defection yields $(-9,-9)$ and welfare
$-18$. Yet unilateral defection improves a cooperator's payoff from $-5$
to $0$, while a cooperator facing a defector receives $-15$, so rational
agents converge to mutual defection and lose $8$ units of welfare.
This tension between individual stability and social welfare recurs in
settings such as arms races, climate agreements, and public-goods
provision. Figure~\ref{fig:pd_roles} contrasts the two regimes.

Nash equilibrium (NE) remains the default baseline for good reason:
every finite game admits a mixed NE, and the notion is stable against
unilateral deviations. Yet stability in the underlying game need not
align with social welfare, as the dilemma above illustrates. We study
complete-information environments in which payoffs are publicly known
and a coordinator (such as a utility operator, transit agency, or digital
platform) can commit to verifiable transfers, yet lacks authority to
levy coercive fines. Concrete examples include voluntary smart-grid
demand-response rebates, traffic-shift vouchers, and platform compliance
credits (contrasted with fines and taxes in Appendix~\ref{app:related_ext}).
The motivating question is:

\begin{center}
\emph{Can a public conditional subsidy rule induce autonomous players
to escape the dilemma of their own accord?}
\end{center}

Existing equilibrium concepts address related but different questions.
A correlated equilibrium (CE) \citep{aumann1974}
and a coarse correlated equilibrium (CCE) \citep{hannan1957} can both
be implemented by a mediator that samples a
\emph{joint} action profile and privately recommends each component. A CE
requires obedience to be optimal conditional on the recommendation,
allowing deviations that depend on the recommendation. A CCE imposes the
weaker ex-ante condition that no action chosen independently of the
recommendation yields higher expected payoff. Like NE, both are equilibrium
notions defined by incentive constraints in the unmodified game, not
welfare maximization.
VCG-style mechanisms \citep{groves1973} also
maximize social welfare, but target private-value elicitation in
quasilinear allocation settings. Pigouvian subsidies \citep{pigou1920}
instead price external harms created for other agents, while
$k$-implementation \citep{monderert2004} subsidizes a prespecified
pure target profile. None of these
prices endogenous target selection along the welfare--stability
trade-off within Nash's independent unilateral-deviation framework
without coercive penalties.

We propose a different route: a \emph{conditional subsidy protocol}.
Fixing $\alpha\ge 1$ and a small compliance bonus scale $\prem>0$
satisfying $n\prem(\alpha-1)<1$, the coordinator publicly commits to a
conditional transfer rule that pays each player its unilateral deviation
gain plus a small positive bonus tied to baseline net social value
whenever its executed action matches its realized draw (defined
explicitly in Section~\ref{sec:framework}).
A product mixed-strategy profile $x=(x_1,\ldots,x_n)\in\mathcal{X}$ is
then selected, either announced by the coordinator (for instance, via
BlockAscent) or chosen independently by the players themselves.
Independent private draws $r_i\sim x_i$ are realized, players act
simultaneously, and the coordinator verifies each executed action and
pays the promised transfer. The coordinator evaluates any profile $x$
by its \emph{net social value}: raising each dollar of the total
expected subsidy $S(x)$ costs society $\alpha$ (the marginal cost of
public funds, MCPF), of which $(\alpha-1)$ is real deadweight loss under
equal welfare weights, yielding
\begin{equation}
  F_\alpha(x) \;=\; \SW(x) - (\alpha-1)\,S(x), \quad \alpha \geq 1,
  \label{eq:Fa}
\end{equation}
where $\SW(x)$ is expected social welfare and $S(x)$ is the total
expected subsidy paid under the committed transfer rule: the minimal
stabilizing subsidy $R(x)$ offsetting players' unilateral deviation gains
plus the $O(\prem)$ compliance bonus (Section~\ref{sec:framework}).

A \emph{Welfare-Stability Equilibrium} (WSE) is a block-coordinate maximum of
$F_\alpha$: a profile at which no unilateral strategy change raises
$F_\alpha$. Under the coordinator's committed transfer rule, compliance
with realized draws is a strict Bayesian Nash best response for every
profile $x$, and strategy selection over $\mathcal{X}$ becomes an exact
potential game whose potential is a positive affine rescaling of
$F_\alpha$, so a WSE is literally a pure-strategy Nash equilibrium of
that induced potential game.
Like NE, a WSE is a pointwise stability notion rather than a global optimum,
and a game can have many WSEs at different welfare levels; when
we refer to the \emph{global WSE}, we mean a profile maximizing
$F_\alpha$ globally.

\needspace{4\baselineskip}
\paragraph{Contributions.}
\begin{enumerate}

\item \textbf{WSE and conditional subsidy protocol.}
  We introduce the Welfare-Stability Equilibrium over Nash's product
  mixed space $\mathcal{X}=\prod_i\Delta(A_i)$ together with a public
  conditional subsidy protocol compatible with both centralized target
  selection and decentralized autonomous strategy choice. Under this
  rule, compliance is a strict Bayesian Nash equilibrium for every
  profile, and strategy selection forms an exact potential game whose
  pure Nash equilibria coincide with WSEs for every valid bonus scale
  $\prem>0$ ($n\prem(\alpha-1)<1$).
  A WSE exists for every finite game, and an NE is a WSE iff $\alpha$
  meets a profile-dependent threshold.

\item \textbf{BlockAscent and complexity.}
  Block concavity of $F_\alpha$ yields a compact coordinate LP and our
  BlockAscent algorithm, which computes a local $\eps$-WSE in
  $O(n^2/\eps)$ LPs under normalized payoffs and fixed $\alpha$,
  and never regresses in welfare from a Nash start. We map the
  complexity of all WSE tasks across both explicit payoff tables and
  succinct encodings (Table~\ref{tab:complexity_full} and
  Section~\ref{sec:complexity}), delineating exact local mixed WSE
  (in CLS at $n{=}2$ and in FIXP at fixed $n{\ge}3$ for explicit tables; CLS-hard
  for every fixed rational $\alpha{\ge}1$ under succinct inputs), pure WSE
  (PLS-complete for succinct inputs), and global optimization (in NP at $n{=}2$,
  PPAD/FIXP-hard for explicit fixed $n{\ge}3/4$, and NP-hard for succinct inputs).

\item \textbf{Illustrative case studies.}
  Three case studies instantiate the trade-off across distinct regimes:
  the Braess paradox, where many players route through a network; a
  two-player $3\times3$ game in which no pure profile is a WSE at $\alpha{=}2$, only
  mixed updates reach the coordinate optimum, and WSE contrasts sharply
  with fines, flat bonuses, and Pigouvian transfers; and demand
  response, where actions are continuous and the number of users scales
  to $100$.

\end{enumerate}

\section{Related Work}
\label{sec:related}

\emph{Computational barriers.}
Nash equilibrium exists in every finite game \citep{nash1950}, but
computing one is PPAD-complete in multi-player and two-player general-sum
games \citep{daskalakis2006,daskalakis2009,chen2006}; for $n \geq 3$
players, exact computation is FIXP-complete \citep{etessami2010}. Even the
approximate two-player problem is hard: computing an $\eps$-NE is
PPAD-complete for inverse-polynomial $\eps$
\citep{chenDengTeng2006}. No-regret learning reaches a CCE
\citep{hannan1957} and a CE \citep{hart2000}; the
welfare-maximizing CE/CCE problem is polynomial-time computable for
an explicit payoff table \citep{gilboazemel1989,papadimitriou2008}
and can be NP-hard under succinct descriptions
\citep{barmanligett2015}. In contrast, the local $\eps$-WSE is
efficiently computable in the standard normalized regime (payoffs in
$[0,1]$, fixed $\alpha$).

\emph{Classical non-subsidy and pricing baselines.}
An altruistic equilibrium \citep{caragiannis2010,chen2014} modifies
each player's objective by incorporating others' payoffs, while Berge
equilibrium \citep{berge1957,zhukovskii1985} assumes that the
other players jointly choose actions to maximize that player's
payoff. WSE instead preserves the original game payoffs and uses
conditional subsidies to align incentives under a chosen profile.
Pigouvian subsidies \citep{pigou1920} and VCG mechanisms
\citep{groves1973} address complementary settings: Pigouvian pricing
requires estimating external harms and often relies on taxes or
corrective surcharges, whereas VCG elicits private valuations in
allocation environments. WSE complements both in complete-information,
non-punitive settings where an operator prices individual compliance
costs through $F_\alpha$. Finally, CE and CCE permit correlated
distributions over joint actions, subject to their respective
incentive constraints, whereas WSE optimizes over independent product
strategies and uses conditional subsidies to support the selected
profile. (See Appendix~\ref{app:related_ext} for explicit analytical
comparisons.)

\emph{Transfer- and subsidy-based stabilization.}
A closer line of work directly studies monetary transfers that stabilize
target behavior. In classical $k$-implementation \citep{monderert2004},
a coordinator designs nonnegative transfers conditioned on realized actions
to implement a prespecified target outcome at minimum cost, and
\citet{polevoy2022} study cheap, individually rational adjustments toward
targeted behavior. WSE pairs this conditional transfer primitive with
endogenous target selection, optimizing $F_\alpha$ over product mixed
strategies (see the \emph{$k$-implementation} paragraph in
Appendix~\ref{app:related_ext}). Several recent papers examine related
budgeted or peer-to-peer notions. \citet{bilo2026} introduce the
$\mu$-subsidized equilibrium ($\mu$-SubEq), which consists of pure
strategy profiles whose subsidy requirement for stabilization is at
most $\mu$ times the optimal social value. Their question is
therefore whether a given pure profile can be stabilized within a
prespecified subsidy budget, with existence, efficiency, and
complexity results for specific game classes. WSE takes a different
approach: it incorporates the subsidy into the coordinator's
objective $F_\alpha$ and optimizes it over the product
mixed-strategy space, allowing the target profile to be selected by
the optimization itself rather than tested against a fixed budget.
At $\alpha{=}2$, the baseline objective $F_2^0$ coincides with
their extended social value on pure profiles (with $F_2\to\ESV$ as
$\prem\to 0^+$; Appendix~\ref{app:related_ext}); we view this as a
connection, not a novelty claim. WSE further extends the optimization to mixed
strategies, where block concavity yields an exact coordinate LP and
a polynomial-time local guarantee (Sections~\ref{sec:algo}
and~\ref{sec:complexity}), whereas the pure-strategy problem is
PLS-complete (Theorem~\ref{thm:pls}); \citet{bilo2026} themselves
identify stabilizing mixed-strategy profiles as a direction for
future work. In utility-sharing games, \citet{bilo2026tcs} analyze
bounded subsidy budgets and their effect on the price of anarchy.
\citet{liu2026} introduce MASE, which minimizes the maximum average
gain from coalitional deviations over correlated strategies,
whereas WSE considers unilateral deviations and independent product
strategies. Finally, \citet{liu2026transfers} introduce SETE, in
which budget-balanced peer-to-peer transfers sustain prescribed
strategies; WSE instead relies on an external coordinator's conditional
subsidy budget. Appendix~\ref{app:related_ext} provides further comparisons.

\section{Framework}
\label{sec:framework}

\begin{figure*}[t]
\centering
\includegraphics[width=\textwidth]{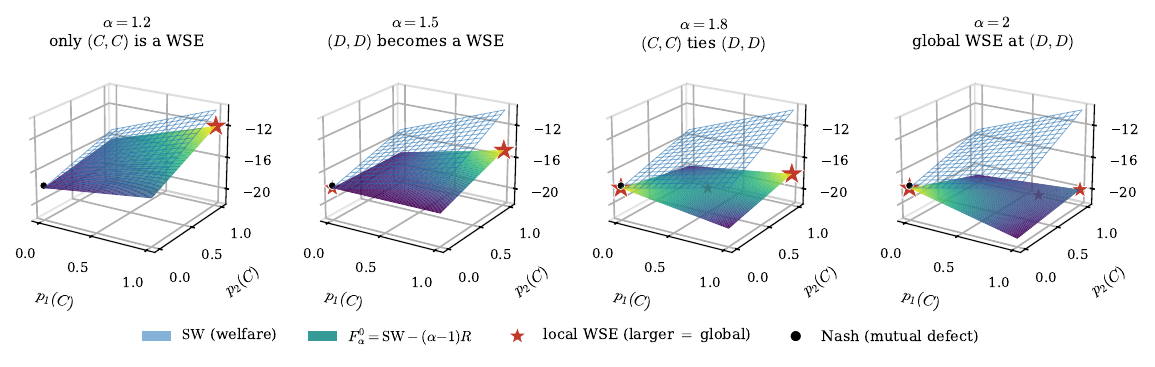}
\caption{Baseline net social value $F_\alpha^0$ over the mixed-strategy
square $p_1,p_2\in[0,1]^2$ ($C$=cooperate, $D$=defect). The surface is
$F_\alpha^0$, the wireframe above it $\SW$; their vertical gap is
$(\alpha{-}1)R$, the deadweight loss from funding the minimal stabilizing
subsidy $R$. Because $F_\alpha$ is a strictly positive affine
transformation of $F_\alpha^0$ for every valid $\prem$
($n\prem(\alpha{-}1)<1$), both share the exact same WSEs (red stars;
larger star(s) mark the global WSE(s)) and Nash profile $(D,D)$ (black dot).}
\label{fig:wse_motivation}
\end{figure*}

\subsection{Preliminaries}

A finite $n$-player normal-form game $G = ([n], \{A_i\}, \{u_i\})$
has player set $[n] := \{1,\ldots,n\}$, action sets $A_i$ with
$|A_i| \leq m$, joint action space $A := \prod_i A_i$ of size
$M = \prod_i |A_i|$, and
utilities $u_i: A \to \mathbb{R}$, extended to mixed profiles by
expectation. Players randomize independently without an external
correlating device, so the strategy space is $\mathcal{X} = \prod_i
\Delta(A_i)$ (a product of simplices); $\E_x[\cdot]$ denotes
expectation under $\prod_i x_i$. Social welfare is
$\SW(x) = \E_x[\sum_i u_i(a)]$. Player $i$'s best-response value is the
scalar expected payoff
$BR_i(x_{-i}) = \max_{a_i' \in A_i} \E_{x_{-i}}[u_i(a_i',x_{-i})]$,
with total $B(x)=\sum_i BR_i(x_{-i})$. Let $NE(G)$ denote the Nash
equilibria of $G$, namely those profiles $x_{NE}\in\mathcal{X}$ with
$u_i(x_{NE})=BR_i(x_{-i,NE})$ for all $i$; every finite game admits
such a mixed equilibrium \citep{nash1950}. We define the
\emph{minimal stabilizing subsidy} (total exploitability) at profile
$x$ by
\begin{equation}\label{eq:R}
R(x) \;:=\; B(x) - \SW(x) \;=\; \sum_{i=1}^n \bigl(BR_i(x_{-i}) - u_i(x)\bigr) \;\ge\; 0,
\end{equation}
which vanishes identically at Nash equilibria ($R(x_{NE})=0$), and on
pure profiles coincides with the minimum $k$-implementation cost
\citep{monderert2004} (Appendix~\ref{app:related_ext}). For $\alpha\ge 1$,
we define the \emph{baseline ($\prem{=}0$) net social value} by
\begin{equation}\label{eq:Fa0}
F_\alpha^0(x) \;:=\; \SW(x) - (\alpha-1)\,R(x) \;=\; \alpha\,\SW(x) - (\alpha-1)\,B(x).
\end{equation}
Given publicly computable payoff bounds
$\underline{u}_i \le u_i(a) \le \overline{u}_i$ for every player~$i$ and
profile $a\in A$ (taking the tight bounds
$\underline{u}_i=\min_{a\in A}u_i(a)$ and
$\overline{u}_i=\max_{a\in A}u_i(a)$ for explicit payoff tables, or
polynomial-bit bounds such as $\pm U_{\max}$ under succinct or continuous
descriptions), define the baseline shift constant
\begin{equation}\label{eq:C_shift}
C_\alpha \;:=\; (\alpha-1)\sum_{i=1}^n \overline{u}_i \;-\; \alpha\sum_{i=1}^n \underline{u}_i.
\end{equation}
Because $\SW(x)\ge\sum_{i=1}^n\underline{u}_i$ and
$B(x)\le\sum_{i=1}^n\overline{u}_i$ on $\mathcal{X}$,
equation~\eqref{eq:Fa0} immediately gives
$F_\alpha^0(x)+C_\alpha \ge 0$ for every $x\in\mathcal{X}$
(under $|u_i(a)|\le U_{\max}$, the uniform bound gives
$C_\alpha=(2\alpha-1)nU_{\max}$; $C_\alpha$ itself need not be
nonnegative when payoffs are large and positive).

\subsection{The conditional subsidy protocol and objective}

We specify a public conditional subsidy protocol that supports any
chosen mixed profile $x\in\mathcal{X}$, whether announced by a central
coordinator (for instance, via BlockAscent) or selected autonomously
by the players themselves:
\begin{enumerate}
\item \emph{Rule commitment.} Fixing $\alpha\ge 1$, the shift constant
  $C_\alpha$ in~\eqref{eq:C_shift}, and a compliance bonus scale
  $\prem>0$ satisfying $n\prem(\alpha-1)<1$ (i.e.\ $0<\prem<\frac{1}{n(\alpha-1)}$
  for $\alpha>1$, and any $\prem>0$ for $\alpha=1$), the coordinator
  publicly commits to the payment rule
  \begin{equation}\label{eq:subsidy_protocol}
  \begin{aligned}
  t_i(r_i,a_i;x) = \mathbf{1}\{a_i=r_i\}\Bigl[&BR_i(x_{-i})-u_i(r_i,x_{-i})\\
  &+\prem\bigl(F_\alpha^0(x)+C_\alpha+1\bigr)\Bigr].
  \end{aligned}
  \end{equation}
\item \emph{Profile selection.} A product mixed-strategy profile
  $x=(x_1,\ldots,x_n)\in\mathcal{X}$ is determined under the public
  rule~\eqref{eq:subsidy_protocol}, either computed and announced by
  the coordinator or chosen independently by the players.
\item \emph{Private draws, execution, and verification.} Independent
  action draws $r_i\sim x_i$ are generated privately for each player $i$
  (e.g., via an independent audited randomizer), players act
  simultaneously choosing $a_i\in A_i$, and the coordinator verifies
  $a_i$ and pays $t_i(r_i,a_i;x)$ on top of $u_i(a)$.
\end{enumerate}

Since $F_\alpha^0(x)+C_\alpha\ge 0$ by~\eqref{eq:C_shift}, every
compliant transfer in~\eqref{eq:subsidy_protocol} satisfies
$t_i(r_i,r_i;x)\ge\prem>0$ ex post. When all players comply with
their draws ($a_i=r_i$ for every $i$), player~$i$'s expected transfer is
$BR_i(x_{-i})-u_i(x)+\prem(F_\alpha^0(x)+C_\alpha+1)$, so the \emph{total
expected subsidy} paid across all $n$ players is
\begin{equation}\label{eq:S}
\begin{aligned}
S(x) &\;:=\; \sum_{i=1}^n \E_{r_i\sim x_i}\bigl[t_i(r_i,r_i;x)\bigr]\\
&\;=\; R(x) + n\prem\bigl(F_\alpha^0(x)+C_\alpha+1\bigr),
\end{aligned}
\end{equation}
which approaches the minimal stabilizing subsidy $R(x)$ as $\prem\to 0^+$.
Charging the MCPF deadweight loss $(\alpha-1)$ on the full expected
transfer $S(x)$ formally defines the coordinator's \emph{net social
value}~\eqref{eq:Fa}, which reduces algebraically to
\begin{equation}\label{eq:Fa_affine}
\begin{aligned}
F_\alpha(x) &\;:=\; \SW(x) - (\alpha-1)\,S(x)\\
&\;=\; \bigl(1 - n\prem(\alpha-1)\bigr)\,F_\alpha^0(x)\\
&\qquad - n\prem(\alpha-1)(C_\alpha+1).
\end{aligned}
\end{equation}
Because $1-n\prem(\alpha-1)>0$ for every valid bonus scale $\prem$ (and
$F_1(x)=F_1^0(x)=\SW(x)$ identically for every $\prem>0$ at $\alpha{=}1$),
$F_\alpha(x)$ is a strictly positive affine transformation of
$F_\alpha^0(x)$. Consequently, $F_\alpha$ and $F_\alpha^0$ share the
exact same WSE set, all coordinate and global maxima, and all Nash--WSE
thresholds, completely independent of $\prem$ and $C_\alpha$, while
$S(x)\to R(x)$ and $F_\alpha(x)\to F_\alpha^0(x)$ uniformly on
$\mathcal{X}$ as $\prem\to 0^+$ (Appendix~\ref{app:mixed_impl}).

Both additive components of \eqref{eq:subsidy_protocol} are essential.
Removing $BR_i(x_{-i})-u_i(r_i,x_{-i})$ leaves a player drawn a strictly
suboptimal action $r_i$ with an incentive to deviate to a best response
unless $\prem$ is made large. Conversely, removing the bonus
$\prem(F_\alpha^0(x)+C_\alpha+1)$ leaves compliance only weakly optimal and
collapses expected payoffs over $\mathcal{X}$ to $BR_i(x_{-i})$, which
is independent of player~$i$'s own strategy $x_i$ and supplies no
incentive to optimize $F_\alpha$. With both terms present, compliance
becomes a strict Bayesian Nash best response, while strategy selection
over $\mathcal{X}$ yields expected payoffs
$U_i(x)=BR_i(x_{-i})+\prem(F_\alpha^0(x)+C_\alpha+1)$ (Section~\ref{sec:wse}).

\paragraph{Redistribution accounting and MCPF calibration.}
With $\alpha\ge 1$ denoting the MCPF, raising each dollar of public
funds costs society $\alpha$, whereas returning that dollar directly to
players restores $1$ under equal welfare weights ($\lambda_T=\lambda_R=1$),
leaving net deadweight loss $(\alpha-1)S(x)$ and net social value
$F_\alpha(x)=\SW(x)-(\alpha-1)S(x)$. More generally, if a dollar of
distortionary revenue costs society $\alpha\lambda_T$ while a dollar
received by players carries social weight $\lambda_R$, the net social
value simply replaces $(\alpha-1)$ by $(\alpha\lambda_T-\lambda_R)$.
Empirical public-finance estimates typically place $\alpha$ in the band
$\alpha\approx1.1$--$1.5$: about $1.1$ for labor-income taxes
\citep{browning1976}, up to $1.5$ and above across tax instruments and
countries \citep{ballard1992,dahlby2008,figari2018}. Developing-economy
estimates fall in the same range, averaging $1.2$ across 38 African
countries, $1.1$ with the cheapest instrument \citep{aurioltwarlters2012}.
At $\alpha{=}1$ the objective \eqref{eq:Fa_affine} equals $\SW(x)$
identically: a block-coordinate maximum is a profile whose
welfare no single player can raise by deviating. As $\alpha\to\infty$
(taking any valid $\prem$ with $n\prem(\alpha-1)<1$ at each $\alpha$),
the subsidy penalty dominates and global WSEs approach the
welfare-maximal Nash equilibrium (Appendix~\ref{app:alpha_limit}).
Two structural extensions, heterogeneous concave utility of money and
the $\alpha<1$ regime, are analyzed in
Appendices~\ref{app:concave_money} and~\ref{app:alpha_lt1}.

\paragraph{Implementation scope and requirements.}
The protocol requires two operational conditions: independent private
draws $r_i\sim x_i$ (so that $r_i$ reveals no information about $r_{-i}$
beyond the profile $x$) and ex-post verifiability of $a_i=r_i$ (e.g.,
via smart-meter loads, route logs, or platform action receipts). By
construction, randomization occurs independently over
$\mathcal{X}=\prod_i\Delta(A_i)$ without an external correlating
mediator; moreover, when players choose $x$ autonomously under the
committed rule, their aligned incentives coincide with the
coordinator's local optimality criterion (Section~\ref{sec:wse}).
As with subsidized implementation generally, compliance is achieved in
the sense of \emph{equilibrium implementation} rather than
dominant-strategy implementation (Appendix~\ref{app:mixed_impl}). In the
Prisoner's Dilemma, committing to \eqref{eq:subsidy_protocol} and
selecting $(C,C)$ makes compliance a strict Bayesian Nash equilibrium,
while joint defection remains a coexisting execution equilibrium: if
both players defect against their cooperation draws, neither receives
a transfer, and a player who complies with $C$ while the opponent
defects earns $-15+5+\prem(F_\alpha^0+C_\alpha+1)<-9$ for small $\prem$.
\phantomsection\label{par:subsidy_premium}%
Thus, the rule stabilizes compliance as a strict equilibrium without
eliminating defection by force.

\section{The Welfare-Stability Equilibrium}
\label{sec:wse}

\subsection{Equilibrium analysis of the conditional subsidy protocol}

We analyze the protocol backward from action execution to strategy
selection. Under any selected profile $x\in\mathcal{X}$, compliance with
the realized draw is a strict Bayesian Nash equilibrium.

\begin{lemma}[Compliance equilibrium]\label{lem:compliance}
Fix any $\alpha\ge 1$, $\prem>0$, and profile $x\in\mathcal{X}$.
Under rule~\eqref{eq:subsidy_protocol}, if every player $j\neq i$ follows
its private draw ($a_j=r_j\sim x_j$), then obeying $r_i$ gives player~$i$
expected payoff $BR_i(x_{-i})+\prem(F_\alpha^0(x)+C_\alpha+1)$, whereas
choosing any action $a_i\neq r_i$ loses the transfer and yields at most
$BR_i(x_{-i})$. Compliance ($a_i=r_i$) is therefore a strict Bayesian
Nash equilibrium with advantage $\prem(F_\alpha^0(x)+C_\alpha+1)\ge\prem>0$.
\end{lemma}

Anticipating compliance in execution, each player~$i$ evaluates any
mixed-strategy profile $x\in\mathcal{X}$ by the induced expected payoff
\begin{equation}\label{eq:induced_payoff}
U_i(x) \;:=\; BR_i(x_{-i}) + \prem\bigl(F_\alpha^0(x)+C_\alpha+1\bigr).
\end{equation}
Notice that $BR_i(x_{-i})$ is independent of $i$'s own strategy $x_i$, so
for every valid bonus scale $\prem>0$ satisfying $n\prem(\alpha-1)<1$ and
every $x_i'\in\Delta(A_i)$,~\eqref{eq:Fa_affine} yields
\begin{equation*}
\begin{aligned}
&U_i(x_i',x_{-i})-U_i(x_i,x_{-i})\\
&\quad=\; \prem\bigl[F_\alpha^0(x_i',x_{-i})-F_\alpha^0(x_i,x_{-i})\bigr]\\
&\quad=\; \frac{\prem}{1-n\prem(\alpha-1)}\bigl[F_\alpha(x_i',x_{-i})-F_\alpha(x_i,x_{-i})\bigr].
\end{aligned}
\end{equation*}
Thus strategy selection over $\mathcal{X}$ is an \emph{exact potential
game} $([n],\{\Delta(A_i)\},\{U_i\})$ with potential $\prem F_\alpha^0$
(equivalently $\frac{\prem}{1-n\prem(\alpha-1)}F_\alpha$ up to an
additive constant) \citep{monderer1996}.

\begin{definition}[Welfare-Stability Equilibrium, WSE]\label{def:wse}
Fixing $\alpha\ge 1$ and any valid bonus scale $\prem>0$ satisfying
$n\prem(\alpha-1)<1$, a profile $\hat{x} \in \mathcal{X}$ is a
\emph{Welfare-Stability Equilibrium} (WSE) if no single player can raise
$F_\alpha$ by changing only its own strategy: for every player $i$ and
every $x_i' \in \Delta(A_i)$,
\begin{equation}
  F_\alpha(x_i', \hat{x}_{-i}) \leq F_\alpha(\hat{x}).
  \label{eq:wse}
\end{equation}
We write $WSE_\alpha(G)$ for the set of WSEs of $G$ at parameter $\alpha$.
Relaxing \eqref{eq:wse} to $F_\alpha(x_i', \hat{x}_{-i}) \leq
F_\alpha(\hat{x})+\eps$ for all $i$ and $x_i'$ defines an
\emph{$\eps$-WSE}; the WSE is the case $\eps{=}0$.
\end{definition}
\noindent Because $F_\alpha$ is a strictly positive affine transformation
of $F_\alpha^0$ with slope $1-n\prem(\alpha-1)>0$ by~\eqref{eq:Fa_affine},
a WSE is a local notion and the exact set $WSE_\alpha(G)$ depends only on
$G$ and $\alpha$, independent of $\prem$ and $C_\alpha$ (likewise,
an $\eps$-WSE of $F_\alpha$ is equivalently an
$\bigl(\frac{\eps}{1-n\prem(\alpha-1)}\bigr)$-WSE of $F_\alpha^0$). We
use \emph{global WSE} for a profile maximizing $F_\alpha$ (equivalently
$F_\alpha^0$) over $\mathcal{X}$, and write $\OPT=\max_x\SW(x)$.

\begin{proposition}[Existence of WSE]\label{prop:existence}
For every finite game $G$, every $\alpha \geq 1$, and every $\prem>0$
with $n\prem(\alpha-1)<1$, a WSE exists.
\end{proposition}
\noindent Full proof in Appendix~\ref{app:block}: $F_\alpha$ is
continuous on the compact product space $\mathcal{X}$, so it attains
its maximum, and any global maximizer is a block-coordinate maximum,
hence a WSE. Existence thus needs no fixed-point argument, unlike
Nash existence.

\begin{theorem}[Equivalence with the induced potential game]\label{thm:potential_equiv}
For every finite game $G$, $\alpha\ge 1$, and $\prem > 0$ satisfying
$n\prem(\alpha-1)<1$, the game $([n],\{\Delta(A_i)\},\{U_i\})$ over
$\mathcal{X}=\prod_i\Delta(A_i)$ is an exact potential game with
potential $\prem F_\alpha^0$ (equivalently
$\frac{\prem}{1-n\prem(\alpha-1)}F_\alpha$ up to an additive constant),
and $WSE_\alpha(G)$ coincides with its pure-strategy Nash equilibria.
Likewise, $x$ is an $\eps$-WSE iff it is a
$\bigl(\frac{\prem}{1-n\prem(\alpha-1)}\eps\bigr)$-NE of this potential
game (proof in Appendix~\ref{app:mixed_impl}).
\end{theorem}

\subsection{Nash and the threshold}

Because \eqref{eq:subsidy_protocol} stabilizes any chosen profile, Nash
profiles provide the zero-deviation-gain baseline: when a Nash profile
$x_{NE}$ is already a WSE, stabilizing it requires zero minimal
stabilizing subsidies ($R(x_{NE})=0$, leaving only the $O(\prem)$
compliance bonus in $S(x_{NE})$). For $x_{NE}\in NE(G)$, write
$\SW'=\SW(x_i',x_{-i,NE})$ and $R'=R(x_i',x_{-i,NE})=B(x_i',x_{-i,NE})-\SW'$
for the welfare and minimal stabilizing subsidy after a unilateral deviation
$(i,x_i')$, and $[\cdot]^+{=}\max(\cdot,0)$. Since $R(x_{NE})=0$, $R'$
is the stabilizing subsidy incurred by leaving Nash.

\begin{proposition}[Nash--WSE threshold]\label{prop:ne_sube}
For $x_{NE}\in NE(G)$, the \emph{Nash--WSE threshold}
$\alpha_{\min}(x_{NE})$ is the smallest MCPF (possibly $+\infty$) at
which $x_{NE}$ is a WSE, one plus the supremal
welfare-gain-per-subsidy ratio over all unilateral deviations:
\begin{equation}\label{eq:alpha_ne}
  \alpha_{\min}(x_{NE})
  \;=\; 1+\sup_{i,\,x_i'}\;
        \frac{[\SW'-\SW(x_{NE})]^+}{R'}.
\end{equation}
In particular, for every valid bonus scale $\prem>0$ satisfying
$n\prem(\alpha-1)<1$, $x_{NE}\in WSE_\alpha(G)$ iff
$\alpha\geq\alpha_{\min}(x_{NE})$.
\end{proposition}

\noindent A zero denominator in \eqref{eq:alpha_ne} is read as
$+\infty$ if the numerator is positive and as $0$ otherwise (proof
in Appendix~\ref{app:ne_sube}).

\subsection{The Prisoner's Dilemma}\label{sec:pd}

We revisit the Prisoner's Dilemma of Section~\ref{sec:intro} (payoffs
$(-5,-5)$ at $(C,C)$, $(-9,-9)$ at $(D,D)$, and $(0,-15)$ or $(-15,0)$
off the diagonal) to examine when WSE favors cooperation. Let
$p_i\in[0,1]$ denote player~$i$'s cooperation probability.

Following a draw of $D$ incurs zero deviation gain because $D$ is always
a best response. Switching from a draw of $C$ to $D$ gains $0-(-5)=5$
against $C$ and $-9-(-15)=6$ against $D$; against an opponent cooperating
with probability $p_j$, the deviation gain at $C$ is $5p_j+6(1-p_j)=6-p_j$.
Averaging over player~$i$'s draw $r_i\sim p_i$ gives expected deviation
gain $p_i(6-p_j)$, so summing over both players yields the minimal
stabilizing subsidy
\begin{equation}\label{eq:pd_subsidy}
R(p_1,p_2)
\;=\; p_1(6-p_2)+p_2(6-p_1)
\;=\; 6(p_1+p_2)-2p_1p_2,
\end{equation}
while total expected payouts under rule~\eqref{eq:subsidy_protocol} are
$S(p_1,p_2)=R(p_1,p_2)+2\prem(F_\alpha^0(p_1,p_2)+C_\alpha+1)$, converging
to $R(p_1,p_2)$ as $\prem\to 0^+$.

Relative to $(D,D)$, each off-diagonal outcome raises welfare by $3$,
while $(C,C)$ raises it by $8$:
\begin{equation}\label{eq:pd_sw}
\begin{aligned}
\SW(p_1,p_2)
&=-18+3\bigl[p_1(1-p_2)+(1-p_1)p_2\bigr]
  +8p_1p_2\\
&=-18+3(p_1+p_2)+2p_1p_2.
\end{aligned}
\end{equation}
Substituting \eqref{eq:pd_subsidy} and \eqref{eq:pd_sw} into
\eqref{eq:Fa0} gives the baseline net social value
\begin{equation}\label{eq:pd_falpha}
F_\alpha^0(p_1,p_2)
\;=\; -18+(9-6\alpha)(p_1+p_2)+2\alpha p_1p_2,
\end{equation}
with pure-profile values $F_\alpha^0(C,C)=-10\alpha$,
$F_\alpha^0(D,D)=-18$, and $F_\alpha^0(C,D)=-9-6\alpha$. By~\eqref{eq:Fa_affine},
$F_\alpha$ is a strictly positive affine transformation of $F_\alpha^0$
for every valid bonus scale $\prem>0$ satisfying $2\prem(\alpha-1)<1$, so
all partial-derivative signs, local WSEs, and global WSEs of $F_\alpha$
coincide with those of $F_\alpha^0$ (and $F_\alpha\to F_\alpha^0$ as
$\prem\to 0^+$).

\paragraph{Local WSEs}
Since $F_\alpha^0$ (and hence $F_\alpha$) is affine in each player's
mixing probability, the sign of the partial derivative with respect to
$p_i$ (at fixed $p_j$) matches the sign of $9-6\alpha+2\alpha p_j$. At
$(D,D)$, this coefficient is $9-6\alpha$, so $(D,D)$ is a WSE exactly
when $\alpha\ge1.5$. At $(C,C)$, it is $9-4\alpha$, so $(C,C)$ is a WSE
exactly when $\alpha\le2.25$.
Thus, both pure profiles are WSEs for $1.5\le\alpha\le2.25$.

For $1.5<\alpha<2.25$, there is also a symmetric interior mixed WSE in
which each player cooperates with probability $p=3-\frac{9}{2\alpha}$,
where $F_\alpha^0(p,p)=-18-2\alpha p^2<-18=F_\alpha^0(D,D)$ (and thus
$F_\alpha(p,p)<F_\alpha(D,D)$), so it is never globally optimal (the
smaller star in Figure~\ref{fig:wse_motivation}).

\paragraph{Global WSEs}
By multiaffinity of $F_\alpha^0$ (hence $F_\alpha$), a global maximum is
attained at a pure profile, and off-diagonal profiles never outperform
the better of $(C,C)$ and $(D,D)$. Comparing $F_\alpha^0(C,C)=-10\alpha$
and $F_\alpha^0(D,D)=-18$, the two values cross at $\alpha^*=1.8$:
$(C,C)$ is globally optimal for $\alpha<1.8$, $(D,D)$ for $\alpha>1.8$,
and both tie at $\alpha=1.8$. The thresholds have distinct meanings:
$\alpha=1.5$ marks when $(D,D)$ becomes a WSE; $\alpha^*=1.8$ marks when
the global optimum switches from cooperation to defection; and
$\alpha=2.25$ is the upper threshold for $(C,C)$ being a WSE
($(C,C)$ remains a WSE at $\alpha=2.25$ and ceases to be one for
$\alpha>2.25$).

Since defection strictly dominates cooperation, the unique CE/CCE is the
point mass on $(D,D)$, with welfare $-18$. For $1\le\alpha<1.8$, the
global WSE $(C,C)$ raises welfare by $8$ over this free
correlation-device benchmark (Appendix~\ref{app:related_ext}). Two caveats
remain clear in this benchmark. First, even when $(C,C)$ is selected for
$\alpha<1.8$, action execution achieves equilibrium rather than
dominant-strategy implementation, so $(D,D)$ persists as a second
execution equilibrium if both players defect simultaneously. Second, when $\alpha>1.8$, public
funds are sufficiently costly that the deadweight loss $(\alpha-1)\cdot 10 > 8$
outweighs the cooperation gain, so $(D,D)$ is indeed the coordinator's
optimal choice (requiring zero stabilizing subsidy, $R(D,D)=0$); meanwhile, for
$1.5<\alpha<1.8$, $(D,D)$ is already a local WSE, so BlockAscent
initialized at $(D,D)$ can halt at that inferior equilibrium.

When welfare and stability do not conflict, $\alpha$ creates
no substantive trade-off. In zero-sum games, $\SW\equiv0$;
for $\alpha>1$, $F_\alpha^0=-(\alpha-1)R$ (and hence $F_\alpha$ for
every valid $\prem$) decreases monotonically in $R\ge 0$, so every
Nash equilibrium ($R=0$) is globally optimal. At
$\alpha=1$, $F_1=F_1^0=\SW\equiv 0$ is constant. In common-payoff games,
a welfare-maximizing profile is itself a Nash equilibrium ($R=0$),
so it maximizes $F_\alpha^0$ and hence $F_\alpha$ globally.

\section{Algorithm: BlockAscent}
\label{sec:algo}

BlockAscent performs block-coordinate ascent on $F_\alpha$ over
$\mathcal{X}$: at each step it computes a maximizer of
$F_\alpha(\cdot,x_{-i})$ for one player and accepts the update only when
it improves $F_\alpha$ by more than $\eps$. Each accepted update is strict, so the process cannot cycle. The algorithm stops when no
coordinate improves $F_\alpha$ by more than $\eps$, and the output is
an $\eps$-WSE. The tolerance $\eps$ is purely numerical, distinct from
the compliance bonus scale $\prem$ of the subsidy protocol
(Appendix~\ref{app:block}, Remark~\ref{rem:eps_prem}).

\subsection{The coordinate step}

\begin{lemma}[Block concavity]\label{lem:block}
For any fixed $x_{-i}$, $\alpha\ge 1$, and $\prem>0$ satisfying
$n\prem(\alpha-1)<1$, the map $x_i\mapsto F_\alpha(x_i,x_{-i})$ is
\emph{concave} on $\Delta(A_i)$.
\end{lemma}
\noindent\emph{Sketch.} For fixed $x_{-i}$, $\SW$ is linear in $x_i$,
and $B=\sum_j BR_j$ is convex: $BR_i(x_{-i})$ is constant in $x_i$, and
each $BR_j(x_i,x_{-ij})$ ($j\neq i$) is a pointwise maximum of linear
functions. Hence $R=B-\SW$ is convex and
$F_\alpha^0=\SW-(\alpha-1)R=\alpha\,\SW-(\alpha-1)B$ is concave in $x_i$
for $\alpha\ge 1$; by~\eqref{eq:Fa_affine}, $F_\alpha$ is a positive
affine transformation of $F_\alpha^0$ and therefore concave in $x_i$.
(Full proof in Appendix~\ref{app:block}.) Because the block
objective is concave rather than linear in $x_i$, the coordinate
maximizer need not be a vertex: the step solves the full LP, not a pure
best-response check, which can miss an interior WSE
(Section~\ref{sec:demo3}).

\paragraph{The coordinate LP}
The coordinate step maximizes $x_i\mapsto F_\alpha(x_i,x_{-i})$ over
$\Delta(A_i)$; by~\eqref{eq:Fa_affine}, this has the exact same
maximizers as maximizing the baseline objective $F_\alpha^0(x_i,x_{-i})$.
While the algorithmic template follows classical cyclic
block-coordinate ascent \citep{tseng2001}, our formulation converts the
nonsmooth opponent best-response terms $BR_j(x_i,x_{-ij})$ into exact
epigraph constraints $v_j$ inside a polynomial-size LP (Lemma~\ref{lem:lp},
Appendix~\ref{app:lp}). Writing $c_i(a_i)$ for
$\E_{x_{-i}}[\SW(a_i,x_{-i})]$ and $d_{ij}(a_i,a_j)$ for
$\E_{x_{-ij}}[u_j(a_j,a_i,x_{-ij})]$, the coordinate subproblem is
\begin{equation}\label{eq:lp}
\begin{aligned}
\max_{x_i,\,\{v_j\}}\;
& \alpha\,\textstyle\sum_{a_i} x_i(a_i)\,c_i(a_i)
   -(\alpha{-}1)\!\Bigl[BR_i(x_{-i}) + \textstyle\sum_{j\ne i} v_j\Bigr]\\
\text{s.t.}\;
& v_j \ge \textstyle\sum_{a_i} x_i(a_i)\,d_{ij}(a_i,a_j),
   \;\;\forall j\ne i,\;\forall a_j\in A_j,\\
& x_i\ge 0,\quad \textstyle\sum_{a_i} x_i(a_i) = 1.
\end{aligned}
\end{equation}
At the optimum each $v_j$ equals $BR_j(x_i^*,x_{-ij})$ (for $\alpha>1$;
at $\alpha{=}1$ the $v_j$ are objective-free and may be set tight without
loss), so the optimal
LP value equals $F_\alpha^0(x_i^*,x_{-i})$ directly, capturing both
welfare and opponents' deviation incentives. The improvement in
$F_\alpha$ is then
$\Delta F_i = F_\alpha(x_i^*,x_{-i})-F_\alpha(x)
= (1-n\prem(\alpha-1))\bigl[F_\alpha^0(x_i^*,x_{-i})-F_\alpha^0(x)\bigr]$,
independent of $C_\alpha$.
The LP has $|A_i|+(n-1)$ variables and $\sum_{j\neq i}|A_j|+1$
constraint rows (the nonnegativity bounds on $x_i$ are variable
bounds, not constraint rows), independent of
the joint action count $M=\prod_k |A_k|$.
For $|A_i|=2$, it reduces to a line search. This LP is
specific to finite action sets; for continuous actions, the same
coordinate step is solved by first-order conditions when
$F_\alpha^0(\cdot,x_{-i})$ is concave (Appendix~\ref{app:dr}).

\begin{algorithm}[tb]
\caption{BlockAscent}
\label{alg:lpbca}
\begin{algorithmic}[1]
\REQUIRE Game $G$, $\alpha \geq 1$, valid $\prem>0$ ($n\prem(\alpha-1)<1$), $\eps > 0$,
         initial $x^{(0)} \in \mathcal{X}$
\ENSURE $\eps$-WSE $x$
\REPEAT
  \STATE updated $\leftarrow$ false
  \FOR{$i = 1,\ldots,n$}
    \STATE $x_i^* \leftarrow$ optimal solution of LP~\eqref{eq:lp}
    \STATE $\Delta F_i \leftarrow F_\alpha(x_i^*,x_{-i}) - F_\alpha(x)$
    \IF{$\Delta F_i > \eps$}
      \STATE $x_i \leftarrow x_i^*$;\quad
             updated $\leftarrow$ true;\quad \textbf{break}
    \ENDIF
  \ENDFOR
\UNTIL{updated $=$ false}
\RETURN $x$
\end{algorithmic}
\end{algorithm}

\begin{table*}[tb]
\centering\small
\caption{Equilibrium-computation tasks across solution concepts and WSE
tasks under \emph{explicit} payoff tables and \emph{succinct} encodings
(polynomial-size representations with polynomial-time computable expected
payoffs; Appendix~\ref{app:convergence}). CLS uses binary-encoded $\eps$;
PPAD uses inverse-polynomial $\eps$. BlockAscent addresses only the
local $\eps$-WSE row.}
\label{tab:complexity_full}
\begin{tabular}{@{}p{0.27\textwidth}p{0.17\textwidth}p{0.48\textwidth}@{}}
\toprule
Task (computing $\cdots$) & Input model & Complexity \\
\midrule
a 2-player zero-sum NE & explicit & P \citep{vonneumann1928} \\
a 2-player general-sum NE & explicit & PPAD-complete (exact) \citep{chen2006} \\
a 2-player $\eps$-NE & explicit & PPAD-complete for inverse-polynomial $\eps$ \citep{chenDengTeng2006} \\
an $n\ge 3$-player NE & explicit & FIXP-complete (exact) \citep{etessami2010} \\
a pure NE in a potential game & succinct (congestion) & PLS-complete \citep{fabrikant2004} \\
a mixed NE in a potential game & succinct (congestion) & CLS-complete (${=}\;$PPAD${\cap}$PLS) \citep{babichenko2021,fearnley2022} \\
a CE / CCE & explicit & P \citep{gilboazemel1989} \\
\midrule
a local $\eps$-WSE & explicit or succinct & P, $O(n^2/\eps)$ coordinate LPs, for payoffs in $[0,1]$ and fixed $\alpha$ (Thm.~\ref{thm:conv}); pseudopolynomial in $\alpha$ and payoff values in general \\
a pure WSE & explicit / succinct & P (explicit, enumerate $M$ profiles); PLS-complete for succinct edge-list games for every fixed rational $\alpha\ge1$ (Thm.~\ref{thm:pls}) \\
an exact mixed WSE & explicit & in CLS with poly-bit rational solutions at $n{=}2$ \citep{hollender2024}; in FIXP for fixed $n{\ge}3$ (P at $\alpha{=}1$ for all $n$); hardness open (Thm.~\ref{thm:explicit_local}) \\
an exact mixed WSE & succinct & CLS-hard for every fixed rational $\alpha{\ge}1$ (App.~\ref{app:mixed_cls}); membership open \\
global max of $F_\alpha$ over $\mathcal{X}$ & explicit & P at $\alpha{=}1$; for fixed rational $\alpha{>}1$, in NP and polynomial ($p^{O(q)}$ candidates) for fixed $|A_2|{=}q$ at $n{=}2$ (P vs.\ NP-hard open); PPAD-hard ($1/\mathrm{poly}$) for fixed $n{\ge}3$ and FIXP-hard (exact) for fixed $n{\ge}4$ (Thm.~\ref{thm:explicit_global}) \\
global max of $F_\alpha$ over $\mathcal{X}$ & succinct & NP-hard for every fixed rational $\alpha\ge1$ (Thm.~\ref{thm:np}) \\
\bottomrule
\end{tabular}
\end{table*}

\subsection{Convergence and welfare}

Theorem~\ref{thm:conv} and Proposition~\ref{prop:welfare} are proved
in Appendix~\ref{app:convergence}, which also formalizes succinct game
descriptions and finite-precision coordinate LP arithmetic.

\begin{theorem}[Convergence of BlockAscent]\label{thm:conv}
Given $G$, $\alpha \geq 1$, any rational $\prem>0$ with
$n\prem(\alpha-1)<1$, $\eps>0$, and any start
$x^{(0)}\in\mathcal{X}$, Algorithm~\ref{alg:lpbca} has:
\begin{enumerate}
\item[(a)] every accepted update strictly increases $F_\alpha$, so
  cycling cannot occur, and at termination no coordinate improves
  $F_\alpha$ by more than $\eps$: the output is an $\eps$-WSE.
\item[(b)] Each sweep solves at most $n$ coordinate LPs of size
  $O(\sum_j|A_j|+n)$, each constructible and solvable in polynomial
  time from an explicit payoff table, or from a succinct description
  whose coefficients are polynomial-time computable. When payoffs lie
  in $[0,1]$ and $\alpha$ is a fixed rational, at most
  $\lfloor 2\alpha n/\eps\rfloor$ updates are accepted, for
  $O(n^2/\eps)$ LPs in exact arithmetic; from any rational start the
  polynomial-bit implementation of Appendix~\ref{app:convergence}
  outputs an $\eps$-WSE in total time polynomial in the input size and
  $1/\eps$. For general
  payoffs the same bounds hold with $n/\eps$ replaced by
  $nU_{\max}/\eps$, $U_{\max}:=\max_{i,a}|u_i(a)|$: pseudopolynomial
  in the payoff values.
\end{enumerate}
\end{theorem}

\noindent Every accepted update raises $F_\alpha$ by more than $\eps$.
Since $|\SW|\le nU_{\max}$ and $0\le R\le 2nU_{\max}$, the baseline
$F_\alpha^0=\SW-(\alpha-1)R$ lies in $[-(2\alpha-1)nU_{\max},\,nU_{\max}]$,
a range of $2\alpha nU_{\max}$; by~\eqref{eq:Fa_affine} with
$0<1-n\prem(\alpha-1)\le 1$, the range of $F_\alpha$ is
$(1-n\prem(\alpha-1))\cdot 2\alpha nU_{\max}\le 2\alpha nU_{\max}$.
After each accepted update, the algorithm restarts
the coordinate scan from the first player, so $K$ accepted updates
require at most $K+1$ scans (including the final rejecting scan), or at
most $n(K+1)$ coordinate LPs.

\begin{proposition}[Welfare non-regression]\label{prop:welfare}
If BlockAscent is initialized at any
$x^{(0)}\in\mathcal{X}$ (for any valid $\prem>0$ with
$n\prem(\alpha-1)<1$), the output $\hat{x}$ satisfies
\begin{equation}\label{eq:welfare_bound}
  \SW(\hat{x}) \;\geq\; \SW(x^{(0)})-(\alpha-1)\,R(x^{(0)}).
\end{equation}
In particular, initialization at a Nash equilibrium $x_{NE}$ gives
\begin{equation}\label{eq:welfare_nash}
  \SW(\hat{x}) \;\geq\; \SW(x_{NE}).
\end{equation}
\end{proposition}
\noindent Because $F_\alpha(\hat{x})\ge F_\alpha(x^{(0)})$ is equivalent
to $F_\alpha^0(\hat{x})\ge F_\alpha^0(x^{(0)})$ by~\eqref{eq:Fa_affine},
the bound follows directly from $R(\hat{x})\ge 0$ (and $R(x_{NE})=0$).
Thus, although BlockAscent optimizes $F_\alpha$ rather than welfare
directly, a Nash initialization guarantees that welfare never decreases
for every valid $\prem$.

\begin{remark}[Centralized computation and decentralized execution of BlockAscent]\label{rem:decentralized}
Under the committed rule~\eqref{eq:subsidy_protocol}, strategy
selection over $\mathcal{X}$ is already the exact potential game
$([n],\{\Delta(A_i)\},\{U_i\})$ with potential $\prem F_\alpha^0$
(equivalently $\frac{\prem}{1-n\prem(\alpha-1)}F_\alpha$ up to an
additive constant; Theorem~\ref{thm:potential_equiv}). Consequently,
BlockAscent admits both a centralized and a decentralized reading: a
coordinator can compute and announce an $\eps$-WSE directly via
Algorithm~\ref{alg:lpbca}, or players updating their strategies
sequentially and publicly can each perform a single
$\bigl(\frac{\prem}{1-n\prem(\alpha-1)}\eps\bigr)$-best-response step via
LP~\eqref{eq:lp}, ascending $F_\alpha$ until an $\eps$-WSE is reached.
\end{remark}

\section{Complexity}
\label{sec:complexity}

WSE separates into four computational tasks (a local mixed $\eps$-WSE,
a pure WSE, an exact mixed WSE, and the global maximum of
$F_\alpha$) whose complexity depends sharply on whether the game is
given as an explicit payoff table or a succinct representation
(Table~\ref{tab:complexity_full}).

\paragraph{Local approximate WSE}
Theorem~\ref{thm:conv}(b) computes a local $\eps$-WSE with
$O(n^2/\eps)$ coordinate LPs for payoffs in $[0,1]$ and fixed
$\alpha$; for general payoff magnitudes the bound is
pseudopolynomial in $\alpha$ and $U_{\max}$, with each LP solved in
polynomial time for explicit tables and for succinct encodings whose
expected-payoff coefficients are polynomial-time computable.
This contrasts with Nash computation: for explicit two-player games,
computing an $\eps$-NE remains PPAD-complete for inverse-polynomial
$\eps$ \citep{chenDengTeng2006}, ruling out an FPTAS unless
PPAD${}={}$P. Block concavity of $F_\alpha$ (Lemma~\ref{lem:block})
permits sequential coordinate maximization rather than solving a
simultaneous fixed point.

\paragraph{Pure WSE}
Restricting both strategies and deviations to pure actions yields the
discrete \emph{pure WSE} problem (Appendix~\ref{app:pure}). On an
explicit payoff table of size $M=\prod_i|A_i|$, finding a pure WSE or
even globally maximizing $F_\alpha$ over pure profiles takes polynomial
time by direct enumeration. Under succinct descriptions, by contrast,
Theorem~\ref{thm:pls} shows that computing a pure WSE is PLS-complete
for every fixed rational $\alpha\ge 1$ via reduction from FLIP in
weighted Max-Cut, whereas for numerically specified $\eps$ the
approximate pure problem remains in~P (Remark~\ref{rem:pure_eps}).

\paragraph{Exact mixed WSE}
For succinct games and every fixed rational $\alpha{\ge}1$,
Appendix~\ref{app:mixed_cls} shows that computing an exact (or
binary-encoded $\eps$) mixed WSE is CLS-hard by reduction from mixed
$\eps$-NE in congestion games; membership in CLS under succinct inputs
remains open. For explicit payoff tables, the picture splits by player
count (Theorem~\ref{thm:explicit_local}, proved in
Appendix~\ref{app:explicit_complexity}):

\begin{theorem}[Explicit-table local mixed WSE]\label{thm:explicit_local}
For explicit normal-form games and fixed rational $\alpha\ge 1$:
\begin{enumerate}
\item At $\alpha{=}1$, an exact mixed WSE is in~P for every fixed or
  variable $n$ (a pure welfare maximizer is an exact WSE).
\item For $n{=}2$ players ($|A_1|=p$, $|A_2|=q$), computing an exact
  mixed WSE belongs to CLS, and every instance admits a polynomial-bit
  rational WSE (established via the two-team polymatrix reduction of
  \citet{hollender2024}).
\item For every fixed $n{\ge}3$, computing an exact mixed WSE belongs to
  FIXP.
\end{enumerate}
\end{theorem}
\noindent Whether exact mixed-WSE computation on explicit tables is
hard (for CLS at $n{=}2$, or PPAD/FIXP at $n{\ge}3$) or solvable in
polynomial time, and whether every explicit $n{\ge}3$ game admits a
rational local WSE, remain open problems.

\paragraph{Global optimization}
A local $\eps$-WSE need not maximize $F_\alpha$ globally. Under succinct
descriptions, Theorem~\ref{thm:np} establishes NP-hardness for every
fixed rational $\alpha\ge 1$. Under explicit payoff tables, global
maximization again separates between two and more players
(Theorem~\ref{thm:explicit_global}, proved in
Appendix~\ref{app:explicit_complexity}):

\begin{theorem}[Explicit-table global WSE]\label{thm:explicit_global}
For explicit normal-form games and every fixed rational $\alpha > 1$:
\begin{enumerate}
\item For $n{=}2$ players ($|A_1|=p$, $|A_2|=q$), the decision problem
  is in~NP (rational certificates of polynomial bit-length) and
  solvable in $p^{O(q)}\,\mathrm{poly}(L)$ time when $q$ is fixed (where
  $L$ is the payoff and $\alpha$ bit-length; symmetrically when $p$ is
  fixed).
\item For every fixed $n{\ge}3$ players, globally maximizing $F_\alpha$ is
  PPAD-hard even to find a profile within $1/\mathrm{poly}$ of the
  global maximum of $F_\alpha$ for any valid $\prem>0$ with
  $1-n\prem(\alpha-1)\ge 1/\mathrm{poly}$ (via reduction from $2$-player Nash
  equilibrium using a dummy-player gadget), and FIXP-hard to solve
  exactly for every fixed $n{\ge}4$ players (from $3$-player Nash equilibrium).
  Moreover, three-player two-action zero-sum games can have a strictly
  irrational unique global WSE, so polynomial-bit rational certificates
  cannot be guaranteed for global optima at $n{\ge}3$.
\end{enumerate}
\end{theorem}
\noindent Whether two-player explicit-table global maximization of
$F_\alpha$ is in~P or NP-hard remains open; by contrast, welfare
maximization over CE/CCE is polynomial-time solvable for explicit payoff
tables \citep{gilboazemel1989,papadimitriou2008} and can be NP-hard
under succinct representations \citep{barmanligett2015}.

\paragraph{Product versus correlated strategy spaces}
Over correlated joint distributions $\mu\in\Delta(A)$, the minimum
conditional-obedience subsidy cost
\begin{equation*}
\begin{aligned}
R^{\mathrm{corr}}(\mu) = \sum_{i=1}^n\sum_{r_i\in A_i}\max_{a_i'\in A_i}
&\sum_{a_{-i}}\mu(r_i,a_{-i})\\
&\quad\times\bigl[u_i(a_i',a_{-i})-u_i(r_i,a_{-i})\bigr]
\end{aligned}
\end{equation*}
is convex and piecewise linear in $\mu$, so maximizing
$\SW(\mu)-(\alpha-1)R^{\mathrm{corr}}(\mu)$ over $\Delta(A)$ reduces to
a linear program of size $\mathrm{poly}(M)$ for explicit payoff tables
(analogous to welfare-maximizing CE). WSE deliberately optimizes over
Nash's independent product space $\mathcal{X}=\prod_i\Delta(A_i)$ for
two structural reasons: first, it supports autonomous decentralized
strategy choice in an exact potential game without requiring a central
mediator to sample correlated signals; second, product profiles live in
$\sum_i|A_i|$ dimensions rather than $M=\prod_i|A_i|$ (exponential in
$n$), keeping each BlockAscent LP~\eqref{eq:lp} polynomial in
$\sum_i|A_i|$ even for succinct multi-player games
(Appendix~\ref{app:related_ext}).

\begin{theorem}[NP-hardness]
\label{thm:np}
For every fixed rational $\alpha\geq 1$, maximizing
$F_\alpha(x)$ over $x\in\mathcal{X}$ is NP-hard under a
succinct game description, even when each player has two
actions.
\end{theorem}

\begin{theorem}[PLS-completeness]
\label{thm:pls}
For every fixed rational $\alpha\geq 1$, computing a
pure WSE (defined in Appendix~\ref{app:pure})
under a succinct game description is PLS-complete.
\end{theorem}

\section{Case Studies}
\label{sec:experiments}

We illustrate WSE across three distinct regimes: a routing
game with many players exhibiting the Braess paradox; a
two-player $3\times3$ game that highlights endogenous priced target
selection, contrasts WSE with fines, flat bonuses, Pigouvian transfers,
and player-optimal selection, and shows why mixed-strategy updates are
essential; and a continuous-action demand-response game that
demonstrates scalability to $n{=}100$ users.

\subsection{Routing: the Braess paradox}\label{sec:braess}
\begin{figure}[t]
\centering
\includegraphics[width=0.8\linewidth]{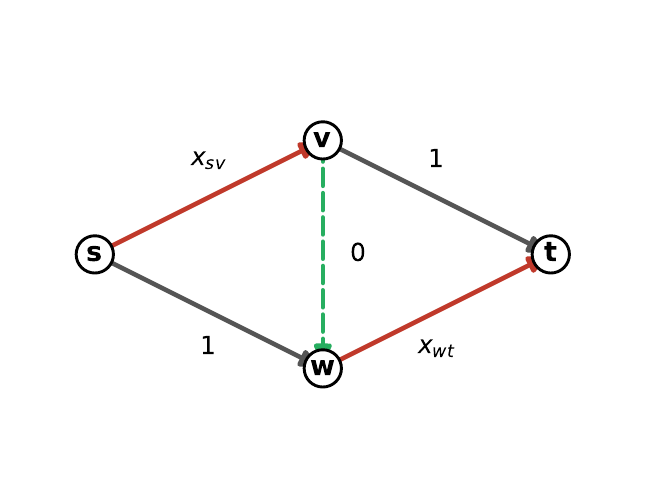}
\caption{The Braess network (red $=$ flow-dependent latency,
gray $=$ fixed latency $1$, dashed green $=$ free Braess edge). Nash
latency $2$, welfare optimum $3/2$, subsidized latency $14/9$ at
$\alpha{=}1.5$ (Appendix~\ref{app:braess}).}
\label{fig:braess_network}
\end{figure}

We use the textbook Braess network
\citep{braess2005,nisan2007} (Figure~\ref{fig:braess_network}): $n$
travelers split across Top, Bottom, and Middle (via the free edge), with
flow fractions $x_T,x_B,x_M$ summing to $1$. Route latencies are
$2{-}x_B$ (Top), $2{-}x_T$ (Bottom), $1{+}x_M$ (Middle). A traveler's payoff is the negative of its
latency, so welfare is $\SW = -L$, with $L$ the per-traveler latency.

In the atomic game ($n\ge2$ discrete travelers) there are four weak pure-NE flow configurations;
as $n\to\infty$ they collapse to the \emph{unique} nonatomic Nash
equilibrium, all-Middle $(0,0,1)$, at $L{=}2$. This is the paradox:
without the free edge, selfish routing splits flow evenly between Top
and Bottom at $L{=}3/2$, which is also the welfare optimum; adding the
free edge worsens the selfish outcome to $L{=}2$.

We treat Braess as an analytic case study: the subsidized flows below,
including the globally optimal subsidized flow in the nonatomic limit,
are computed in closed form rather than by BlockAscent
(Appendix~\ref{app:braess}). In the nonatomic limit, where a single
traveler cannot move the load,
unilateral deviations are measure-zero, so every flow trivially
satisfies Definition~\ref{def:wse} and the global WSE maximizes the
$\prem\to 0^+$ baseline net social value $F_\alpha^0{=}\SW{-}(\alpha{-}1)R$;
the resulting flow is the Wardrop equilibrium \citep{wardrop1952} of the
subsidized network, i.e.\ a flow
from which no traveler can lower its net latency by switching routes. This has the closed
form
$x^{\mathrm{WSE}}(\alpha)=\bigl(\tfrac{1}{2\alpha},\,\tfrac{1}{2\alpha},\,\tfrac{\alpha-1}{\alpha}\bigr)$,
$L(\alpha)=2-\tfrac{1}{\alpha}+\tfrac{1}{2\alpha^2}$,
$R(\alpha)=\tfrac{1}{2\alpha^2}$, and
$F_\alpha^0(x^{\mathrm{WSE}}(\alpha))=-2+\tfrac{1}{2\alpha}$.
At $\alpha{=}1.5$, the top of the empirical MCPF band, the optimal
subsidized flow is the
balanced flow $(1/3,1/3,1/3)$ with $L{=}14/9$: Top and
Bottom travelers each receive $1/(2\alpha)=1/3$ and Middle $0$, a
flow-weighted baseline total of $R{=}2/9$. The
welfare optimum is not selected: it is cheaper in latency but
costlier to stabilize (Appendix~\ref{app:braess_gains}). Relative to Nash,
the subsidized flow lowers latency by
$22.2\%$ ($2{\to}14/9$) and narrows the Nash-to-optimum gap by $88.9\%$.

\subsection{Priced target selection: why mixed updates and mechanisms matter}
\label{sec:demo3}
We use a two-player $3\times3$ normal-form game (actions $a,b,c$ for
each player; cells list $(u_1,u_2)$, rows player~1, columns player~2):
\begin{equation}
\begin{array}{c|ccc}
 & P_2{=}a & P_2{=}b & P_2{=}c\\ \hline
P_1{=}a & (5,14) & (7,13)  & (15,10)\\
P_1{=}b & (7,3)  & (10,1)  & (5,0)\\
P_1{=}c & (1,2)  & (12,0)  & (12,14)
\end{array}
\end{equation}
The unique Nash is $(b,a)$ ($\SW{=}10$, $R{=}0$); the welfare optimum $(c,c)$
($\SW{=}26$) is not an NE ($R{=}3$). We evaluate $\alpha{=}2$
($F_2^0{=}\SW{-}R$, whose coordinate maximizers match $F_2$ for every
valid $\prem{>}0$ by~\eqref{eq:Fa_affine}, with $F_2\to F_2^0$ as
$\prem\to 0^+$), corresponding both to a
coordinator facing unit shadow cost per subsidy dollar and to the benchmark
above the empirical MCPF band; BlockAscent's accepted moves from Nash
are in Table~\ref{tab:demo3_traj}.
\begin{table}[t]
\centering
\caption{BlockAscent trajectory from the Nash profile $(b,a)$
($\alpha{=}2$; reporting baseline $R$ and $F_\alpha^0{=}\SW{-}(\alpha{-}1)R$,
whose maximizers match $F_\alpha$ for every valid $\prem{>}0$).}
\label{tab:demo3_traj}
\small\setlength{\tabcolsep}{3pt}
\begin{tabular}{@{}rccccc@{}}
\toprule
step & player & profile & $\SW$ & $R$ & $F_\alpha^0$\\
\midrule
0 & --    & $(b,a)$ & $10$    & $0$    & $10$\\
1 & $P_1$ & $(a,a)$ & $19$    & $2$    & $17$\\
2 & $P_2$ & $(a,c)$ & $25$    & $4$    & $21$\\
3 & $P_1$ & $(x_1^*,c)$ & $25.25$ & $0.75$ & $24.5$\\
\bottomrule
\end{tabular}
\end{table}
Steps~1--2 are pure updates that price whether each deviation is worth
buying. At step~1, $(a,a)$ raises welfare to $19$ at baseline subsidy $R{=}2$
($F_2^0{=}17$). At step~2, moving $P_2$ from $a$ to $c$ lowers $P_2$'s
own payoff by $4$ ($14\to 10$) while raising $P_1$'s by $10$ ($5\to 15$),
increasing welfare by $6$. Meanwhile, $a$ becomes $P_1$'s best response,
so $P_1$'s $2$ deviation gain disappears and total exploitability $R$
rises by only $2$
(from $2$ to $4$), raising $F_\alpha^0$ by $6-2(\alpha-1)$ ($17\to 21$ at
$\alpha{=}2$).

At $(a,c)$, $P_1$'s best pure move is $c$, which yields $(c,c)$ with
$(\SW,R,F_2^0){=}(26,3,23)$. Solving the coordinate LP~\eqref{eq:lp}
(Example~\ref{ex:exp2_lp}, Appendix~\ref{app:lp}) instead returns the
mixed strategy $x_1^*{=}(\tfrac34,0,\tfrac14)$ with
$(\SW,R,F_2^0){=}(25.25,0.75,24.5)$: the coordinate optimum sits in the
relative interior of the $a$--$c$ edge, whereas Appendix~\ref{app:pure}
shows that the pure-strategy restriction halts at $(c,c)$. Crucially,
$x_1^*$'s mixture lowers $P_2$'s best-response value from $14$ to
$BR_2(x_1^*){=}11$ (tying $a$ and $c$) and eliminates $P_2$'s deviation
gain of $4$, leaving only $P_1$'s deviation gain $3$ when $r_1{=}c$
(probability $1/4$, expected cost $0.75$). Thus $P_1$'s randomization
endogenously lowers $P_2$'s implementation price; $(x_1^*,c)$
outperforms $(c,c)$ in $F_\alpha^0$ (and hence in $F_\alpha$ for every
valid $\prem$) whenever $\alpha>4/3$, trading $0.75$
in raw welfare to save $2.25$ in baseline subsidy.

This example also separates WSE from alternative transfer rules and
selection principles (Appendix~\ref{app:related_ext}). First,
recommendation-contingent pointwise minimality is crucial: at
$(x_1^*,c)$, a flat bonus paying $P_1$ its worst-case gain $3$
regardless of $r_1$ costs $3$ instead of $0.75$. Second, at $(a,c)$,
a Pigouvian externality transfer matching the $10$ gain $P_1$ receives
from $P_2$'s switch from $a$ to $c$ pays $10$ where $4$ suffices, while an enforceable
fine above $4$ on $P_2$ deviating from $c$ would sustain $(a,c)$ at zero
on-path cost, requiring coercive authority outside our model. Third, WSE
need not coincide with unanimous player-optimal selection: at $(a,c)$
and $(c,c)$, compliant payoffs before the $\prem$-bonus are $(15,14)$,
each player's maximum across all targets, whereas $(x_1^*,c)$ yields
$(15,11)$ yet attains higher net social value ($F_2^0{=}24.5>23>21$).

Finally, this mixed WSE is not an NE ($R{=}0.75$), yet attains
$\SW{=}25.25$, recovering $95.3\%$ of the Nash-to-optimum gap. Free
correlation devices without subsidies fall short: the
welfare-maximizing CE is the Nash point mass ($\SW{=}10$) and the
welfare-maximizing CCE attains $\SW\approx 22.24$
(Appendix~\ref{app:related_ext}).

\subsection{Demand response: a continuous-action extension}
\label{sec:dr}

Peak-hour electricity allocation in smart-grid demand response (DR)
exemplifies settings where our mechanism's operational assumptions hold
naturally \citep{mohsenianrad2010,samadi2011,yang2012}. Consider $n$
heterogeneous consumers (households or commercial loads equipped with
smart meters) drawing electricity from a common utility or system
operator during a peak interval. Each consumer $i$ selects a continuous
consumption level $x_i\ge 0$ (bounded above by any nonbinding physical
feeder capacity $\overline{X} > \max_j [\omega_j-\lambda]^+/\kappa$,
so that $[0,\overline{X}]^n$ is compact and yields finite payoff bounds
$\underline{u}_i,\overline{u}_i$ and shift constant $C_\alpha$ in~\eqref{eq:C_shift}), and aggregate demand is
$X=\sum_{j=1}^n x_j$ with $X_{-i}=X-x_i$.

On the supply side, meeting aggregate peak load $X$ incurs a convex
quadratic generation cost $C(X)=\kappa X^2+\lambda X$, where
$\lambda>0$ is the baseline marginal generation cost and $\kappa>0$
captures escalating peak-capacity and congestion costs as aggregate load
rises. Under standard average-cost billing, the utility charges every
consumer the uniform load-dependent unit tariff
$P(X)=C(X)/X=\kappa X+\lambda$, which exactly recovers generation cost
($\sum_i x_i P(X)=C(X)$). On the demand side, consumer~$i$ derives
concave quadratic consumption utility
$v_i(x_i)=\omega_i x_i-\frac{\gamma_i}{2}x_i^2$, where $\omega_i>0$ is
its peak marginal willingness to pay and $\gamma_i>0$ measures how
rapidly its marginal benefit diminishes with load. Subtracting its
electricity bill $x_i P(X)$ gives consumer~$i$'s payoff, and summing
across users yields social welfare (total consumption value net of
generation cost):
\begin{equation}
\label{eq:dr_model}
\begin{aligned}
u_i(x)
&=(\omega_i-\lambda-\kappa X_{-i})x_i
-\frac{\gamma_i+2\kappa}{2}x_i^2,\\
\SW(x)
&=\sum_i\left(\omega_i x_i-\frac{\gamma_i}{2}x_i^2\right)
-(\kappa X^2+\lambda X).
\end{aligned}
\end{equation}
Because consumer~$i$'s private marginal cost $\lambda+\kappa X_{-i}+2\kappa x_i$
ignores the tariff increase $\kappa X_{-i}$ that its marginal load
imposes on all other consumers, unsubsidized selfish consumption at the
Nash equilibrium $x_{NE}$ exhibits classic peak-load overconsumption
($X_{NE}>X_{\OPT}$). In practice, a utility or system operator can
meter individual consumption and commit to voluntary peak-curtailment
rebates, yet faces regulatory and consumer-protection limits against
involuntary appliance rationing or arbitrary punitive surcharges. WSE
prices the voluntary rebate needed to curb peak overconsumption against
the shadow cost $\alpha-1$ of public or ratepayer funds. The full model
and closed-form best responses appear in Appendix~\ref{app:dr}.

On $[0,\overline{X}]^n$,~\eqref{eq:Fa_affine} makes $F_\alpha$ a
positive affine transformation of $F_\alpha^0=\SW-(\alpha-1)R$ for every
valid $\prem>0$, so all coordinate updates and maximizers coincide with
the $\prem\to 0^+$ baseline $F_\alpha^0$. Each user's payoff is
quadratic in its own consumption, and its opponents affect it only
through their aggregate load. Consequently, each BlockAscent update is a
one-dimensional strictly concave maximization, solved by bisection
rather than the coordinate LP used for finite-action games. Since
actions are continuous, the finite-game complexity bound of
Theorem~\ref{thm:conv}(b) does not directly apply. We terminate when no
coordinate update can improve $F_\alpha$ by more than $\eps$. Each
accepted update increases $F_\alpha$ by more than $\eps$, while
$F_\alpha^0\le\SW\le\OPT$, where $\OPT=\max_{x\ge0}\SW(x)$, so $F_\alpha$
is bounded above by $(1-n\prem(\alpha-1))\OPT-n\prem(\alpha-1)(C_\alpha+1)$;
hence only finitely many updates can be accepted. This is a
finite-termination guarantee, not a polynomial-time bound.

The model also has two useful theoretical properties. First,
if at least two users have positive consumption at Nash, that
Nash profile is not a WSE for any finite $\alpha$
(Appendix~\ref{app:dr_threshold}). Intuitively, a small reduction
in an active user's consumption improves welfare to first order
by reducing the peak-load tariff externality imposed on others, whereas
the required baseline stabilizing subsidy $R$ is stationary at Nash
($\nabla R(x_{NE})=0$) and rises only at second order. The welfare gain
therefore dominates the subsidy penalty in $F_\alpha^0$ (and hence in
$F_\alpha$ for every valid $\prem$) for every finite $\alpha$, giving
$\alpha_{\min}(x_{NE})=\infty$. Second, $F_\alpha^0$ (and hence
$F_\alpha$) is strongly concave in this model, so the WSE is unique
and globally optimal (Appendix~\ref{app:exact_dr}). Thus, unlike
in general games, finding a WSE here also identifies the global
maximizer of $F_\alpha$.

We evaluate BlockAscent at $\alpha{=}2$, above the empirical band
$\alpha\approx1.1$--$1.5$ of Section~\ref{sec:framework}, to
examine the effect of a stronger stability penalty; we take
$\eps=10^{-7}$, $\omega_i\sim U[8,12]$, $\gamma_i\sim U[0.5,1.5]$,
$\kappa=\lambda=1$, and five seeds ($0$--$4$) for each
$n\in\{10,20,100\}$. All 15 runs terminate at an
$\eps$-WSE when initialized at Nash, with no welfare regression
(Table~\ref{tab:dr_scaling}). The absence of welfare regression
is guaranteed by Proposition~\ref{prop:welfare}: because
$R(x_{NE})=0$, a Nash initialization ensures
$\SW(\hat x)\ge\SW(x_{NE})$ for every valid $\prem$.

As $n$ grows from $10$ to $100$, the median Nash welfare ratio
$\SW(NE)/\OPT$ falls from $0.55$ to $0.21$. The median WSE
welfare ratio $\SW(WSE)/\OPT$ falls from $0.80$ to $0.40$,
while the corresponding baseline net-objective ratio
$F_\alpha^0(WSE)/\OPT$ falls from $0.71$ to $0.32$. Nevertheless,
WSE achieves higher welfare than Nash in every tested instance.

Finally, we compare BlockAscent with L-BFGS-B \citep{byrd1995}, using
analytic gradients and initializing both methods at Nash. Their attained
objective values agree to within $10^{-5}$ on every run.
Together with the strong-concavity result, this provides a
numerical cross-check of BlockAscent and illustrates its
scalability to 100 continuous-action users.

\begin{table}[t]
\centering
\caption{BlockAscent on the aggregative DR game with heterogeneous
users ($\alpha{=}2$, five seeds per $n$). Entries are
medians over seeds; all 15 runs terminate, with no welfare regressions.
$\SW(NE)/\OPT$ is Nash welfare, $\SW(WSE)/\OPT$ is attained WSE
welfare, $R(WSE)$ is the baseline stabilizing subsidy ($\prem\to 0^+$
limit of $S$), and
$F_\alpha^0/\OPT$ is the baseline net-objective ratio.}
\label{tab:dr_scaling}
\scriptsize
\setlength{\tabcolsep}{2.3pt}
\begin{tabular}{@{}lccccccc@{}}
\toprule
$n$ & $\SW(NE)/\OPT$ & $\SW(WSE)/\OPT$ & $R(WSE)$
& $F_\alpha^0/\OPT$ & steps & time & conv.\ \\
\midrule
10  & $0.55$ & $0.80$ & $2.33$ & $0.71$ & $3021$
    & $1.7$\,s  & $5/5$ \\
20  & $0.41$ & $0.67$ & $2.57$ & $0.57$ & $7771$
    & $5.7$\,s  & $5/5$ \\
100 & $0.21$ & $0.40$ & $2.29$ & $0.32$ & $24{,}709$
    & $39.7$\,s & $5/5$ \\
\bottomrule
\end{tabular}
\end{table}

\section{Conclusion}
\label{sec:conclusion}

This paper introduces the Welfare-Stability Equilibrium (WSE) and a
conditional subsidy protocol around one modeling principle:
treating conditional subsidies as a priced endogenous target-selection
primitive. Rather than fixing a prescribed outcome or enforcing a rigid
subsidy cap, a coordinator with verification and commitment power, yet
without coercive authority to fine or compel, commits to a public
transfer rule that prices individual compliance against the deadweight
cost $(\alpha-1)S$ of public funds in $F_\alpha=\SW-(\alpha-1)S$. Under
this rule, compliance with realized draws is a strict Bayesian Nash
equilibrium, while strategy selection over $\mathcal{X}$ forms an exact
potential game with potential $\prem F_\alpha^0$ (a positive affine
transformation of $F_\alpha$) whose pure Nash equilibria coincide with
WSEs for every valid $\prem>0$ ($n\prem(\alpha-1)<1$), accommodating
both centralized target computation and autonomous decentralized play.

Two main implications follow from our theoretical and algorithmic
results. First, explicit subsidies fundamentally alter equilibrium
tractability: whereas computing an approximate Nash equilibrium is
PPAD-complete, block concavity of $F_\alpha$ converts each player's
coordinate step into a compact LP (or convex program under concave
utility of money), giving BlockAscent a polynomial-time local
$\eps$-WSE guarantee and welfare non-regression from Nash starts. The
same update acts as decentralized sequential best-response play when
strategy choices are public (without claiming convergence of arbitrary
uncoupled learning dynamics), suggesting why real-world steady states
shaped by pervasive rebates, vouchers, and compliance credits can be
easier to reach than unsubsidized Nash equilibria. Second, tractable
local selection coexists with sharp structural boundaries: exact mixed
WSE and global optimization separate cleanly between two-player
explicit tables (in CLS with rational certificates; in NP) and multi-player
or succinct settings (FIXP, PPAD-hard, FIXP-hard, and NP-hard),
pure-strategy restrictions can halt strictly below mixed coordinate
optima and become PLS-complete under succinct encodings, and
independent product randomization trades the polynomial-size explicit
correlated LP for decentralized autonomy and $\sum_i|A_i|$
dimensionality.

\paragraph{Future directions.}
Key open questions include resolving the two $n{=}2$ explicit-table
cells (exact mixed WSE and global $F_\alpha$ maximization), whether
every explicit $n{\ge}3$ game admits a rational local WSE, and CLS
membership for succinct mixed WSE. On the modeling
side, promising directions include characterizing when local WSEs match
global optima or unanimous player-optimal rules, analyzing correlated
conditional transfers in succinct multi-player games, designing
polynomial-time convex algorithms under concave utility of money, and
extending WSE to private valuations and partial monitoring.

\clearpage
\bibliographystyle{plainnat}
\bibliography{references}

\clearpage
\appendix

\section{Coordinate Structure and the LP Formulation}
\label{app:block}

This appendix proves the block concavity of $F_\alpha$
(Lemma~\ref{lem:block}) and the existence of a WSE
(Proposition~\ref{prop:existence}), and derives the coordinate
LP~\eqref{eq:lp} solved at every BlockAscent step.

\subsection{Block concavity and nonnegativity of the total subsidy}
\label{app:blockconc}

\noindent\textbf{Lemma~\ref{lem:block} (block concavity, restated).}
{\itshape For any fixed $x_{-i}$, $\alpha\ge 1$, and $\prem>0$ satisfying
$n\prem(\alpha-1)<1$, the map
$x_i\mapsto F_\alpha(x_i,x_{-i})$ is \emph{concave} on $\Delta(A_i)$.}

\begin{proof}
Fix $x_{-i}$; both channels are explicit in coordinates.

\emph{The welfare channel is linear in $x_i$.} Because players randomize
independently, the product measure factors and every welfare term is
linear in $x_i$:
\begin{equation}
\begin{aligned}
\SW(x_i,x_{-i})&=\sum_{a_i\in A_i}x_i(a_i)\,c_i(a_i),\\
c_i(a_i)&=\E_{x_{-i}}\!\bigl[\SW(a_i,x_{-i})\bigr],\\
&=\sum_{j=1}^{n}\sum_{a_{-i}}\Bigl(\prod_{k\neq i}x_k(a_k)\Bigr)u_j(a_i,a_{-i}).
\end{aligned}
\end{equation}
The $n$ payoff tables of $M$ entries each enter the welfare side of the
subproblem only through the $|A_i|$-vector $c_i$. This vector is $i$'s marginal social
contribution: the expected welfare when $i$ commits to $a_i$ against
the fixed opponents.

\emph{The subsidy channel is a constant plus a convex sum.} Write
$B=\sum_j BR_j$. Player~$i$'s own term $k_i=BR_i(x_{-i})$ is a maximum
over $i$'s pure actions against the fixed $x_{-i}$, so it does not
depend on $x_i$: it is a constant in the subproblem. Every other
player $j\neq i$ reacts to $x_i$ through the payoff marginal
$d_{ij}(a_i,a_j):=\E_{x_{-ij}}[u_j(a_j,a_i,x_{-ij})]$:
\begin{equation}
BR_j(x_i,x_{-ij})=\max_{a_j\in A_j}\sum_{a_i}x_i(a_i)\,d_{ij}(a_i,a_j),
\end{equation}
a pointwise maximum of $|A_j|$ functions that are linear in $x_i$.
Each $BR_j$ is therefore convex and piecewise-linear, so
\begin{equation}
B(x_i,x_{-i})=k_i+\sum_{j\neq i}\max_{a_j\in A_j}\sum_{a_i}x_i(a_i)\,d_{ij}(a_i,a_j).
\end{equation}
Hence $R(x_i,x_{-i})=B(x_i,x_{-i})-\SW(x_i,x_{-i})$ is convex in $x_i$, so
since $\alpha\ge 1$, the baseline objective
$F_\alpha^0(x_i,x_{-i})=\SW(x_i,x_{-i})-(\alpha-1)R(x_i,x_{-i})
=\alpha\,\SW(x_i,x_{-i})-(\alpha-1)B(x_i,x_{-i})$ is concave in $x_i$.
By~\eqref{eq:Fa_affine}, $F_\alpha=(1-n\prem(\alpha-1))F_\alpha^0-n\prem(\alpha-1)(C_\alpha+1)$
with $1-n\prem(\alpha-1)>0$, so $x_i\mapsto F_\alpha(x_i,x_{-i})$ is
concave on $\Delta(A_i)$.
\end{proof}

Writing $g_i(x):=BR_i(x_{-i})-u_i(x)\ge 0$ for player~$i$'s expected
deviation gain, the minimal stabilizing subsidy (total exploitability)~\eqref{eq:R} is
$R(x)=\sum_i g_i(x)=B(x)-\SW(x)\ge 0$, with $R(x)=0$ iff $x\in NE(G)$.
Under action compliance with rule~\eqref{eq:subsidy_protocol}, total
expected payouts~\eqref{eq:S} equal $S(x)=R(x)+n\prem(F_\alpha^0(x)+C_\alpha+1)\ge n\prem>0$,
converging to $R(x)$ as $\prem\to 0^+$.

\noindent\textbf{Proposition~\ref{prop:existence} (existence of WSE,
restated).} {\itshape For every finite game $G$, every
$\alpha \geq 1$, and every valid $\prem>0$ ($n\prem(\alpha-1)<1$), a WSE exists.}

\begin{proof}
$\SW$ is multilinear and continuous, and $B$ is a finite sum of
pointwise maxima of continuous functions (Lemma~\ref{lem:block}), hence
continuous; thus $F_\alpha^0=\alpha\,\SW-(\alpha-1)B$ and
$F_\alpha$ (via~\eqref{eq:Fa_affine}) are continuous on the
compact product space $\mathcal{X}=\prod_i\Delta(A_i)$. By the extreme
value theorem $F_\alpha$ attains its global maximum at some $\hat{x}$,
which is in particular a block-coordinate maximum and hence a WSE.
\end{proof}

\begin{remark}[Approximation tolerance $\eps$ vs.\ bonus scale $\prem$]\label{rem:eps_prem}%
The tolerance $\eps\ge 0$ of Definition~\ref{def:wse} is BlockAscent's
numerical stopping parameter (Theorem~\ref{thm:conv}), distinct from
the coordinator's compliance bonus scale $\prem > 0$ in~\eqref{eq:subsidy_protocol}
($n\prem(\alpha-1)<1$):
$\eps$ governs computation, whereas $\prem$ governs mechanism incentives.
By~\eqref{eq:Fa_affine}, $F_\alpha$ is a positive affine transformation
of $F_\alpha^0$ with slope $1-n\prem(\alpha-1)>0$, so the exact WSE set
$WSE_\alpha(G)$ is invariant across all valid $\prem$, while an
$\eps$-WSE of $F_\alpha$ is identically an
$\bigl(\eps/(1-n\prem(\alpha-1))\bigr)$-WSE of $F_\alpha^0$. By contrast,
the $\eps$-WSE set expands with $\eps$ and recovers $WSE_\alpha(G)$ at $\eps{=}0$.
\end{remark}

\subsection{The coordinate LP}
\label{app:lp}

We derive LP~\eqref{eq:lp} for a general finite normal-form game
$G=([n],\{A_i\},\{u_i\})$; graphical games are a sparse special case.
Fix player~$i$ and the opponents' profile $x_{-i}$. By~\eqref{eq:Fa_affine}
and~\eqref{eq:Fa0}, maximizing $F_\alpha(x_i,x_{-i})$ over
$x_i\in\Delta(A_i)$ has the identical set of maximizers as maximizing
$F_\alpha^0(x_i,x_{-i})$:
\begin{equation}
\max_{x_i\in\Delta(A_i)} \bigl[\alpha\,\SW(x_i,x_{-i})-(\alpha-1)\,B(x_i,x_{-i})\bigr].
\end{equation}
The maximization is nonlinear in $x_i$, but two structural facts turn
it into a small LP: $\SW$ is linear in $x_i$, and $B$ splits into a
term constant in $x_i$ plus a sum of convex piecewise-linear terms.

\paragraph{Step 1: $\SW$ is linear in $x_i$.}
Appendix~\ref{app:blockconc} derives this in coordinates:
\begin{equation}
\SW(x_i,x_{-i})=\sum_{a_i\in A_i}x_i(a_i)\,c_i(a_i),
\quad
c_i(a_i)=\E_{x_{-i}}\!\bigl[\SW(a_i,x_{-i})\bigr],
\end{equation}
so only the $|A_i|$-vector $c_i$ enters the subproblem.

\paragraph{Step 2: $B$ splits into a constant and a convex sum.}
Likewise, with $k_i=BR_i(x_{-i})$ constant in $x_i$ and
$d_{ij}(a_i,a_j):=\E_{x_{-ij}}[u_j(a_j,a_i,x_{-ij})]$ the payoff
marginal of $j$ against $i$,
\begin{equation}
B(x_i,x_{-i})=k_i+\sum_{j\neq i}\max_{a_j\in A_j}\sum_{a_i}x_i(a_i)\,d_{ij}(a_i,a_j).
\end{equation}
The coordinate subproblem depends only on
$\{c_i,\{d_{ij}\}_{j\neq i},k_i\}$, of total size $O(nm^2)$.

\paragraph{Step 3: epigraph reformulation.}
Each inner maximum is convex in $x_i$. Introduce an auxiliary $v_j$ per
opponent $j\neq i$ and lower-bound it by its linear pieces:
\begin{equation}
v_j\;\geq\;\sum_{a_i}x_i(a_i)\,d_{ij}(a_i,a_j)
\qquad\forall\,a_j\in A_j.
\end{equation}
The objective carries the coefficient $-(\alpha-1)$ on
$\sum_{j\neq i}v_j$, so the optimum drives each $v_j$ as low as the
constraints allow; for $\alpha>1$, complementary slackness then makes
every $v_j$ tight: $v_j^*=BR_j(x_i^*,x_{-ij})$ (at $\alpha{=}1$ the
$v_j$ are objective-free and may be set tight without loss).

\begin{lemma}[LP structure]\label{lem:lp}
For fixed $x_{-i}$, the coordinate subproblem is equivalent to
LP~\eqref{eq:lp} of Section~\ref{sec:algo}, with
$c_i,k_i,d_{ij}$ as defined above. The LP has $|A_i| + (n-1)$ variables
and $\sum_{j \neq i}|A_j| + 1$ constraint rows (the nonnegativity bounds
on $x_i$ are variable bounds, not constraint rows), \emph{independent of the
joint action count $M=\prod_k |A_k|$}.
\end{lemma}

\begin{proof}
Steps~1--3 substitute to yield LP~\eqref{eq:lp}; the epigraph
constraints can be taken tight by complementary slackness. The counts follow from
the $|A_i|$ entries of $x_i$, the $n-1$ auxiliaries $v_j$, the
$\sum_{j\neq i}|A_j|$ epigraph rows, and the single simplex row.
\end{proof}

Forming the statistics costs $O(nM)$ in a dense game (each of the $n$
payoff tables of $M$ entries is read a constant number of times). In a
graphical game $d_{ij}$ is constant in $a_i$ for non-adjacent $j$; the
at most $\deg(i)$ adjacent tables $d_{ij}$ carry
$|A_i|\cdot|A_j|$ entries, each an expectation over $j$'s other
neighbors, so the coefficients cost the size of the local payoff
tables: polynomial in the encoding, but exponential in the input degree. Keeping $k_i$ in the objective
makes the optimal LP value equal $F_\alpha^0(x_i^*,x_{-i})$ directly; the
acceptance test
$\Delta F_i=F_\alpha(x_i^*,x_{-i})-F_\alpha(x)=(1-n\prem(\alpha-1))\bigl[F_\alpha^0(x_i^*,x_{-i})-F_\alpha^0(x)\bigr]$
reuses that value against the current profile's baseline objective.

\phantomsection\label{rem:lp_binary}For $|A_i|=2$ the LP reduces to
evaluating $F_\alpha^0$ at the $\leq 2+\sum_{j\neq i}|A_j|$ breakpoints,
the line search of Section~\ref{sec:algo}.

\begin{example}[The coordinate LP solved: the worked example, step~3]\label{ex:exp2_lp}
At step~3 of the trajectory in Section~\ref{sec:demo3}, player~2 is
fixed at $c$ and player~1 solves LP~\eqref{eq:lp}. With $\alpha{=}2$,
the three marginals above are read directly off the matrix: the welfare
vector $c_1=(\SW(a,c),\SW(b,c),\SW(c,c))=(25,5,26)$, the own-deviation
term $k_1=\max_a u_1(a,c)=15$, and, since $n{=}2$ makes $x_{-12}$
empty, the opponent matrix $d_{12}(a_i,a_j)=u_2(a_i,a_j)$:
\begin{equation}
\begin{array}{c|ccc}
d_{12} & a_j{=}a & a_j{=}b & a_j{=}c\\ \hline
a_i{=}a & 14 & 13 & 10\\
a_i{=}b & 3  & 1  & 0\\
a_i{=}c & 2  & 0  & 14
\end{array}
\end{equation}
LP~\eqref{eq:lp} is therefore
\begin{equation}
\begin{aligned}
\max_{x_1\ge 0,\,v}\;& 2(25x_a{+}5x_b{+}26x_c)-15-v\\
\text{s.t.}\;& v\ge\max\{14x_a{+}3x_b{+}2x_c,\;\,13x_a{+}x_b,\;\,10x_a{+}14x_c\},\\
\;& x_a{+}x_b{+}x_c{=}1,
\end{aligned}
\end{equation}
with solution $x_1^*{=}(\tfrac34,0,\tfrac14)$, $v^*{=}11$, and baseline value
$F_\alpha^0{=}2{\cdot}25.25-15-11{=}24.5$ ($25.25{=}\E_{x_1^*}[\SW]$,
$15{=}k_1$). The $a_j{=}a$ and $a_j{=}c$ epigraph rows both bind at
$11$, so player~2 is indifferent between $a$ and $c$ against this mix;
that tie is the kink that pins the maximum to the interior of the
$a$--$c$ edge. The pure vertices fall short, $F_\alpha^0(a){=}21$,
$F_\alpha^0(b){=}{-}8$, $F_\alpha^0(c){=}23<24.5$. Parametrizing that edge
by $p{=}\Pr(c)$, $F_\alpha^0(p){=}21{+}14p$ for $p{\le}\tfrac14$ and
$25{-}2p$ for $p{\ge}\tfrac14$, peaking at $p{=}\tfrac14$.
\end{example}

\section{The Nash--WSE Threshold and Strict Improvement}
\label{app:ne_sube}

We prove Proposition~\ref{prop:ne_sube};
Proposition~\ref{prop:unique_nash} (strict improvement) follows in
Appendix~\ref{app:unique_nash}.

\begin{sloppypar}
\noindent\textbf{Proposition~\ref{prop:ne_sube} (Nash--WSE threshold,
restated).} {\itshape For $x_{NE}\in NE(G)$, the
\emph{Nash--WSE threshold} $\alpha_{\min}(x_{NE})$ is the smallest MCPF
at which $x_{NE}$ is a WSE, one plus the supremal
welfare-gain-per-subsidy ratio over all unilateral deviations:}
\end{sloppypar}
\begin{equation*}
  \alpha_{\min}(x_{NE})
  \;=\; 1+\sup_{i,\,x_i'}\;
        \frac{[\SW'-\SW(x_{NE})]^+}{R'}.
  \tag{\ref{eq:alpha_ne}}
\end{equation*}
{\itshape In particular, for any valid $\prem>0$ ($n\prem(\alpha-1)<1$),
$x_{NE}\in WSE_\alpha(G)$ iff $\alpha\geq\alpha_{\min}(x_{NE})$.}

\subsection{Proof of Proposition~\ref{prop:ne_sube} (Nash--WSE threshold)}

\begin{proof}
At $x_{NE}$, $R(x_{NE})=0$. For any player $i$ and deviation
$x_i' \in \Delta(A_i)$,~\eqref{eq:Fa_affine} and~\eqref{eq:Fa0} give
\begin{equation}
\begin{aligned}
&F_\alpha(x_i', x_{-i,NE}) - F_\alpha(x_{NE})\\
&\quad= \bigl(1-n\prem(\alpha-1)\bigr)\bigl[F_\alpha^0(x_i', x_{-i,NE}) - F_\alpha^0(x_{NE})\bigr]\\
&\quad= \bigl(1-n\prem(\alpha-1)\bigr)\bigl([\SW' - \SW(x_{NE})] - (\alpha-1) R'\bigr),
\end{aligned}
\end{equation}
where $\SW' = \SW(x_i', x_{-i,NE})$ and $R' = R(x_i', x_{-i,NE}) \ge 0$ is
the minimal stabilizing subsidy incurred by leaving Nash. Since
$1-n\prem(\alpha-1)>0$, the deviation strictly improves $F_\alpha$ iff
$[\SW'-\SW(x_{NE})] > (\alpha-1)R'$.
If $R'=0$, then $(x_i', x_{-i,NE})$ is also an NE. Such a
deviation fails to improve $F_\alpha$ when $\SW'\le\SW(x_{NE})$, but when
$\SW'>\SW(x_{NE})$ it improves $F_\alpha$ for every $\alpha\ge1$, so
$\alpha_{\min}=+\infty$: a strictly better NE dominates $x_{NE}$ at no
stability cost. Only deviations with $R'>0$ can therefore bind a
finite threshold.

When $R' > 0$ and $\SW' > \SW(x_{NE})$, $F_\alpha$ improves iff
$\alpha-1 < (\SW' - \SW(x_{NE}))/R'$.

Therefore $x_{NE} \in WSE_\alpha(G)$ iff
\begin{equation}
\alpha \geq 1+\sup_{i,\, x_i'} \frac{[\SW' - \SW(x_{NE})]^+}{R'} = \alpha_{\min}(x_{NE}),
\end{equation}
with the ratio $+\infty$ when $R' = 0$, $\SW' > \SW(x_{NE})$ and $0$ when
$R' = 0$, $\SW'\le\SW(x_{NE})$.

\emph{Pure deviations do not suffice.}
$R = B - \SW$ is \emph{piecewise-linear} in $x_i$: each $BR_j = \max_{a_j} u_j(a_j, x_{-j})$ has kinks where the best-response action changes. The ratio $[\SW' - \SW(x_{NE})]/R'$ is a quotient of piecewise-linear functions, so it need not peak at a vertex and can attain its supremum at an interior point of $\Delta(A_i)$.

\emph{Computation.} Binary search on $\alpha$ computes $\alpha_{\min}$
to prescribed precision, each check costing $n$ coordinate
LPs~\eqref{eq:lp} at $x_{-i,NE}$ (the $+\infty$ case above is detected
first).

Equivalently, if $\alpha < \alpha_{\min}$, there exists a deviation with $\SW' - \SW(x_{NE}) > (\alpha-1) R'$, i.e.\ $F_\alpha$ improves.
\end{proof}

\subsection{Proof of Strict Improvement from a Nash Start (Proposition~\ref{prop:unique_nash})}
\label{app:unique_nash}

\begin{proposition}[Strict improvement from a Nash start]\label{prop:unique_nash}
Let $x_{NE}$ be any Nash equilibrium of $G$.
Then:
\begin{enumerate}
\item[(a)] $\alpha_{\min}(x_{NE}) > 1$ if and only if there exists a
  player $i$ and strategy $x_i' \in \Delta(A_i)$ such that
  $\SW(x_i', x_{-i,NE}) > \SW(x_{NE})$.
\item[(b)] For any $\alpha$ with $\alpha \in (1,\,\alpha_{\min}(x_{NE}))$
  and any valid $\prem>0$ ($n\prem(\alpha-1)<1$),
  either $x_{NE}$ is already an $\eps$-WSE (no coordinate raises $F_\alpha$
  by more than $\eps$), or BlockAscent initialized at
  $x_{NE}$ returns $\hat{x}$ with $\SW(\hat{x}) > \SW(x_{NE})$.
\item[(c)] If no single-player deviation from $x_{NE}$ improves $\SW$
  (i.e.\ $x_{NE}$ is a block-coordinate maximum of $\SW$),
  then $x_{NE} \in WSE_\alpha(G)$ for all $\alpha \geq 1$ and valid
  $\prem>0$, and BlockAscent cannot improve welfare via coordinate updates.
\end{enumerate}
\end{proposition}

\begin{proof}
\emph{(a)~$(\Leftarrow)$}
Suppose some player $i$ and $x_i' \in \Delta(A_i)$ satisfy
$\SW(x_i', x_{-i,NE}) > \SW(x_{NE})$.
If $R' = R(x_i', x_{-i,NE}) = 0$, then
$(x_i', x_{-i,NE})$ is another NE with higher welfare, and the convention stated with Proposition~\ref{prop:ne_sube} reads its ratio as
$+\infty$, so $\alpha_{\min}(x_{NE})=+\infty>1$.
Otherwise $R' > 0$, and
$\bigl[\SW' - \SW(x_{NE})\bigr]/R' > 0$,
so $\alpha_{\min} > 1$ by~\eqref{eq:alpha_ne}.
\emph{$(\Rightarrow)$}
If $\alpha_{\min} > 1$, there exists a deviation with
$\bigl[\SW' - \SW(x_{NE})\bigr]/R' > 0$, requiring
$\SW' > \SW(x_{NE})$.

\emph{(b)}
$\alpha < \alpha_{\min}$ implies $x_{NE} \notin WSE_\alpha(G)$
(Proposition~\ref{prop:ne_sube}), so some coordinate deviation raises
$F_\alpha$. If the maximal such raise exceeds $\eps$, BlockAscent (which
terminates by Theorem~\ref{thm:conv}) makes an accepted update off
$x_{NE}$, and every accepted update raises $F_\alpha$, so
$F_\alpha(\hat{x}) > F_\alpha(x_{NE})$, equivalently
$F_\alpha^0(\hat{x}) > F_\alpha^0(x_{NE})$ by~\eqref{eq:Fa_affine}.
Since $R(x_{NE})=0$, this reads
$\SW(\hat{x}) - (\alpha-1)R(\hat{x}) > \SW(x_{NE})$.
Since $R(\hat{x}) \geq 0$ and $\alpha \geq 1$,
$\SW(\hat{x}) \geq \SW(\hat{x}) - (\alpha-1)R(\hat{x}) > \SW(x_{NE})$.
If no coordinate raises $F_\alpha$ by more than $\eps$, the algorithm halts at
$x_{NE}$, which is then an $\eps$-WSE by the termination test.

\emph{(c)}
If $x_{NE}$ is a block-coordinate maximum of $\SW$, then for all $i$ and $x_i'$,
$\SW(x_i', x_{-i,NE}) \leq \SW(x_{NE})$.
Since $R(x_i', x_{-i,NE}) \geq 0 = R(x_{NE})$,~\eqref{eq:Fa0} and~\eqref{eq:Fa_affine} imply
$F_\alpha(x_i', x_{-i,NE}) \leq F_\alpha(x_{NE})$
for all $\alpha \geq 1$ and valid $\prem>0$.
Hence $x_{NE} \in WSE_\alpha(G)$ for all $\alpha \geq 1$.
\end{proof}

\medskip
\phantomsection\label{rem:coord_limit}%
\noindent Condition~(a) fails precisely when welfare improvements require
\emph{simultaneous} multi-player deviations: no single player acting
alone can raise $\SW$, but a joint deviation by two or more can. This standard limitation of block-coordinate methods on non-convex
landscapes \citep{tseng2001} explains why BlockAscent cannot reach
$\OPT$ in all games,
even though a global WSE at $\alpha{=}1$ attains $\OPT$.

\subsection{Global WSEs approach the best Nash equilibrium}
\label{app:alpha_limit}

The limit statement concerns the global, not the local, concept.

\begin{proposition}[Global WSEs approach the best Nash equilibrium]
\label{prop:alpha_limit}
Fix a finite game, let $\SW_{NE}^{*}=\max_{x\in NE(G)}\SW(x)$ be the
best Nash welfare, and for $\alpha>1$ (with any valid $\prem>0$
satisfying $n\prem(\alpha-1)<1$) let $x_\alpha$ be any global WSE.
Then
$R(x_\alpha)\le(\OPT-\SW_{NE}^{*})/(\alpha-1)$,
$\SW_{NE}^{*}\le\SW(x_\alpha)\le\OPT$,
and every accumulation point of global WSEs as $\alpha\to\infty$ is a
Nash equilibrium whose welfare equals $\SW_{NE}^{*}$.
\end{proposition}

\begin{proof}
$F_\alpha$ is continuous on the compact product of mixed-strategy
simplices, so a global WSE exists. A welfare-maximizing Nash
equilibrium $x_{NE}^{*}$ exists as well, since the Nash set is closed
and $\SW$ is continuous. Compare the global WSE with $x_{NE}^{*}$,
where $R(x_{NE}^{*})=0$: global optimality $F_\alpha(x_\alpha)\ge F_\alpha(x_{NE}^{*})$
is equivalent by~\eqref{eq:Fa_affine} to $F_\alpha^0(x_\alpha)\ge F_\alpha^0(x_{NE}^{*})$,
giving directly
\begin{equation}
\SW(x_\alpha)-(\alpha-1)R(x_\alpha)\ \ge\ \SW_{NE}^{*}.
\end{equation}
This is the welfare bound, and with $\SW(x_\alpha)\le\OPT$ it also
gives the bound on $R$. For the limit, let $\alpha_k\to\infty$ with
$x_{\alpha_k}\to x^{*}$ (compactness). $R$ is continuous, and the
bound squeezes $R(x_{\alpha_k})$ to $0$, so $R(x^{*})=0$; the
deviation gains vanish only at Nash profiles, so
$x^{*}$ is Nash. Then
$\SW(x^{*})=\lim_k\SW(x_{\alpha_k})\ge\SW_{NE}^{*}$, while
$\SW\le\SW_{NE}^{*}$ on the Nash set, so $\SW(x^{*})=\SW_{NE}^{*}$.
\end{proof}

\section{Convergence and Complexity}
\label{app:convergence}

We prove Theorem~\ref{thm:conv} and Proposition~\ref{prop:welfare},
the CLS-hardness of the succinct exact mixed problem,
Theorems~\ref{thm:np} and~\ref{thm:pls} (the succinct complexity results of
Section~\ref{sec:complexity}), and Theorems~\ref{thm:explicit_local}
and~\ref{thm:explicit_global} (explicit-table complexity), and we study the
local WSE's initialization dependence empirically
(Appendix~\ref{app:random}).

\subsection{Input encodings: explicit tables and succinct descriptions}
\label{app:d_succinct}
Complexity statements depend on how the $n$-player game is encoded.
An \emph{explicit payoff table} lists the payoffs of all
$M=\prod_i|A_i|$ pure action profiles; its input length is at least $nM$,
exponential in $n$, so polynomial time in the input length permits scanning
the entire table (making pure WSEs and global $\alpha{=}1$ optimization
polynomial-time solvable, whereas mixed local/global equilibria retain the
subtle $n{=}2$ vs.\ $n{\ge}3$ structure proved in
Appendix~\ref{app:explicit_complexity}; the two open $n{=}2$ explicit-table
cells for fixed rational $\alpha>1$ are whether exact mixed WSE is in P or
CLS-hard and whether global $F_\alpha$ maximization is in P or NP-hard).
A \emph{succinct description} instead specifies the
game by a polynomial-size object from which payoffs are
polynomial-time evaluable; our hardness reductions use polynomial-size
edge-list descriptions (Theorems~\ref{thm:np} and~\ref{thm:pls}, giving
the graph plus, for each edge, a rational weight and the index of the
player owning it, of size $O(|V|+|E|)$ plus weight bit lengths) and
succinct congestion-game encodings (Appendix~\ref{app:mixed_cls}), and
complexity is measured against that compact input, where the table
cannot be expanded. When each
player owns only its incident edges, the edge-list encoding is a graphical game in
the standard sense; the reassignment in the proof of
Theorem~\ref{thm:pls} hands edges to third vertices, which the
edge-list description still encodes in polynomial space. This is
the standard input model for computational results on multi-player
games; see \citet{papadimitriou2008} and the textbook edited by
\citet{nisan2007}. Our positive results need no such convention for
an explicit payoff table: each coordinate LP has size polynomial in
$n$ and $|A_i|$. Under a succinct
encoding they additionally require expected payoffs to be computable
from the description in polynomial time, which holds for both the
edge-list and congestion-game encodings above.

Finally, by~\eqref{eq:Fa_affine}, for every valid rational $\prem>0$
satisfying $n\prem(\alpha-1)<1$ (of polynomial bit length),
$F_\alpha(x)=(1-n\prem(\alpha-1))F_\alpha^0(x)-n\prem(\alpha-1)(C_\alpha+1)$
is a strictly positive affine transformation of the $\prem\to 0^+$
baseline $F_\alpha^0(x)=\SW(x)-(\alpha-1)R(x)$ with slope
$1-n\prem(\alpha-1)\in(0,1]$. Consequently, the exact local, pure, and
global WSE sets of $F_\alpha$ coincide identically with those of
$F_\alpha^0$, independent of $\prem$ and $C_\alpha$, while approximate
tolerances scale only by $1-n\prem(\alpha-1)$. Likewise, by
Theorem~\ref{thm:potential_equiv}, an $\eps$-WSE of $F_\alpha$ is
identically a $\bigl(\frac{\prem}{1-n\prem(\alpha-1)}\eps\bigr)$-NE of
the induced exact potential game $([n],\{\Delta(A_i)\},\{U_i\})$.

\subsection{Convergence and finite-precision implementation (Theorem~\ref{thm:conv}, Proposition~\ref{prop:welfare})}

\noindent\textbf{Theorem~\ref{thm:conv} (convergence of BlockAscent,
restated).} {\itshape Given $G$, $\alpha \geq 1$, any rational $\prem>0$
with $n\prem(\alpha-1)<1$, $\eps>0$, and any
start $x^{(0)}\in\mathcal{X}$, Algorithm~\ref{alg:lpbca} has:
{\rm (a)}~every accepted update strictly increases $F_\alpha$, so
cycling cannot occur, and at termination no coordinate improves
$F_\alpha$ by more than $\eps$: the output is an $\eps$-WSE;
{\rm (b)}~each sweep solves at most $n$ coordinate LPs of size
$O(\sum_j|A_j|+n)$, each constructible and solvable in polynomial
time given an explicit payoff table, or a succinct description
from which its coefficients are computable in polynomial time;
when payoffs lie in $[0,1]$ and $\alpha$ is a fixed rational, at
most $\lfloor 2\alpha n/\eps\rfloor$ updates are accepted, for
$O(n^2/\eps)$ LPs in exact arithmetic; from any rational start the
polynomial-bit implementation below outputs an $\eps$-WSE in total
time polynomial in the input size and $1/\eps$;
for general payoffs, with $U_{\max}:=\max_{i,a}|u_i(a)|$ and
$K^*:=\lfloor 2\alpha\, nU_{\max}/\eps\rfloor$ accepted updates,
the bound is polynomial in $n$ and $1/\eps$ and pseudopolynomial
in the \emph{values} of $\alpha$ and $U_{\max}$, not their bit
lengths.}

\begin{proof}
By Theorem~\ref{thm:potential_equiv}, strategy selection over
$\mathcal{X}$ induces the exact potential game $([n],\{\Delta(A_i)\},\{U_i\})$
with potential $\prem F_\alpha^0$ (equivalently
$\frac{\prem}{1-n\prem(\alpha-1)}F_\alpha$ up to an additive constant),
and each coordinate update solves
$\max_{x_i} F_\alpha(\cdot,x_{-i})$ (equivalently
$\max_{x_i} F_\alpha^0(\cdot,x_{-i})$ by~\eqref{eq:Fa_affine}), a best
response in that potential game, so $F_\alpha$ strictly
increases and cannot cycle; this is part~(a), and at termination
$\Delta F_i \leq \eps$ for all $i$ is the $\eps$-WSE condition.

\paragraph{Part (b).}
Each update satisfies $F_\alpha^{(k+1)} = F_\alpha^{(k)} + \Delta F_i
> F_\alpha^{(k)} + \eps$. Since $|\SW| \le nU_{\max}$ and
$0 \le R(x) = B(x)-\SW(x) \le 2nU_{\max}$, the baseline
$F_\alpha^0(x)=\SW(x)-(\alpha-1)R(x)$ lies
in $\bigl[-(2\alpha-1)nU_{\max},\; nU_{\max}\bigr]$, whose span is
$2\alpha\,nU_{\max}$. By~\eqref{eq:Fa_affine} with
$0<1-n\prem(\alpha-1)\le 1$, the span of $F_\alpha$ is
$(1-n\prem(\alpha-1))\cdot 2\alpha\,nU_{\max}\le 2\alpha\,nU_{\max}$.
Thus at most $K^*$ updates occur; as
Algorithm~\ref{alg:lpbca} restarts the sweep after each accepted update,
sweeps number at most $K^*{+}1$ (the last rejects every update), for
at most $n(K^*{+}1)$ LPs in total. At termination, $\Delta F_i \leq \eps$
for all $i$, which is the $\eps$-WSE condition.

\paragraph{Polynomial time in the normalized regime.}
With payoffs in $[0,1]$ and a fixed rational $\alpha \ge 1$
(normalized payoffs as in \citet{daskalakis2009}), $U_{\max}{=}1$: at most
$\lfloor 2\alpha n/\eps\rfloor$ updates are accepted and the run
solves $O(n^2/\eps)$ coordinate LPs, a count independent of the
number $M$ of profiles. This count is in exact arithmetic; a
polynomial-bit implementation, started from any rational point
(whose encoding, together with the rational $\prem$, is part of the input size), keeps the $\eps$
guarantee as follows. Solve each coordinate LP~\eqref{eq:lp} (maximizing
$F_\alpha^0(\cdot,x_{-i})$) to additive value precision
$\eps/8$, round the returned block to a fixed rational grid with
$\ell_1$ error at most $\eps/(16\alpha n)$ (a mesh polynomial in
$n$, $|A_i|$, $\alpha$, and $1/\eps$), and accept only when the
rounded candidate's gain in $F_\alpha$, evaluated in exact rational arithmetic
via~\eqref{eq:Fa0} and~\eqref{eq:Fa_affine} as
$\Delta F_i=(1-n\prem(\alpha-1))\bigl[F_\alpha^0(x_i',x_{-i})-F_\alpha^0(x)\bigr]$
(independent of $C_\alpha$, and polynomial: each block coordinate is
either an input rational or a grid rational, so every iterate
and evaluation has polynomially bounded bit length), exceeds $\eps/2$.
With payoffs in $[0,1]$, each expected payoff is $1$-Lipschitz per block in $\ell_1$,
so $F_\alpha^0=\alpha\,\SW-(\alpha-1)B$ is $2\alpha n$-Lipschitz in each
coordinate block, and since $0<1-n\prem(\alpha-1)\le 1$, $F_\alpha$ is
likewise $2\alpha n$-Lipschitz in each coordinate block. Hence the LP
solution is within $(1-n\prem(\alpha-1))\eps/8\le\eps/8$ of the block
optimum of $F_\alpha$, and the rounded candidate is within a further
$\eps/8$ of the LP solution. An accepted update therefore improves the true
$F_\alpha$ by at least $\eps/2$, so at most $\lfloor 4\alpha n/\eps\rfloor$
updates are accepted; and when no rounded candidate gains more than $\eps/2$,
every true coordinate gain is at most $\eps/2+\eps/4<\eps$, so the output is
an $\eps$-WSE. Because the grid is fixed, the bit lengths of all
intermediate rationals stay polynomial, and the total running
time is polynomial in the input size and $1/\eps$.
\end{proof}

\noindent\textbf{Proposition~\ref{prop:welfare} (welfare
non-regression, restated).} {\itshape If BlockAscent is initialized at
any $x^{(0)}\in\mathcal{X}$ (for any valid $\prem>0$ with
$n\prem(\alpha-1)<1$), the output $\hat{x}$ satisfies
$\SW(\hat{x}) \geq \SW(x^{(0)})-(\alpha-1)\,R(x^{(0)})$.
In particular, initialization at a Nash equilibrium $x_{NE}$ gives
$\SW(\hat{x}) \geq \SW(x_{NE})$.}

\begin{proof}
Monotone ascent gives $F_\alpha(\hat{x}) \geq F_\alpha(x^{(0)})$, which
by~\eqref{eq:Fa_affine} (since $1-n\prem(\alpha-1)>0$) is equivalent to
$F_\alpha^0(\hat{x}) \geq F_\alpha^0(x^{(0)})$, that is,
$\SW(\hat{x})-(\alpha-1)R(\hat{x})\ge \SW(x^{(0)})-(\alpha-1)R(x^{(0)})$.
Since $R(\hat{x})\ge 0$ and $\alpha\ge 1$,
$\SW(\hat{x}) \ge \SW(\hat{x})-(\alpha-1)R(\hat{x}) \ge \SW(x^{(0)}) - (\alpha-1)R(x^{(0)})$.
At a Nash start $R(x_{NE})=0$, so $\SW(\hat{x}) \geq \SW(x_{NE})$; a
$\delta$-approximate Nash start has $R(x^{(0)}) = \sum_i g_i(x^{(0)}) \leq n\delta$.
\end{proof}

\subsection{Exact mixed-WSE hardness}
\label{app:mixed_cls}

\begin{figure*}[t]
\centering
\includegraphics[width=0.92\textwidth]{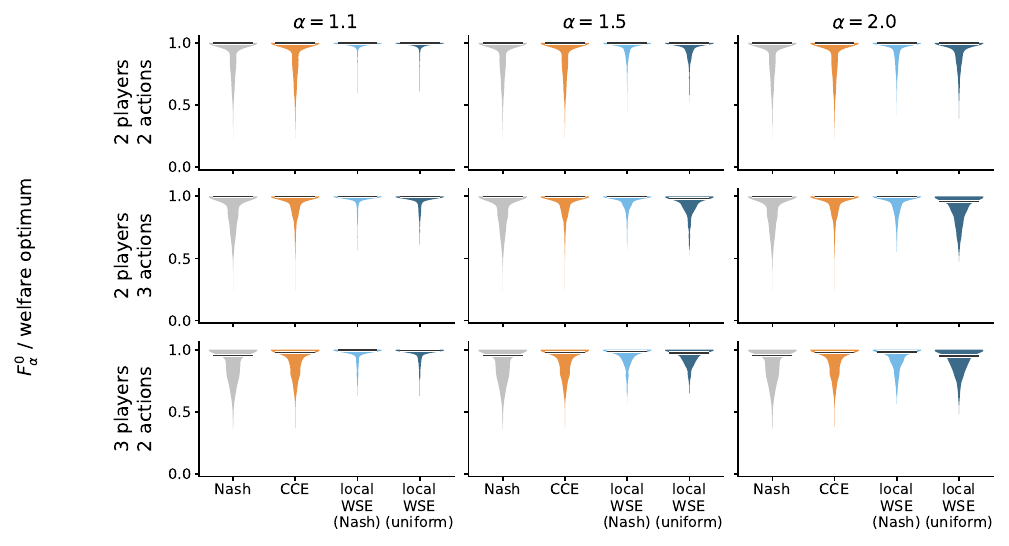}
\caption{Baseline net social value $F_\alpha^0=\SW-(\alpha-1)R$ at the
Nash profile, at the welfare-maximizing CCE (a free device, so its
baseline value is its $\SW$), at the local WSE reached from the Nash
start, and at the local WSE reached from the uniform start, relative to
the welfare optimum (the maximum of $\SW$ over pure profiles), on
uniform random games (at Nash, $R=0$ and $F_\alpha^0=\SW$; by~\eqref{eq:Fa_affine},
exact WSE endpoints are invariant across all valid $\prem>0$).
Rows are game classes (players; actions per player),
columns are $\alpha$; the horizontal bar in each violin marks the
median.}
\label{fig:welfare}
\end{figure*}

We first establish hardness for the approximate mixed problem for every
fixed rational $\alpha\ge 1$, then state the exact-output claim under the
convention of this appendix. Given an $n$-player exact potential game
with potential $\Phi$ (throughout, \emph{potential game} means an exact
potential game in the sense of \citet{monderer1996}), form the
$(n{+}1)$-player game $G'$ in which players $1,\ldots,n$ keep their
action sets $A_1,\ldots,A_n$ and receive identically zero payoff
$u_i'(a)\equiv 0$, while a dummy observer player $n{+}1$ has action set
$A_{n+1}=\{0,1\}$ and receives $u_{n+1}'(a)=\Phi(a_1,\ldots,a_n)$,
independent of $a_{n+1}$. For every mixed profile
$x=(x_1,\ldots,x_n,x_{n+1})\in\mathcal{X}'$, each $i\in[n]$ satisfies
$BR_i'(x_{-i})=u_i'(x)=0$, and player~$n{+}1$'s payoff does not depend
on $x_{n+1}$ so $BR_{n+1}'(x_{-(n+1)})=u_{n+1}'(x)=\Phi(x_1,\ldots,x_n)$
(with $\Phi$ read through its multilinear extension). Hence
$R(x)\equiv 0$ identically on $\mathcal{X}'$, and simultaneously for
every $\alpha\ge 1$ and every valid rational $\prem>0$ satisfying
$(n+1)\prem(\alpha-1)<1$,~\eqref{eq:Fa0} and~\eqref{eq:Fa_affine} give
\begin{equation*}
\begin{aligned}
F_\alpha^0(x) &= \SW'(x)-(\alpha-1)R(x) = \Phi(x_1,\ldots,x_n),\\
F_\alpha(x) &= \bigl(1-(n+1)\prem(\alpha-1)\bigr)\Phi(x_1,\ldots,x_n)\\
&\quad - (n+1)\prem(\alpha-1)(C_\alpha+1).
\end{aligned}
\end{equation*}
In an exact potential game $u_i=\Phi+d_i$ with $d_i$ independent of
$i$'s action, unilateral deviation gains in $u_i$ and in $\Phi$ are
identical; player~$n{+}1$'s deviations leave $F_\alpha$ unchanged.
Consequently, for every $\alpha\ge 1$, every valid rational $\prem>0$
of polynomial bit length (e.g.\ $\prem=\frac{1}{2(n+1)\alpha}$), and
every $\eps'\ge 0$, setting $\eps:=\bigl(1-(n+1)\prem(\alpha-1)\bigr)\eps'$
(polynomial bit length in binary), a profile
$(x_1,\ldots,x_n,x_{n+1})$ is an $\eps$-WSE of $G'$ iff
$(x_1,\ldots,x_n)$ is an $\eps'$-NE of the source potential game.

The source class is congestion games \citep{rosenthal1973} in a succinct
encoding (a polynomial facility set $E$, explicitly listed action sets
$A_i\subseteq 2^E$, and rational facility cost functions $c_e$). For any
mixed profile $x$ of rational probabilities, each facility load
$n_e(a)=\sum_{i=1}^n\mathbf{1}\{e\in a_i\}$ is a sum of $n$ independent
Bernoulli indicators, so its exact distribution
$\Pr_{a\sim x}[n_e(a)=k]$ ($0\le k\le n$) is computable in $O(n^2)$
arithmetic operations by dynamic programming; hence Rosenthal's
potential $\Phi(x)=-\sum_{e\in E}\sum_{k=0}^n\bigl(\sum_{r=1}^k c_e(r)\bigr)\Pr_{a\sim x}[n_e(a)=k]$
(and therefore every expected payoff of $G'$) is polynomial-time
computable in exact rational arithmetic. Because computing a mixed
$\eps$-NE of a succinct congestion game is CLS-complete already at
binary-encoded $\eps$ \citep{babichenko2021,fearnley2022}, computing a
mixed $\eps$-WSE with binary-encoded $\eps$ under succinct descriptions
is CLS-hard for every fixed rational $\alpha\ge 1$; no exact-output
convention is needed, since the output is the mixed profile itself.

This does not contradict Theorem~\ref{thm:conv}, whose running time
is polynomial in $1/\eps$: a binary-encoded $\eps$ may be
exponentially small in the input length, while inverse-polynomial
$\eps$ keeps it polynomial.
The exact-output task is distinct from the $\eps$-WSE task above: under
the convention that a solution's induced expected payoffs are evaluable
exactly (rational or algebraic, not floating point), setting $\eps{=}0$ in
the same reduction establishes
CLS-hardness of exact mixed-WSE computation under succinct descriptions
for every fixed rational $\alpha\ge 1$. Whether succinct
exact mixed-WSE computation belongs to CLS (as proved for explicit
two-player games in Theorem~\ref{thm:explicit_local}(2)) remains open.

\subsection{Global optimization: NP-hardness (Theorem~\ref{thm:np})}

\noindent\textbf{Theorem~\ref{thm:np} (NP-hardness, restated).}
{\itshape Maximizing $F_\alpha(x)$ over $x \in \mathcal{X}$ is NP-hard
as a function of $n$ (for fixed $m \geq 2$) for every fixed rational
$\alpha \geq 1$, under a succinct description (a polynomial-size
encoding such as a graphical game, not an explicit table).}

\begin{proof}
Fix any rational $\alpha \geq 1$, any valid polynomial-bit rational
$\prem>0$ ($n\prem(\alpha-1)<1$), and a polynomial-bit shift constant
$C_\alpha$ defined by~\eqref{eq:C_shift}. Given an undirected graph
$G = (V,E)$, let the $n=|V|$ players be the vertices, with actions
$A_v = \{0,1\}$ and payoffs
$u_v(a) = |\{v': (v,v') \in E,\, a_v \neq a_{v'}\}|$.
Each cut edge contributes $2$ to $\SW$, so $\SW(a)=2\cdot\mathrm{cut}(a)$
for pure profiles and $\SW(x)\le 2\cdot\mathrm{MaxCut}(G)$ for every
mixed profile $x$. Since $R(x)\ge 0$ and $\alpha\ge 1$,
\begin{equation}
F_\alpha^0(x) = \SW(x)-(\alpha-1)R(x) \le 2\cdot\mathrm{MaxCut}(G).
\end{equation}
A Max-Cut profile $a^*$ is a pure Nash equilibrium: flipping one vertex
cannot raise the cut, and player $v$'s payoff gain from flipping equals
the cut's gain on its incident edges. Hence $R(a^*)=0$ and
$F_\alpha^0(a^*)=2\cdot\mathrm{MaxCut}(G)$,
which equals $\max_x F_\alpha^0(x)$ for every fixed $\alpha\ge 1$.
By~\eqref{eq:Fa_affine}, $\max_x F_\alpha(x)=(1-n\prem(\alpha-1))\cdot 2\,\mathrm{MaxCut}(G)-n\prem(\alpha-1)(C_\alpha+1)$.
Deciding whether
$\max_x F_\alpha(x) \ge (1-n\prem(\alpha-1))\cdot 2K - n\prem(\alpha-1)(C_\alpha+1)$
decides $\mathrm{MaxCut}(G)\geq K$, which is NP-hard \citep{karp1972}; the game
construction runs in $O(n^2)$.
\end{proof}

\subsection{Pure WSE: PLS-completeness (Theorem~\ref{thm:pls})}

\noindent\textbf{Theorem~\ref{thm:pls} (PLS-completeness, restated).}
{\itshape For every fixed rational $\alpha\geq1$, computing a
pure WSE (definition in Appendix~\ref{app:pure}) under a
succinct description is PLS-complete.}

\begin{proof}
Hardness, as in Theorem~\ref{thm:np}, concerns the succinct
descriptions of Appendix~\ref{app:d_succinct}: under an explicit payoff table
the problem is in P, so the reduction below uses the edge-list
description, of size $O(|V|+|E|)$ plus the bit lengths of the
weights.

\emph{Membership.} A solution is a pure profile, one action index per
player. The input is as in Appendix~\ref{app:d_succinct}, with
explicitly enumerable action sets and rational payoffs, $\alpha$, valid
$\prem>0$ ($n\prem(\alpha-1)<1$), and polynomial-bit $C_\alpha$,
so every quantity below is a rational of
polynomially many bits. At a pure profile, $\SW$ is a sum of $n$ payoff
entries and each $BR_i$ a maximum over $|A_i|$ of them, so $R=B-\SW$,
$F_\alpha^0=\SW-(\alpha-1)R$, and
$F_\alpha=(1-n\prem(\alpha-1))F_\alpha^0-n\prem(\alpha-1)(C_\alpha+1)$
are polynomial-time computable, as
they are at any $(a_i',a_{-i})$. The pure-WSE condition is $\sum_i(|A_i|-1)$
evaluations of this kind, so local optimality is certified, or an
improving deviation exhibited, in polynomial time. Local search on
$A$ with single-player deviations and measure $F_\alpha$, started
anywhere, is therefore a PLS problem \citep{johnson1988}.

\emph{Hardness.} We reduce from weighted Max-Cut under FLIP: given an
undirected graph with rational edge weights, find a cut no single
vertex flip improves. This problem is PLS-complete
\citep{schaeffer1991}. Let the players be the vertices with
$A_v=\{0,1\}$ and
$u_v(a)=\sum_{v':\,(v,v')\in E,\;a_v\neq a_{v'}} w_{vv'}$,
the total weight of $v$'s cut edges; Theorem~\ref{thm:np} is the
unweighted case $w\equiv1$, and the description has size
$O(|V|+|E|)$ plus the bit lengths of the weights. At $\alpha{=}1$,
$F_1=F_1^0=\SW=2\sum_{e\in\mathrm{cut}(a)}w_e$ is twice the cut weight, so
the pure-WSE condition at $\hat a$ is exactly FLIP local optimality
of the cut $\hat a$. The map is the
identity, so a polynomial-time algorithm finding a pure WSE would find
a FLIP-local optimum: the problem is PLS-hard at $\alpha{=}1$.

The identity $F_1^0=\SW=2\sum_{e\in\mathrm{cut}(a)}w_e$ is specific to
$\alpha{=}1$: at $\alpha{>}1$ the exploitability term $R$ is no longer
an affine function of the cut weight, and the FLIP reduction above
does not transfer. Hardness at $\alpha{>}1$ follows from reassigning
edge ownership. Give each edge $(i,j)$ to its lowest-indexed third
vertex $t\in V\setminus\{i,j\}$ (possible whenever $|V|\ge3$; smaller
instances are trivial), write $E_t$ for the edges assigned to $t$,
and let $u_t(a)=\sum_{(i,j)\in E_t,\;a_i\neq a_j} w_{ij}$, the total
weight of $t$'s edges that cross the cut; the description is again
the edge list, of size $O(|V|+|E|)$ plus the bit lengths of the
weights (each $u_t$ then depends on the actions of $i$ and $j$,
which need not be $t$'s graphical neighbors). Each $u_t$ is independent of
$a_t$, so $BR_t(x_{-t})=u_t(x)$ at every profile and $R\equiv0$; hence
$F_\alpha^0(a)=\SW(a)$ and
$F_\alpha(a)=(1-n\prem(\alpha-1))\SW(a)-n\prem(\alpha-1)(C_\alpha+1)$
at every pure profile, simultaneously for every $\alpha\ge1$ and valid
$\prem>0$.
Each edge is counted once in $\SW$ and $1-n\prem(\alpha-1)>0$, so a
unilateral change by $v$ raises $F_\alpha$ iff it raises the cut weight,
and the pure-WSE condition is again FLIP local optimality. The map is the
identity, so a polynomial-time algorithm finding a pure WSE at any fixed
$\alpha\ge1$ would find a FLIP-local optimum: with the
membership above, the problem is PLS-complete for every fixed $\alpha\ge1$.
\end{proof}

\begin{remark}[The approximate pure problem]\label{rem:pure_eps}%
For a numerically specified $\eps>0$, the pure problem is in~P:
local search that accepts a flip only when it raises $F_\alpha$
by more than $\eps$ terminates at a pure $\eps$-WSE after at
most $\lfloor 2\alpha n/\eps\rfloor$ accepted flips for payoffs
in $[0,1]$ (each accepted flip raises $F_\alpha$ by more than
$\eps$, the range of $F_\alpha$ is $(1-n\prem(\alpha-1))\cdot 2\alpha n\le 2\alpha n$,
and each step evaluates all unilateral deviations in polynomial time, as
in the membership argument above); this is the counting argument
of Theorem~\ref{thm:conv} with coordinate LPs replaced by flips.
As in Appendix~\ref{app:mixed_cls}, this bound is polynomial in $1/\eps$:
a binary-encoded $\eps$ may be exponentially small in the input length,
making the runtime pseudopolynomial in the bit length.
\end{remark}

\subsection{Explicit-table complexity (Theorems~\ref{thm:explicit_local} and~\ref{thm:explicit_global})}
\label{app:explicit_complexity}

We now prove the explicit-table classification of Section~\ref{sec:complexity},
where input size is $\Omega(nM)$ with $M=\prod_i |A_i|$, $\alpha\ge 1$
is a fixed rational, and $\prem>0$ is any valid polynomial-bit rational
satisfying $n\prem(\alpha-1)<1$ (with polynomial-bit $C_\alpha$
from~\eqref{eq:C_shift}). Throughout, put $\beta:=\alpha-1\ge 0$, so
$F_\alpha^0(x)=\SW(x)-\beta R(x)=\alpha\,\SW(x)-\beta B(x)$ and
$F_\alpha(x)=(1-n\prem\beta)F_\alpha^0(x)-n\prem\beta(C_\alpha+1)$
by~\eqref{eq:Fa_affine}. Because $1-n\prem\beta\in(0,1]$ is strictly
positive, $F_\alpha$ and $F_\alpha^0$ share identical exact local and
global WSE sets.

\paragraph{Polynomial-time explicit cases (Theorem~\ref{thm:explicit_local}(1)).}
(i)~To verify whether a given rational profile $x$ is an $\eps$-WSE,
solve the $n$ coordinate LPs~\eqref{eq:lp} (each having $O(\sum_j |A_j|+n)$
variables/constraints with coefficients computed by scanning at most $M$
table entries) and test whether every scaled block improvement
$(1-n\prem\beta)[F_\alpha^0(x_i^*,x_{-i})-F_\alpha^0(x)]$ is at most $\eps$.
(ii)~To find a pure WSE or the best pure profile, scan all $M$ pure
profiles in $O(M\sum_i |A_i|)$ arithmetic operations.
(iii)~At $\alpha{=}1$ ($\beta{=}0$), $F_1(x)=F_1^0(x)=\SW(x)$ is multiaffine in $(x_1,\ldots,x_n)$,
so its global maximum over the product simplex $\mathcal{X}$ is attained at a
pure profile $a^*\in A$ (maximizing over one player's simplex at a time
yields a vertex); scanning all $M$ table entries finds $a^*$, which is
an exact global (and hence local) WSE.

\paragraph{Auxiliary $2n$-player game $H$ and general $n{\ge}3$ FIXP membership (Theorem~\ref{thm:explicit_local}(3)).}
Assume $\beta=\alpha-1>0$. Form an explicit $2n$-player normal-form game
$H$ with players $X_1,\ldots,X_n$ and $P_1,\ldots,P_n$, where both $X_i$
and $P_i$ have action set $A_i$ and payoffs over mixed profiles
$(x,p)\in\mathcal{X}\times\mathcal{X}$ given by
\begin{equation}
\label{eq:aux_H}
\begin{aligned}
U_{X_i}(x,p)&=\alpha\,\SW(x)-\beta\sum_{j\neq i}\E_{p_j}[u_j(p_j,x_{-j})],\\
U_{P_i}(x,p)&=\beta\,\E_{p_i}[u_i(p_i,x_{-i})].
\end{aligned}
\end{equation}
Each payoff is multilinear across the $2n$ action blocks, with explicit
rational table of size at most $M^2$ computable in polynomial time from
$G$'s explicit tables and $\alpha$.

We verify two implications:
\begin{enumerate}
\item \emph{Exact projection ($\mathrm{NE}(H)\implies WSE_\alpha(G)$, all $n$):}
If $(x^*,p^*)\in NE(H)$, then since $\beta>0$ each $P_j$ best-responds to $x_{-j}^*$, so
$\beta\,\E_{p_j^*}[u_j(p_j^*,x_{-j}^*)]=\beta\,BR_j(x_{-j}^*)$. For any player~$i$ and
any $x_i'\in\Delta(A_i)$, $X_i$'s Nash inequality gives
\begin{equation*}
\begin{aligned}
&\alpha\,\SW(x^*)-\beta\sum_{j\neq i}BR_j(x_{-j}^*)\\
&\qquad\ge \alpha\,\SW(x_i',x_{-i}^*)-\beta\sum_{j\neq i}\E_{p_j^*}[u_j(p_j^*,(x_i',x_{-i}^*)_{-j})].
\end{aligned}
\end{equation*}
Because $-\beta<0$ and $\E_{p_j^*}[u_j(p_j^*,\cdot)]\le BR_j(\cdot)$
everywhere, the right-hand side is at least
$\alpha\,\SW(x_i',x_{-i}^*)-\beta\sum_{j\neq i}BR_j((x_i',x_{-i}^*)_{-j})$.
Subtracting $\beta\,BR_i(x_{-i}^*)$ (independent of $x_i'$) from both
sides gives $F_\alpha^0(x^*)\ge F_\alpha^0(x_i',x_{-i}^*)$ by~\eqref{eq:Fa0},
and hence $F_\alpha(x^*)\ge F_\alpha(x_i',x_{-i}^*)$ by~\eqref{eq:Fa_affine}. Thus
$x^*\in WSE_\alpha(G)$.
\item \emph{Approximate projection (all $n$):}
If $(x^*,p^*)$ is an $\eps$-NE of $H$, then each $P_j$ satisfies
$\beta\,\E_{p_j^*}[u_j(p_j^*,x_{-j}^*)]\ge \beta\,BR_j(x_{-j}^*)-\eps$ (incurring at
most $(n-1)\eps$ slack on the left-hand side of $X_i$'s inequality)
and $X_i$'s own $\eps$-best-response inequality adds $\eps$, giving
$F_\alpha^0(x_i',x_{-i}^*)-F_\alpha^0(x^*)\le n\eps$ and thus
$F_\alpha(x_i',x_{-i}^*)-F_\alpha(x^*)\le (1-n\prem\beta)n\eps\le n\eps$, so
$x^*$ is an $(n\eps)$-WSE.
\end{enumerate}
Since computing an exact NE of an explicitly given finite game lies in
FIXP \citep{etessami2010}, exact mixed WSE computation under explicit
tables lies in FIXP for every fixed $n\ge 3$ (and all rational $\alpha\ge 1$).

\paragraph{Two-player biconditional, CLS membership, and rational certificates (Theorem~\ref{thm:explicit_local}(2)).}
For $n{=}2$ with payoff matrices $M_1,M_2\in\mathbb{Q}^{p\times q}$ and $\beta>0$,
$H$ is a $4$-player \emph{polymatrix} game with team $\{X_1,X_2\}$
(identical-interest edge payoff $\alpha(M_1+M_2)$) and independent adversaries $P_1,P_2$
(strictly zero-sum adversarial edges $P_1\leftrightarrow X_2$ with matrix $\beta M_1$ and
$P_2\leftrightarrow X_1$ with matrix $\beta M_2^\top$; zero elsewhere and no
$P_1\leftrightarrow P_2$ edge). Writing $x=(x_1,x_2)\in\Delta(A_1)\times\Delta(A_2)$,
we prove the converse ($x^*\in WSE_\alpha(G)\implies\exists p^*, (x^*,p^*)\in NE(H)$):
At a local WSE $x^*=(x_1^*,x_2^*)$, $x_1^*$ maximizes
$x_1\mapsto \alpha x_1^\top(M_1+M_2)x_2^* - \beta\max_{q\in\Delta(A_2)}x_1^\top M_2 q
= \min_{\mu_2\in\Delta(A_2)} x_1^\top[\alpha(M_1+M_2)x_2^* - \beta M_2\mu_2]$.
Since this is a concave piecewise-linear function (a finite minimum of linear
functions over the pure vertices of $\Delta(A_2)$), KKT / superdifferential
optimality at $x_1^*$ yields an active best-response mixture
$\mu_2^*\in\argmax_{q\in\Delta(A_2)} x_1^{*\top} M_2 q$ such that $x_1^*$
maximizes the linearized objective $x_1^\top[\alpha(M_1+M_2)x_2^* - \beta M_2\mu_2^*]$
over $\Delta(A_1)$. Symmetrically, block optimality of $x_2^*$ yields an active
$\mu_1^*\in\argmax_{p\in\Delta(A_1)} p^\top M_1 x_2^*$ such that $x_2^*$
maximizes $x_2^\top[\alpha(M_1+M_2)^\top x_1^* - \beta M_1^\top \mu_1^*]$. Setting
$(p_1^*,p_2^*)=(\mu_1^*,\mu_2^*)$ satisfies all four NE conditions of $H$
simultaneously because $P_1$ does not appear in $U_{X_1}$ and $P_2$ does not
appear in $U_{X_2}$.

This places $H$ in the two-team zero-sum polymatrix class with independent
adversaries of \citet{hollender2024}, whose quadratic program (Theorem~4.1 and Claim~4.1)
\begin{equation*}
\begin{aligned}
\min_{x\in\mathcal{X},\,\gamma\in\mathbb{R}^2}\;\;
&-\alpha\,x_1^\top(M_1+M_2)x_2 + \gamma_1 + \gamma_2\\
\text{s.t.}\;\;
&\gamma_1\ge\beta(M_1 x_2)_{k_1},\;\; \gamma_2\ge\beta(M_2^\top x_1)_{k_2}\;\;(\forall k_1,k_2),\\
&\gamma_1\le K_0,\;\; \gamma_2\le K_0
\end{aligned}
\end{equation*}
(for any strict upper bound $K_0$ on the right-hand sides over $\mathcal{X}$,
keeping the polytope bounded without binding at any KKT point)
has minimum value
$-\bigl[\alpha\,\SW(x_1,x_2)-\beta B(x_1,x_2)\bigr] = -F_\alpha^0(x_1,x_2)$
over $\gamma_1,\gamma_2$ (sharing identical local and global optima with
$-F_\alpha$ by~\eqref{eq:Fa_affine}). Theorem~4.1 of \citet{hollender2024} places
computing an exact Nash equilibrium of $H$ in CLS (by rounding an
exponentially accurate KKT point to an exact one and solving an LP for
multipliers); the coordinate projection $(x^*,p^*)\mapsto x^*$ immediately
transports CLS membership to exact mixed WSE at $n{=}2$, while the
converse above shows the projection is surjective onto $WSE_\alpha(G)$
(at $\alpha{=}1$, a pure welfare maximizer already provides a
polynomial-time rational exact WSE by Theorem~\ref{thm:explicit_local}(1),
placing the $\alpha{=}1$ case in $\mathrm{P}\subseteq\mathrm{CLS}$). Moreover, because
$H$ is polymatrix, fixing the supports of $(x^*,p^*)$ turns the NE conditions
into a linear rational feasibility system; every nonempty bounded face
admits a rational vertex whose coordinate bit lengths are polynomial in $p,q$,
the payoff bit lengths, and $\alpha$ by Hadamard's determinant bound, yielding
polynomial-bit rational WSE certificates $x^*$.

\paragraph{Failure of the $H$-converse for $n\ge 3$.}
At $n\ge 3$, $P_1$ enters both $U_{X_2}$ and $U_{X_3}$, so a kink of $BR_1$
can demand incompatible tie-breaking mixtures. Consider the $3$-player,
$2$-action game ($A_i=\{0,1\}$) at $\alpha{=}2$ ($\beta{=}1$) with
payoffs $u(0,1,0)=(1,-3/5,0)$, $u(1,1,0)=(-1,1,0)$,
$u(0,0,1)=(-1,0,7/5)$, $u(1,0,1)=(1,-10,0)$, $u(0,1,1)=(0,0,7/5)$,
$u(1,0,0)=(0,-5,0)$, and $u(0,0,0)=u(1,1,1)=(0,0,0)$.
First, $x^*=(0,0,0)$ is an exact local WSE: evaluating $F_2^0=2\SW-B$ along
each coordinate slice yields
\begin{itemize}
\item $F_2^0(t,0,0)=-10t-\max\{0,\tfrac{7}{5}(1-t)\}-\max\{-5t,\tfrac{8t-3}{5}\}$,
which equals $-\tfrac{18}{5}t-\tfrac{7}{5}\le -\tfrac{7}{5}$ on $t\in[0,\tfrac{1}{11}]$
and $-\tfrac{51}{5}t-\tfrac{4}{5}\le -\tfrac{7}{5}$ on $t\in[\tfrac{1}{11},1]$;
\item $F_2^0(0,t,0)=\tfrac{4}{5}t-t-0-\tfrac{7}{5}=-\tfrac{1}{5}t-\tfrac{7}{5}\le -\tfrac{7}{5}$ on $[0,1]$;
\item $F_2^0(0,0,t)=\tfrac{4}{5}t-t-0-\tfrac{7}{5}=-\tfrac{1}{5}t-\tfrac{7}{5}\le -\tfrac{7}{5}$ on $[0,1]$.
\end{itemize}
Thus $x^*=(0,0,0)$ is a coordinate-wise maximizer of $F_2^0$ (and hence of
$F_2$ for every valid $\prem>0$). However, no $p^*\in\mathcal{X}$ makes
$(x^*,p^*)$ an NE of $H$: at $x^*=(0,0,0)$, $P_2$ strictly prefers $p_2^*=0$
($0>-3/5$) and $P_3$ strictly prefers $p_3^*=1$ ($7/5>0$), while $P_1$ is
indifferent ($u_1(0,0,0)=u_1(1,0,0)=0$) so $p_1^*\in[0,1]$ is free. Yet
$\tfrac{\partial}{\partial t}U_{X_2}(0,t,0;p_1,0,1)=2p_1-\tfrac{1}{5}$ requires
$p_1\le\tfrac{1}{10}$ for $X_2$'s optimality, whereas
$\tfrac{\partial}{\partial t}U_{X_3}(0,0,t;p_1,0,1)=\tfrac{9}{5}-2p_1$ requires
$p_1\ge\tfrac{9}{10}$ for $X_3$'s optimality, an empty intersection.

\paragraph{Irrationality for $n\ge 3$.}
Consider the $3$-player, $2$-action zero-sum game ($u_1+u_2+u_3\equiv 0$)
with multilinear mixed payoffs ($X,Y,Z\in[0,1]$ denoting probabilities of action $1$):
\begin{align*}
u_1 &= XYZ + 2XZ + 2YZ - X + Y - Z,\\
u_2 &= XYZ + 2XY - Y - 2XZ,\\
u_3 &= Z - 2YZ - 2XYZ - 2XY + X.
\end{align*}
Here $\SW\equiv 0$, $R=B$, $F_\alpha^0(x)=-\beta B(x)$, and
$F_\alpha(x)=-(1-3\prem\beta)\beta B(x)-3\prem\beta(C_\alpha+1)$.
Solving $\partial u_1/\partial X=\partial u_2/\partial Y=\partial u_3/\partial Z=0$
and checking all $27$ support faces shows that the unique Nash equilibrium (and
therefore the unique global WSE for every $\alpha>1$ and valid $\prem>0$) is the irrational profile
$x^{\mathrm{irr}}=\bigl(\tfrac{\sqrt{66}-4}{10},\tfrac{\sqrt{66}-6}{6},\tfrac{\sqrt{66}-6}{5}\bigr)$,
whereas $(0,\tfrac{1}{2},0)$ is a rational local WSE
($B(t,\tfrac{1}{2},0)=\tfrac{1}{2}+\max\{0,2t-1\}\ge\tfrac{1}{2}$,
$B(0,t,0)=t+\max\{0,1-2t\}\ge\tfrac{1}{2}$, and
$B(0,\tfrac{1}{2},t)=\max\{\tfrac{1}{2},\tfrac{5t-1}{2}\}\ge\tfrac{1}{2}$).
Hence polynomial-bit rational certificates cannot be guaranteed for global
WSEs at $n\ge 3$ (whether every explicit $n\ge 3$ game admits a rational
local WSE remains open).

\paragraph{Global explicit-table optimization and open $n{=}2$ questions (Theorem~\ref{thm:explicit_global}).}
\emph{Part (1) ($n{=}2$ in NP and $p^{O(q)}$ candidates).}
Let $|A_1|=p$, $|A_2|=q$, and payoff matrices $M_1,M_2\in\mathbb{Q}^{p\times q}$.
Partition $\Delta(A_1)\times\Delta(A_2)$ into $pq$ cells $X_s\times Y_r$
($r\in[p]$, $s\in[q]$), where $X_s=\{x_1\in\Delta(A_1):(M_2^\top x_1)_s\ge (M_2^\top x_1)_j\;\forall j\}$
and $Y_r=\{x_2\in\Delta(A_2):(M_1 x_2)_r\ge (M_1 x_2)_i\;\forall i\}$. On $X_s\times Y_r$,
$B(x_1,x_2)=(M_1 x_2)_r+(M_2^\top x_1)_s$ is linear in each argument, so
$F_\alpha^0(x_1,x_2)=\alpha\,\SW(x_1,x_2)-\beta B(x_1,x_2)$ and hence
$F_\alpha(x_1,x_2)=(1-2\prem\beta)F_\alpha^0(x_1,x_2)-2\prem\beta(C_\alpha+1)$
are biaffine (affine in $x_1$
for fixed $x_2$ and affine in $x_2$ for fixed $x_1$) and attain their maximum on
$X_s\times Y_r$ at a vertex pair $(x_1,x_2)\in\mathrm{vert}(X_s)\times\mathrm{vert}(Y_r)$.
Since $X_s\subset\mathbb{R}^p$ is defined by $1$ simplex equality, $p$
nonnegativity inequalities, and $q-1$ best-response inequalities, every vertex
has at most $q-1$ binding best-response constraints and thus $|\mathrm{supp}(x_1)|\le\min(p,q)$,
giving $\le \sum_{k=1}^{\min(p,q)}\binom{p}{k}\binom{q-1}{k-1}=p^{O(q)}$ vertices for $X_s$
(and $\le\binom{p+q-1}{q-1}=p^{O(q)}$ vertices for $Y_r$), hence $p^{O(q)}$
candidate pairs across all $pq$ cells when $q$ is fixed (symmetrically $q^{O(p)}$
when $p$ is fixed) and at most $pq\binom{p+q}{p}^2\le 2^{O(p+q)}$ overall.
Every vertex pair has polynomial-bit rational coordinates by Hadamard's bound
and can be enumerated by solving the corresponding rational linear bases in
$p^{O(q)}\,\mathrm{poly}(L)$ time (where $L$ is the payoff and $\alpha$ bit-length;
symmetrically $q^{O(p)}\,\mathrm{poly}(L)$ when $p$ is fixed);
providing a cell index $(r,s)$ and vertex pair certifies $F_\alpha(x_1,x_2)\ge K$
in polynomial time (for rational $\prem$ and $C_\alpha$), placing the decision problem in NP.

\emph{Part (2) (Dummy-player reduction for fixed $n{\ge}3$).}
Fix a rational $\alpha>1$ ($\beta=\alpha-1>0$). Given any
$k$-player normal-form game $G$, add a dummy player $k+1$ with $A_{k+1}=\{0,1\}$
and payoff $u_{k+1}(a):=-\sum_{i=1}^k u_i(a_{1..k})$ (independent of $a_{k+1}$),
and for any fixed $n\ge k+1$ pad with $n-k-1$ additional two-action dummy
players with identically zero payoff, producing an explicit $n$-player game
$G'$ of table size $n\,2^{n-k}M_G$ (linear in $M_G$ for fixed $n$). In $G'$, $\SW\equiv 0$
and $R(x)=\sum_{i=1}^k(BR_i^G(x_{-i})-u_i^G(x_{1..k}))\ge 0$, vanishing iff
$x_{1..k}\in NE(G)$. Thus $F_\alpha^0(x)=-\beta R(x)\le 0$ and
$F_\alpha(x)=(1-n\prem\beta)(-\beta R(x))-n\prem\beta(C_\alpha+1)\le -n\prem\beta(C_\alpha+1)$,
whose global maximizers are precisely $NE(G)\times\prod_{j=k+1}^n\Delta(A_j)$ (achieving $F_\alpha^0=0$, $F_\alpha=-n\prem\beta(C_\alpha+1)$).
Any profile $x$ within $\eps$ of this global maximum satisfies
$R(x)\le\frac{\eps}{(1-n\prem\beta)\beta}$, so $x_{1..k}$ is an $\bigl(\frac{\eps}{(1-n\prem\beta)\beta}\bigr)$-NE of $G$.
For any valid $\prem$ with $1-n\prem\beta\ge 1/\mathrm{poly}$ (e.g.\ $\prem=\frac{1}{2n\alpha}$), taking $k{=}2$ (any fixed $n{\ge}3$)
reduces $1/\mathrm{poly}$-approximate $2$-player NE search \citep{chenDengTeng2006} to finding a profile within $1/\mathrm{poly}$ of $\max F_\alpha$ (since $\beta>0$ is fixed), establishing PPAD-hardness; taking $k{=}3$ (any fixed $n{\ge}4$) reduces exact $3$-player NE search \citep{etessami2010} via coordinate projection to exact global-WSE search for every valid $\prem>0$, establishing FIXP-hardness.

\emph{Open explicit-table $n{=}2$ questions.}
For $2$-player explicit normal-form games at fixed rational $\alpha>1$, two
boundaries remain open: (i) whether exact mixed WSE is in P or CLS-hard, and
(ii) whether global maximization of $F_\alpha$ is in P or NP-hard.

\subsection{The Local WSE on Random Games: Initializations and Benchmarks}
\label{app:random}

We probe how the local WSE depends on its starting point, and how it
compares with the Nash profile and with a free correlation device, on
random games. Payoffs are drawn i.i.d.\ $U[0,1]$, and
we record, at $\alpha\in\{1.1,1.5,2.0\}$, the WSE that BlockAscent
reaches from two deterministic starts: the max-welfare Nash profile
(ties broken lexicographically) and the uniform mixed profile. The scan
covers $2{,}000$ $2\times2$ games and $1{,}000$ per larger class, at
each $\alpha$; every endpoint is certified by the coordinate LP. By~\eqref{eq:Fa_affine},
the exact WSE endpoints and their ordering coincide for every valid
$\prem>0$; we report the comparison in the coordinator's $\prem\to 0^+$
baseline units: $F_\alpha^0=\SW-(\alpha-1)R$ at Nash, at
the Nash-started WSE, and at the uniform-started WSE, as a share of the
welfare optimum, the maximum of
$\SW$ over pure profiles (exact: $\SW$ is multi-affine, so its
maximum over the product of simplices sits at a pure profile). At the
Nash profile $R=0$, so $F_\alpha^0=\SW$ there;
elsewhere $F_\alpha^0$ charges the stabilizing subsidy, so the WSE's $F_\alpha^0$ can lie
below the welfare optimum.

Figure~\ref{fig:welfare} shows the distributions. The Nash column
is a welfare share ($R=0$ at Nash), and its
risk sits in the lower tail: its
median ratio is $1$ in
the two-player classes and $0.955$ in the three-player class, but
the 10th percentile is $0.70$ and the ratio falls below $0.9$ in
$30$--$41\%$ of games. The Nash-started run lifts $F_\alpha^0$ in
every game (every accepted update increases it; the largest drop
across all $12{,}000$ (game, $\alpha$) runs is $4\times10^{-12}$,
solver noise): the
median ratio stays at $1$ in
the two-player classes and at least $0.98$ in the three-player
class, the 10th percentile is at least $0.80$, and the share below
$0.9$ falls to $5$--$24\%$.

The uniform start shows how much the endpoint depends on the
initialization: the two runs end at different values of $F_\alpha^0$ in
$12$--$37\%$ of games, with the uniform start netting more $F_\alpha^0$
in $5$--$14\%$ of them and less in $6$--$27\%$. The Nash start is the
better default: its median is at least the
uniform start's in every (class, $\alpha$) cell (uniform medians
$0.95$--$1.00$, 10th percentiles $0.75$--$0.97$), on average the
Nash start is ahead in seven of the nine cells, by up to $4.0$ points
of the optimum (the uniform start leads by at most $0.2$ points in
the other two), and it never ends below the Nash profile's
$F_\alpha^0$, while the uniform start does so in $13\%$ of games
overall ($5.9$--$24.3\%$ by cell; worst case $0.61$ of the optimum
below). A larger
$\alpha$ moves both WSE distributions toward the Nash one: the
Nash-started 10th percentile drops from $0.89$--$0.97$ at
$\alpha{=}1.1$ to $0.80$--$0.84$ at $\alpha{=}2$, because the
objective becomes more Nash-like and the Nash start moves less.
In $66.5\%$ of the $2\times2$
games the Nash profile is already a WSE at $\alpha{=}1$ (median
$\alpha_{\min}=1$, 90th percentile $4.7$), so the run from Nash
halts at once.

The same scan also bounds what a free correlation device achieves
(Appendix~\ref{app:related_ext}): its welfare-maximizing CCE costs
one LP per game, and the device pays no subsidy, so its baseline value
is its $\SW$ at every $\alpha$ (second violin in
Figure~\ref{fig:welfare}). The benchmark is distinct from Nash:
with every Nash equilibrium enumerated exactly, the device's value
exceeds the best Nash welfare in $28\%$ of the three-action games
(exact support enumeration on a $200$-game subsample),
while on the random $2\times2$ games the two values coincide. It
is a strong benchmark: the device attains the welfare optimum
outright in $61\%$/$51\%$/$43\%$ of games and nets at least the
Nash-started local WSE in $59$--$79\%$ of games across classes and
$\alpha$. That comparison is conservative for our side, the CCE
being the optimal use of the free instrument against a local
ascent from Nash, and the average still favors the subsidies: the
local WSE nets $0.6$ to $6.7$ points of the optimum more in every
class and $\alpha$, and in the $39$--$57\%$ of games whose optimum
the device cannot reach, it wins $64$--$100\%$ of them.

\section{Extended Related Work}
\label{app:related_ext}

This appendix expands the comparisons in Section~\ref{sec:related},
focusing on how WSE differs from existing equilibrium concepts,
transfer mechanisms, and subsidy-based notions of stability.

\paragraph{Altruistic and Berge equilibrium.}\label{app:ae_vs_wse}
Altruistic equilibrium
\citep{caragiannis2010,chen2014} modifies players' utilities:
$\hat u_i=(1-\beta)u_i+\beta\SW$, so players partially internalize
the welfare consequences of their actions. Berge equilibrium
\citep{berge1957,zhukovskii1985} instead requires the other players'
actions to jointly maximize each player's payoff. Both change
the behavioral criterion defining equilibrium; WSE retains the
original payoffs and changes the coordinator's criterion for
selecting and stabilizing a profile.

The distinction from altruism can already be seen in the
following $2\times2$ game:
\begin{equation}
\begin{array}{c|cc}
 & X & Y\\ \hline
C & (1,5) & (0,4)\\
D & (2,0) & (1,1)
\end{array}
\end{equation}
The Nash equilibrium is $(D,Y)$, with $\SW=2$. If player~1 switches
to $C$, its own payoff falls from $1$ to $0$, while welfare rises
from $2$ to $4$. Under altruism, this deviation improves
$\hat u_1$ exactly when $\beta>1/3$. Under WSE, the pure deviation
raises welfare by $2$ and incurs an excess subsidy of $2$, so it
improves $F_\alpha$ when $\alpha<2$. However, a mixed deviation
that chooses $C$ with probability $p$ yields
\begin{equation}
\label{eq:ae_mixed}
\Delta\SW=2p,\qquad
R(p)=p+\max\{2p-1,0\},
\end{equation}
where $R$ is total exploitability (matching the $\prem\to 0^+$ minimal
stabilizing subsidy above Nash). For
$0<p\le 1/2$, the welfare-gain-to-subsidy ratio is $2$, giving
$\alpha_{\min}(D,Y)=3$. Thus pure deviations alone would miss
the mixed deviation that determines the WSE threshold.
This illustrates why WSE must be defined over the full mixed
strategy space.

\paragraph{Approximate equilibrium.}
An $\eps$-Nash equilibrium bounds each player's gain from a
unilateral deviation in the original game. An $\eps$-WSE instead
bounds the increase in the coordinator's objective $F_\alpha$
from any unilateral change in mixed strategy. The two notions
therefore control different quantities: a WSE can have positive
exploitability when the welfare gain from a deviation does not
justify its additional subsidy cost.

\paragraph{Pigouvian subsidies.}\label{app:pigou_vs_wse}
Pigouvian subsidies \citep{pigou1920} aim to internalize the
externalities that individual actions impose on others. To make
the comparison precise, let $x_i^{BR}$ be a best-response action
for player $i$, let
$g_i(x)=BR_i(x_{-i})-u_i(x)$ be its deviation gain, and define
the externality term
\begin{equation}
\label{eq:pigou_ext}
e_i(x)=\sum_{j\ne i}
\bigl[u_j(x)-u_j(x_i^{BR},x_{-i})\bigr].
\end{equation}
The identity
\begin{equation}
\label{eq:pigou_identity}
e_i(x)=g_i(x)+\SW(x)-\SW(x_i^{BR},x_{-i})
\end{equation}
shows how an externality-based transfer differs from the
deviation-gain subsidy used by WSE. In particular, if $x$ is a
block-coordinate maximum of welfare, then
$\SW(x)\ge\SW(x_i^{BR},x_{-i})$ for every player, and hence
$e_i(x)\ge g_i(x)$. WSE instead pays the deviation gain $g_i(x)$ together with the
compliance bonus term $\prem(F_\alpha^0(x)+C_\alpha+1)$ under rule~\eqref{eq:subsidy_protocol}.
The two transfers serve different purposes: one accounts for external
effects, while the other directly offsets the incentive to deviate from
a selected profile (Section~\ref{sec:demo3} illustrates this numerically
at $(a,c)$, where the Pigouvian transfer $e_2(a,c)=10$ exceeds the
deviation-gain payment $g_2(a,c)=4$).
\paragraph{VCG mechanisms.}
VCG mechanisms \citep{groves1973} use transfers to elicit truthful
reports of private valuations and implement socially efficient
outcomes in quasilinear environments. WSE addresses a different
information and incentive problem: payoffs are assumed known,
and the coordinator does not elicit private values. Instead, it
uses conditional subsidies to stabilize a selected strategy
profile and chooses that profile by optimizing
$F_\alpha=\SW-(\alpha-1)S$. Thus, VCG targets truthful
information revelation and efficient allocation, whereas WSE
prices the stability of the implemented profile.

\paragraph{$k$-implementation.}
The $k$-implementation framework
\citep{monderert2004} studies nonnegative transfers that implement a
prescribed outcome by conditioning on observed action profiles, and
\citet{polevoy2022} study cheap, individually rational adjustments toward
targeted behavior. For a prescribed pure profile $z$, the minimum
$k$-implementation cost is the sum of unilateral deviation gains,
\begin{equation}
\label{eq:k_cost}
k(z)
=\sum_i\max_{a_i'}
\bigl[u_i(a_i',z_{-i})-u_i(z)\bigr]
=B(z)-\SW(z),
\end{equation}
which equals total exploitability $R(z)$ (the $\prem\to 0^+$ limit of
WSE's expected subsidy $S(z)$) on pure
profiles (and already covers mixed targets via implementation devices).
WSE couples this implementation primitive with endogenous target
selection: optimizing $F_\alpha=\SW-(\alpha-1)S$ over the product
mixed-strategy space $\mathcal{X}$ rather than taking a target as given,
and providing the conditional subsidy protocol of Section~\ref{sec:framework}
(details and proofs in Appendix~\ref{app:mixed_impl}). In the worked
example of Section~\ref{sec:demo3}, this endogeneity matters:
the global WSE is genuinely mixed and attains a higher objective
value than any pure profile.

\paragraph{Fines and corrective prices.}
Fines and corrective prices provide alternative ways of changing
incentives, but require different authority. For example, in the
Prisoner's Dilemma or at $(a,c)$ in Section~\ref{sec:demo3} (where a
penalty exceeding $4$ on deviation keeps $(a,c)$ at zero on-path budget),
a sufficiently large fine can sustain the target without on-path payouts,
and Pigouvian surcharges can align congestion incentives, yet both require
the authority to impose penalties or levy charges. WSE instead models a
coordinator that can commit to conditional subsidies and verify compliance
without assuming coercive power to punish or compel players.

\paragraph{Correlation devices.}
CE and CCE permit correlated distributions over joint actions.
A CE requires obedience to be optimal conditional on a player's
recommendation, whereas a CCE imposes the corresponding
incentive constraint ex ante. Both can be computed through linear
programming for explicit payoff tables, although welfare
maximization can become NP-hard under succinct representations
\citep{gilboazemel1989,papadimitriou2008,barmanligett2015}.
Unlike these concepts, WSE retains independent product
strategies and uses subsidies to offset deviation incentives
rather than requiring the original payoffs to satisfy obedience
constraints.

The difference is visible in both running examples. In the
Prisoner's Dilemma, defection strictly dominates cooperation, so
the unique CE and CCE is the point mass on $(D,D)$, with welfare
$-18$. For $\alpha<1.8$, the global WSE is $(C,C)$, with welfare
$-10$ (Section~\ref{sec:pd}). In the $3\times3$ game
(Section~\ref{sec:demo3}), the welfare-maximizing CE is the Nash
point mass $(b,a)$, with welfare $10$, while the welfare-maximizing
CCE achieves approximately $22.24$. The mixed WSE achieves welfare
$25.25$ and baseline objective value $F_2^0=24.5$ (so $F_2\to 24.5$ as
$\prem\to 0^+$): it is
neither a CE nor a CCE, because its unilateral deviation incentives
are offset by subsidies rather than eliminated under the original payoffs.

These comparisons do not imply that correlation is intrinsically
inferior. A correlation device changes the feasible set of
recommendation distributions, whereas WSE changes the incentives
supporting its selected profile. Indeed, as noted in
Section~\ref{sec:complexity}, combining conditional subsidies with
correlated joint distributions $\mu\in\Delta(A)$ yields a convex
piecewise-linear cost $R^{\mathrm{corr}}(\mu)$
and therefore a $\mathrm{poly}(M)$ global LP for explicit payoff tables
of size $M=\prod_i|A_i|$. However, that correlated formulation requires
a central mediator to sample joint draws, conditions transfers on
posterior beliefs over opponents' actions, and scales exponentially in
$n$ (in contrast to $\sum_i|A_i|$ variables and decentralized
potential-game autonomy over $\mathcal{X}=\prod_i\Delta(A_i)$).

\paragraph{Subsidy budgets and extended social value.}
\citet{bilo2026} introduce the $\mu$-subsidized equilibrium
($\mu$-SubEq), asking whether a given pure profile can be stabilized
within a subsidy budget bounded by $\mu$ times the optimal social
value. For a pure profile $x$, their player-specific regret is the
unilateral deviation gain
\begin{equation}
\label{eq:subeq_regret}
g_i(x)=\max_{a_i'}u_i(a_i',x_{-i})-u_i(x),
\end{equation}
so total exploitability is
$\sum_i g_i(x)=R(x)=B(x)-\SW(x)$ (matching the $\prem\to 0^+$ minimal
stabilizing subsidy). Their extended social value is
$\ESV(x)=\SW(x)-\sum_i g_i(x)=F_2^0(x)$. Consequently, on pure profiles at
$\alpha{=}2$,~\eqref{eq:Fa_affine} yields for every valid $\prem>0$
($n\prem<1$)
\begin{equation}
\label{eq:subeq_f2}
F_2(x)=\SW(x)-S(x)=(1-n\prem)\,\ESV(x)-n\prem(C_2+1),
\end{equation}
which converges to $\ESV(x)$ as $\prem\to 0^+$. We view this identity
as a connection between the frameworks, not as a novelty claim.

The main distinction is how the subsidy enters the decision
problem. $\mu$-SubEq tests whether a prescribed pure profile fits
a given budget. WSE instead optimizes the priced objective
$F_\alpha$ and selects its target endogenously, including mixed
product-strategy profiles. This extension to mixed strategies
is also what makes the block-concave coordinate LP available.
The resulting local computation guarantee does not extend to the
pure-strategy restriction, which is PLS-complete under succinct
descriptions (Theorem~\ref{thm:pls}). In utility-sharing games,
\citet{bilo2026tcs} study bounded subsidy budgets and their effect
on the price of anarchy. More generally, maximizing welfare subject
to a fixed subsidy or stability constraint differs from WSE's
priced formulation: the former fixes an admissible budget, while
$F_\alpha$ assigns a marginal cost to stability and trades it
against welfare within a single objective.

\paragraph{Self-Enforcing Transfer Equilibrium.}
\citet{liu2026transfers} introduce SETE, in which players use
budget-balanced peer-to-peer transfers to sustain prescribed
strategies. These transfers redistribute payoff among players,
rather than drawing on an external subsidy budget, and their
compatibility conditions restrict which promises can be sustained
by the players themselves. WSE instead assumes an external
coordinator who commits to the conditional rule~\eqref{eq:subsidy_protocol}
and verifies executed actions, making compliance a strict
Bayesian Nash best response without requiring players to finance or
enforce transfers among themselves.

\paragraph{Coalitional robustness.}
The MASE concept of \citet{liu2026} studies correlated joint
strategies and minimizes the maximum average gain from coalitional
deviations over a specified family of coalitions. WSE, by contrast,
uses independent product strategies and unilateral deviations.
It offsets each player's individual deviation gain through a
subsidy and chooses a profile by balancing welfare against the
resulting stabilization cost. MASE and WSE therefore address
different stability requirements: robustness against coalitions
versus subsidy-supported stability against unilateral deviations.
\section{The Braess Network}
\label{app:braess}

This appendix analyzes the Braess case study of
Section~\ref{sec:braess}: the Nash equilibria for finite $n$, and the
closed-form WSE in the nonatomic model. We
work per traveler throughout, so $\SW=-L$ with $L$ the average route
latency.

\subsection{The Braess network and its latencies}
The network (Figure~\ref{fig:braess_network}) has four nodes $s,v,w,t$
and five directed edges. Edges $s\to v$ and $w\to t$ have latency equal
to their own flow; edges $v\to t$ and $s\to w$ have fixed latency $1$;
edge $v\to w$ is the free Braess edge with latency $0$. The three
$s\to t$ routes are Top ($s\to v\to t$), Bottom ($s\to w\to t$), and
Middle ($s\to v\to w\to t$). Let $x_T,x_B,x_M$ be the flow fractions on
the three routes, with $x_T+x_B+x_M=1$. The load-dependent edges carry
$x_{sv}=x_T+x_M$ (Top and Middle share $s\to v$) and
$x_{wt}=x_B+x_M$ (Bottom and Middle share $w\to t$). Adding the edge
latencies along each route and substituting $x_T+x_M=1-x_B$ and
$x_B+x_M=1-x_T$ gives the route latencies
\begin{equation}
\begin{aligned}
\text{Top:}&\quad x_{sv}+1=(x_T+x_M)+1=2-x_B,\\
\text{Bottom:}&\quad 1+x_{wt}=1+(x_B+x_M)=2-x_T,\\
\text{Middle:}&\quad x_{sv}+0+x_{wt}=(x_T+x_M)+(x_B+x_M)=1+x_M.
\end{aligned}
\end{equation}
The free edge makes Middle cheaper than the two outer routes: on the
simplex $1+x_M\le 2-x_B$ and $1+x_M\le 2-x_T$, since $x_B+x_M\le 1$
and $x_T+x_M\le 1$. Middle is
therefore the cheapest route at every profile, which is the source of the
paradox. The per-traveler latency is the flow-weighted average
\begin{equation}
L=x_T(2-x_B)+x_B(2-x_T)+x_M(1+x_M).
\end{equation}

\subsection{Nash equilibria: the atomic game and the nonatomic limit}
We analyze Nash equilibria in the atomic game, where each of the $n$
travelers is a discrete unit and flows are multiples of $1/n$. A single
traveler who switches routes moves the load on the affected edges by
$1/n$. Consider a Top traveler. Its current Top latency is $2-x_B$. If
it switches to Middle, the shared edge $s\to v$ is unchanged (the
traveler leaves Top's $s\to v$ usage and rejoins it on Middle), while
the load-dependent edge $w\to t$ gains $1/n$ (Top did not use it,
Middle does); the new Middle latency is
$(x_T+x_M)+(x_B+x_M+1/n)=1+x_M+1/n$, so the gain from switching is
\begin{equation}
(2-x_B)-\bigl(1+x_M+\tfrac1n\bigr)=x_T-\tfrac1n.
\end{equation}
Switching is profitable iff $x_T>1/n$, so a pure NE must have
$x_T\le 1/n$. The Bottom case is symmetric, giving $x_B\le 1/n$. A Top traveler
switching directly to Bottom gains $x_T-x_B-1/n\le0$ under these
bounds (similarly Bottom$\to$Top). A
Middle traveler never gains by leaving: switching to Top replaces
Middle's free edge and $w\to t$ with the fixed edge $v\to t$, leaving the
shared $s\to v$ unchanged, so the new latency is
$(x_T+x_M)+1=2-x_B\ge 1+x_M$; the gain is $(1+x_M)-(2-x_B)=-x_T\le0$.
Switching to Bottom is symmetric, with gain $-x_B\le0$. Since the
non-Middle flows are multiples of $1/n$ bounded above by $1/n$, each of
$x_T,x_B$ is either $0$ or $1/n$, yielding four pure-NE flow
configurations for $n\ge2$,
\begin{equation}
(0,0,1),\quad(\tfrac1n,0,1-\tfrac1n),\quad(0,\tfrac1n,1-\tfrac1n),\quad(\tfrac1n,\tfrac1n,1-\tfrac2n).
\end{equation}
All four are weak Nash equilibria: at the boundary $x_T=1/n$ (or $x_B=1/n$) the
deviation gain $x_T-1/n$ is exactly $0$, so a $1/n$ load shift leaves
the deviator indifferent. Their latencies are $L=2$ for $(0,0,1)$,
$L=2-1/n+1/n^2$ for the two one-traveler configurations, and $L=2-2/n+2/n^2$ for
$(1/n,1/n,1-2/n)$. As $n\to\infty$ the four configurations collapse
to the unique nonatomic Nash equilibrium, all-Middle $(0,0,1)$ at
$L=2$.

\subsection{The optimal subsidized nonatomic flow in closed form}
In the nonatomic continuum limit we analyze the $\prem\to 0^+$ per-traveler
baseline $F_\alpha^0=\SW-(\alpha-1)R$ (for any finite $n$ and valid
$\prem>0$,~\eqref{eq:Fa_affine} makes $F_\alpha$ a positive affine
transformation of $F_\alpha^0$ with identical maximizers); a single
traveler is measure-zero and
cannot move the load, so every flow satisfies the WSE condition of
Definition~\ref{def:wse}, which therefore selects nothing on its own
(Section~\ref{sec:braess}). Middle is
always cheapest, the per-traveler best-response value is $B=-(1+x_M)$, and the structural
identity $R=B-\SW$ gives
$R=L-(1+x_M)$, using $\SW=-L$ (each traveler's payoff is its negative
latency). In this appendix $B$ and $R$ are per-traveler averages, the
continuum analogues of the finite-game quantities. Hence
\begin{equation}
  F_\alpha^0=-L-(\alpha-1)\bigl(L-(1+x_M)\bigr)=-\alpha L+(\alpha-1)(1+x_M).
\end{equation}
Writing $x_M=1-x_T-x_B$ gives $L=2-x_T-x_B+x_T^2+x_B^2$ and
$1+x_M=2-x_T-x_B$, so
\begin{equation}
  F_\alpha^0=-2+x_T+x_B-\alpha(x_T^2+x_B^2),
\end{equation}
strictly concave and separable in $(x_T,x_B)$. The first-order conditions
$1-2\alpha x_T=0$ and $1-2\alpha x_B=0$ (Hessian
$\mathrm{diag}(-2\alpha,-2\alpha)$ negative definite) give the global
maximizer $x^{\mathrm{WSE}}(\alpha)$ $=(1/(2\alpha),1/(2\alpha),$ $(\alpha-1)/\alpha)$.
Substituting,
\begin{equation}
  L(\alpha)=2-\tfrac{1}{\alpha}+\tfrac{1}{2\alpha^2},\quad
  R(\alpha)=\tfrac{1}{2\alpha^2},\quad
  F_\alpha^0(x^{\mathrm{WSE}}(\alpha))=-2+\tfrac{1}{2\alpha}.
\end{equation}
The per-traveler deviation gain $g_i=BR_i-u_i$ is explicit here. A Middle traveler is already on the
cheapest route, so $BR_M=u_M$ and its expected rebate is $0$. A Top
traveler's binding deviation is to Middle, with gain
$(2-x_B)-(1+x_M)=x_T=1/(2\alpha)$, so the Top and Bottom expected
rebates are both $1/(2\alpha)$; averaging over the population gives
$R=(x_T+x_B)\cdot 1/(2\alpha)=1/(2\alpha^2)$. The net $F_\alpha^0$ gain over Nash
is $1/(2\alpha)$.

\paragraph{Worked example: $\alpha{=}1.5$.}
Substituting $\alpha{=}1.5$, the top of the empirical MCPF band, into
the closed forms above gives the balanced flow $(1/3,1/3,1/3)$ and
baseline objective $F_\alpha^0=-5/3$.

\subsection{WSE gains over Nash and the welfare optimum}
\label{app:braess_gains}
The welfare optimum is the no-Middle split $x^{\OPT}=(1/2,1/2,0)$, with
$L(x^{\OPT})=3/2$. The WSE's latency ratio to this optimum is closed-form:
\begin{equation}
\frac{L(x^{\mathrm{WSE}}(\alpha))}{L(x^{\OPT})}
=\frac{2-1/\alpha+1/(2\alpha^2)}{3/2}
=\frac{4\alpha^2-2\alpha+1}{3\alpha^2}.
\end{equation}
Writing the ratio as $4/3-2/(3\alpha)+1/(3\alpha^2)$, its derivative is
$2(\alpha-1)/(3\alpha^3)$, positive for $\alpha>1$, so the ratio rises
from $1$ at $\alpha{=}1$ (where $x^{\mathrm{WSE}}(1)=x^{\OPT}$) to $4/3$ as $\alpha\to\infty$
(where $x^{\mathrm{WSE}}(\alpha)\to\text{Nash}$, $L=2$ vs.\ $L(x^{\OPT})=3/2$). Thus the
exact latency ratio $L(x^{\mathrm{WSE}}(\alpha))/L(x^{\OPT})\in[1,4/3]$ holds for the WSE in
this congestion game. The WSE also has a larger $F_\alpha^0$ than the optimum. At $x^{\OPT}$,
$R_{\OPT}=L-(1+x_M)=3/2-1=1/2$: because Middle is unused, a deviator
could still cut its latency by switching to Middle. With $\SW_{\OPT}=-3/2$ also
fixed,
\begin{equation}
F_\alpha^0(x^{\OPT})=-\tfrac32-(\alpha-1)\tfrac12=-\frac{\alpha+2}{2},
\end{equation}
and subtracting the WSE value gives
\begin{equation}
F_\alpha^0(x^{\mathrm{WSE}}(\alpha))-F_\alpha^0(x^{\OPT})=\frac{(\alpha-1)^2}{2\alpha}\ge0,
\end{equation}
with equality only at $\alpha{=}1$. Equivalently, the WSE has the smaller effective latency
$L^{\mathrm{eff}}_\alpha:=L+(\alpha-1)R=-F_\alpha^0$. The optimum has the lower raw
latency but pays the larger subsidy $(\alpha-1)R$, and that subsidy
cost dominates, so its effective latency is larger: on the
coordinator's objective the WSE, not the welfare-optimal flow, is the
better outcome. At $\alpha{=}1.5$ this gap is
$1/12$, seen concretely in the effective latencies
\begin{equation}
L^{\mathrm{eff}}_\alpha(x^{\OPT})=\tfrac32+(\tfrac12)(\tfrac12)=\tfrac74,\qquad
L^{\mathrm{eff}}_\alpha(x^{\mathrm{WSE}})=\tfrac{14}{9}+(\tfrac12)(\tfrac29)=\tfrac53.
\end{equation}
The WSE latency
$L(x^{\mathrm{WSE}})=14/9$ lies
between the Nash latency $L(\text{Nash})=2$ and $L(x^{\OPT})=3/2$; the
latency reduction over Nash is
\begin{equation}
\frac{L(\text{Nash})-L(x^{\mathrm{WSE}})}{L(\text{Nash})}
=\frac{2-14/9}{2}=\frac{4/9}{2}=\frac29\approx22.2\%,
\end{equation}
and of the Nash-to-optimum gap $L(\text{Nash})-L(x^{\OPT})=2-3/2=1/2$ the WSE
recovers $L(\text{Nash})-L(x^{\mathrm{WSE}})=4/9$, a fraction
\begin{equation}
\frac{L(\text{Nash})-L(x^{\mathrm{WSE}})}{L(\text{Nash})-L(x^{\OPT})}
=\frac{4/9}{1/2}=\frac89\approx88.9\%.
\end{equation}
Both figures depend only on the nonatomic latencies $L$ and are exact
in the nonatomic model; finite-$n$ values approach them as the $1/n$
self-congestion vanishes. Strictly,
Definition~\ref{def:wse} prices unilateral deviations, which vanish in
the nonatomic limit, so the WSE here is defined by the $F_\alpha^0$
objective directly. The selected flow is
nonetheless a Wardrop equilibrium under the induced route rebates: a
per-traveler rebate of $1/(2\alpha)$ on Top and Bottom equalizes all
three effective latencies at $2-1/\alpha$.

Subsidies are not the only instrument that narrows this gap, and on
this network not even the cheapest one: deleting the free edge
$v\to w$ leaves a two-route network whose Wardrop flow has latency
$3/2$, exactly the optimum, and a toll of $1/2$ on that edge leaves
no traveler strictly better off on Middle, at zero on-path cost. Both
remedies require
infrastructure control or the authority to charge; we use this
network as a controlled instance with a known Nash-to-optimum gap,
traced end to end by the WSE machinery.

\section{The Demand-Response Game}
\label{app:dr}

We derive the closed forms of the demand-response game of
Section~\ref{sec:dr} and establish its
structural finding that Nash is \emph{never} a WSE here
($\alpha_{\min}{=}\infty$), and then show that the WSE is unique and
globally optimal.

\subsection{Setup}
User~$i$ pays the load-dependent price $P(X)=\kappa X+\lambda$ on consumption $x_i$;
under budget balance this payment is a pure transfer to the supplier, so
only the generation cost $C(X)=\kappa X^2+\lambda X$ is a real social loss. With
consumption utility $v_i(x_i)=\omega_i x_i-\tfrac{\gamma_i}{2}x_i^2$ with $\gamma_i>0$ and $\kappa>0$, substituting
$X = X_{-i}+x_i$ gives
\begin{equation}
\begin{aligned}
  u_i(x)&=\bigl(\omega_i{-}\lambda {-}\kappa X_{-i}\bigr)x_i-\tfrac{\gamma_i+2\kappa }{2}\,x_i^2,\\
  \SW(x)&=\textstyle\sum_i\bigl(\omega_i x_i-\tfrac{\gamma_i}{2}x_i^2\bigr)-(\kappa X^2+\lambda X).
\end{aligned}
\end{equation}
The payment being a pure transfer yields the identity
\begin{equation}
\label{eq:dr_identity}
  \textstyle\sum_i u_i(x)=\SW(x)\quad\text{for all }x,
\end{equation}
used in the $\alpha_{\min}$ argument below. Each $u_i$ is strictly
concave in $x_i$, and opponents enter only through $X_{-i}$ (an
aggregative game), so the best response is the unique maximizer of a
clipped concave quadratic.

\subsection{Two closed forms: the Nash profile and the welfare optimum}
With $[z]^+=\max\{z,0\}$, player~$i$'s best response is
$[\omega_i-\lambda -\kappa X_{-i}]^+/(\gamma_i+2\kappa )$, of value
$BR_i={[\omega_i-\lambda -\kappa X_{-i}]^+}^{\,2}/(2(\gamma_i+2\kappa ))$. Both the Nash profile
and the welfare optimum are fixed points of the same clipped-linear form
$x_i=(\omega_i-\lambda -cX)/s_i$, differing only in the load coefficient $c$
and the effective slope $s_i$:
\begin{align}
\label{eq:dr_nash}
  x_{i,NE}&=\frac{\omega_i-\lambda -\kappa X_{NE}}{\gamma_i+\kappa }, & X_{NE}&=\frac{N_{NE}}{D_{NE}},\\
\label{eq:dr_opt}
  x_i^{\OPT}&=\frac{\omega_i-\lambda -2\kappa X_{\OPT}}{\gamma_i}, & X_{\OPT}&=\frac{N_{\OPT}}{D_{\OPT}},
\end{align}
with $N_{NE}=\sum_{i\in\mathcal{I}_{\mathrm{NE}}}(\omega_i-\lambda )/(\gamma_i+\kappa )$,
$D_{NE}=1+\kappa \sum_{i\in\mathcal{I}_{\mathrm{NE}}}1/(\gamma_i+\kappa )$, and
$N_{\OPT}=\sum_{i\in\mathcal{I}_{\mathrm{OPT}}}(\omega_i-\lambda )/\gamma_i$,
$D_{\OPT}=1+2\kappa \sum_{i\in\mathcal{I}_{\mathrm{OPT}}}1/\gamma_i$. The active sets
$\mathcal{I}_{\mathrm{NE}}=\{i:\omega_i-\lambda -\kappa X_{NE}>0\}$ and
$\mathcal{I}_{\mathrm{OPT}}=\{i:\omega_i-\lambda -2\kappa X_{\OPT}>0\}$ (inactive players set
$x_i=0$) are found by sorting players by $\omega_i$ and enlarging until
consistent. The optimum is the unique maximizer of the strictly
concave $\SW$. Its coefficient $2\kappa $ versus $\kappa $ at Nash reflects
the social optimum internalizing the full peak-load externality, so
$X_{\OPT}<X_{NE}$ and optimum players are off their best responses
whenever at least two players are active at Nash.

\subsection{The WSE objective and the coordinate step}
The total best-response value is
\begin{equation}
\label{eq:dr_B}
  B(x)=\textstyle\sum_i BR_i(x_{-i})
     =\sum_i\frac{{[\omega_i-\lambda -\kappa X_{-i}]^+}^{\,2}}{2(\gamma_i+2\kappa )},
\end{equation}
and total exploitability is $R(x)=B(x)-\SW(x)$. Let
$M_\kappa:=\max_j [\omega_j-\lambda]^+/\kappa$. For any physical
capacity bound $\overline{X}>M_\kappa$,
every best response and every coordinate or global maximizer of $\SW$
or the $\prem\to 0^+$ baseline $F_\alpha^0=\SW-(\alpha-1)R$ lies
strictly below $\overline{X}$ (verified immediately after~\eqref{eq:dr_grad}),
while the compact box $[0,\overline{X}]^n$ yields finite payoff bounds
$\underline{u}_i,\overline{u}_i$ and shift constant $C_\alpha$ in~\eqref{eq:C_shift}. By~\eqref{eq:Fa_affine},
on $[0,\overline{X}]^n$ the full objective
$F_\alpha(x)=(1-n\prem(\alpha-1))F_\alpha^0(x)-n\prem(\alpha-1)(C_\alpha+1)$
is a strictly positive affine transformation of $F_\alpha^0(x)$ for every
valid $\prem>0$ ($n\prem(\alpha-1)<1$), so all argmaxima and derivative
signs coincide with $F_\alpha^0$.
Since $BR_i\ge u_i$, $B\ge\sum_i u_i=\SW$,
so $R\ge0$. At Nash $u_i=BR_i$, so
$B=\sum_i u_i=\SW$ by~\eqref{eq:dr_identity}:
\begin{equation}
\label{eq:dr_s_ne}
  R(x_{NE})=B(x_{NE})-\SW(x_{NE})=0,
\end{equation}
and $S(x)\to R(x)$ as $\prem\to 0^+$.
The baseline objective $F_\alpha^0=\SW-(\alpha-1)R$ trades the welfare
gain of moving away from Nash against the resulting exploitability cost.
The coordinate step maximizes
$F_\alpha$ (equivalently $F_\alpha^0$) over a single $x_i\ge0$; the best
response depends on $X_{-i}$ (held fixed), so differentiating gives
\begin{equation}
\label{eq:dr_grad}
\begin{aligned}
  \tfrac{\partial F_\alpha^0}{\partial x_i}
  &=\alpha(\omega_i-\lambda -\gamma_i x_i-2\kappa X)-(\alpha-1)\tfrac{\partial B}{\partial x_i},\\
  \tfrac{\partial B}{\partial x_i}
  &=-\kappa \!\textstyle\sum_{j\in\mathcal J_i}\tfrac{\omega_j-\lambda -\kappa X_{-j}}{\gamma_j+2\kappa },
\end{aligned}
\end{equation}
where $\mathcal J_i=\{j\neq i:\omega_j-\lambda -\kappa X_{-j}>0\}$ is the set of players
whose best response is interior. The second derivative
$\partial^2 F_\alpha^0/\partial x_i^2=-\alpha(\gamma_i+2\kappa )-(\alpha-1)\kappa ^2\sum_{j\in\mathcal J_i}1/(\gamma_j+2\kappa )<0$,
so $F_\alpha^0$ (and hence $F_\alpha$) is strictly concave in $x_i$: the coordinate argmax is
$x_i^*=0$ if $\partial F_\alpha^0/\partial x_i|_{x_i=0}\le0$, otherwise the
unique root of~\eqref{eq:dr_grad}, found by bisection. \emph{No linear
program is solved} (the strictly concave one-dimensional maximization
replaces the generic LP of Section~\ref{sec:algo}).

This derivative also verifies the uniform capacity bound
$\overline{X}>M_\kappa$ across all $\alpha\ge 1$ (including $\SW=F_1^0$)
and $n\ge 1$. Since $\gamma_i,\kappa>0$, every best response satisfies
$[\omega_i-\lambda-\kappa X_{-i}]^+/(\gamma_i+2\kappa)\le M_\kappa/2\le M_\kappa<\overline{X}$.
For any $x_{-i}\ge 0$ and any $x_i\ge M_\kappa$ with $x_i>0$, every opponent
$j\neq i$ faces $X_{-j}\ge x_i\ge M_\kappa\ge [\omega_j-\lambda]^+/\kappa$,
so $\omega_j-\lambda-\kappa X_{-j}\le 0$, giving $\mathcal J_i=\emptyset$ and
$\partial B/\partial x_i=0$ in~\eqref{eq:dr_grad}; meanwhile
$[\omega_i-\lambda]^+\le\kappa x_i$ implies
$\omega_i-\lambda-\gamma_i x_i-2\kappa X\le [\omega_i-\lambda]^+-(\gamma_i+2\kappa)x_i\le -(\gamma_i+\kappa)x_i<0$,
hence $\partial F_\alpha^0/\partial x_i<0$. By strict concavity, every
coordinate maximizer of $F_\alpha^0$ and its unique global maximizer $x^*$
therefore satisfy $x_i^*\le M_\kappa<\overline{X}$, so the upper bound
$\overline{X}$ is strictly nonbinding.

\subsection{Nash is not a WSE when at least two users are active: the threshold is infinite}
\label{app:dr_threshold}
Assume at least two
players are active at Nash (as throughout the $n{\ge}2$ instances
studied here), and let $\mathcal{I}_{\mathrm{NE}}=\{j:x_{j,NE}>0\}$ be
the active set (at Nash the two predicates coincide:
$x_{j,NE}=(\omega_j-\lambda -\kappa X_{NE})/(\gamma_j+\kappa )>0$ iff
$\omega_j-\lambda -\kappa X_{NE}>0$).
Inactive coordinates sit on the boundary $x_i=0$, so the stationary
claim below concerns active coordinates only. For any active player
$i\in\mathcal{I}_{\mathrm{NE}}$,
\begin{equation}
  \tfrac{\partial\SW}{\partial x_i}\bigg|_{NE}
  =\tfrac{\partial B}{\partial x_i}\bigg|_{NE}
  =-\kappa \!\sum_{j\in \mathcal{I}_{\mathrm{NE}}\setminus\{i\}}x_j<0,
\end{equation}
where the $\SW$ form uses the Nash best-response condition
$\omega_i-\lambda =(\gamma_i+\kappa )x_i+\kappa X$, and the $B$ form uses
$[\omega_j-\lambda -\kappa X_{-j}]^+=(\gamma_j+2\kappa )x_j$ at Nash for active $j$, so the
sum is exactly the active load outside $i$. Since Nash is the
\emph{minimum} of $R$~\eqref{eq:dr_s_ne}, $R$ is stationary
in every active coordinate, while $\SW$ is not. Decreasing any active
coordinate slightly therefore raises welfare at \emph{first}
order ($\Delta\SW\propto|\Delta x_i|$) but creates exploitability only at
\emph{second} order ($\Delta R\propto(\Delta x_i)^2$); for small enough
moves $\Delta R/\Delta\SW\to0$, so
$\Delta F_\alpha^0=\Delta\SW-(\alpha-1)\Delta R>0$ for \emph{any finite}
$\alpha$ (and hence $\Delta F_\alpha=(1-n\prem(\alpha-1))\Delta F_\alpha^0>0$
for every valid $\prem>0$ on any compact box $[0,\overline{X}]^n$ via~\eqref{eq:Fa_affine}).
Hence no finite $\alpha$ makes Nash a coordinate maximum of
$F_\alpha$ whenever at least two players are active at Nash:
$\alpha_{\min}(x_{NE}){=}\infty$.

\subsection{A unique, globally optimal WSE}
\label{app:exact_dr}

With $R=B-\SW$, the $\prem\to 0^+$ baseline is $F_\alpha^0=\alpha\SW-(\alpha-1)B$
(and on any compact box $[0,\overline{X}]^n$ containing the maximizer $x^*$,
\eqref{eq:Fa_affine} makes $F_\alpha$ a positive affine transformation of
$F_\alpha^0$, yielding the identical unique WSE for every valid $\prem>0$).
Here $B$ is convex, each of its
terms the square of the positive part of an affine function of $x$,
and $\SW$ is strongly concave,
$\nabla^2\SW=-\mathrm{diag}(\gamma)-2\kappa\mathbf 1\mathbf 1^\top\preceq-\min_i\gamma_i\cdot I$.
Hence $F_\alpha^0$ (and $F_\alpha$) is strongly concave on the whole orthant.

\begin{theorem}[Uniqueness and global optimality in the DR game]
\label{thm:dr_global}
For every finite $\alpha\ge1$ (and every valid $\prem>0$ with $n\prem(\alpha-1)<1$),
the demand-response game of
Section~\ref{sec:dr} has a unique WSE, and that WSE is the global maximizer of
$F_\alpha^0$ (and of $F_\alpha$) over $x\ge0$.
\end{theorem}
\begin{proof}
Strong concavity on the closed convex orthant gives $F_\alpha^0$ a
unique global maximizer $x^*$ (superlevel sets are bounded: $B$ is
bounded above, its terms peaking at finite $X_{-i}$, while
$\SW\to-\infty$ at infinity, so a maximizer exists; strict concavity
makes it unique). A global
maximizer is in particular a coordinate-wise maximum, so $x^*$ is a
WSE in the sense used in Section~\ref{sec:dr}: no single-player move
improves $F_\alpha^0$ (or $F_\alpha$, by~\eqref{eq:Fa_affine}). Conversely, let $x$ be any WSE. Maximizing the
concave univariate function $F_\alpha^0(\cdot,x_{-i})$ over $x_i\ge0$
gives, for every $i$, $\partial F_\alpha^0/\partial x_i=0$ if $x_i>0$
and $\partial F_\alpha^0/\partial x_i\le0$ if $x_i=0$. For any $y\ge0$,
concavity gives
$F_\alpha^0(y)\le F_\alpha^0(x)+\nabla F_\alpha^0(x)^\top(y-x)$,
and every term of the inner product is non-positive: if $x_i>0$ its
gradient factor vanishes, and if $x_i=0$ then
$\partial F_\alpha^0/\partial x_i\le0$ while $y_i-x_i=y_i\ge0$. Hence
$F_\alpha^0(y)\le F_\alpha^0(x)$ for all $y\ge0$, so $x$ is a global
maximizer, and uniqueness forces $x=x^*$.
\end{proof}

The ordering in Table~\ref{tab:dr_scaling} is therefore a theorem rather
than an empirical regularity: for the $\prem\to 0^+$ baseline,
$F_\alpha^0(WSE)\ge F_\alpha^0(NE)=\SW(NE)$
by global optimality and $R(NE)=0$~\eqref{eq:dr_s_ne}, and since
$R\ge0$ everywhere, $\SW(WSE)\ge F_\alpha^0(WSE)\ge\SW(NE)$.

Theorem~\ref{thm:dr_global} also upgrades what BlockAscent's
termination means in this game: the returned $\eps$-WSE approximates
the unique global maximizer of $F_\alpha$ (and $F_\alpha^0$), not merely a local one.

\section{The Pure-Strategy Restriction}
\label{app:pure}

This appendix develops WSE and BlockAscent on $A=\prod_iA_i$ itself: a
deviation replaces one player's action by another pure one, and the
mixed extension of Section~\ref{sec:framework} is set aside. Two
notions must be kept apart: a \emph{pure WSE} is a fixed
point of \eqref{eq:pure_wse} below, defined under pure deviations only;
a \emph{WSE on a pure profile} is a WSE of Definition~\ref{def:wse}
whose support happens to be pure. The former need not be the latter,
and on the worked example's game at $\alpha{=}2$ the two classes are disjoint.

\paragraph{The concept and the algorithm.}
Definition~\ref{def:wse} reads the same with pure deviations. A profile
$\hat a\in A$ is a \emph{pure WSE} if no single player can
raise $F_\alpha$ by switching to another pure action:
\begin{equation}
  F_\alpha(a_i',\,\hat a_{-i})\;\leq\;F_\alpha(\hat a)
  \qquad\text{for all }i\text{ and }a_i'\in A_i.
  \label{eq:pure_wse}
\end{equation}
Since pure deviations are a subset of mixed ones, a WSE on a pure
profile is a pure WSE; the converse fails (below). Existence
becomes trivial: the finite set $A$ contains a maximizer of $F_\alpha$,
which satisfies \eqref{eq:pure_wse} outright, where the mixed proof
(Proposition~\ref{prop:existence}) needed continuity and the extreme
value theorem. Restricting Algorithm~\ref{alg:lpbca} to pure profiles
turns the coordinate step into a vertex check,
\begin{equation}
  a_i^*\in\arg\max_{a_i\in A_i}F_\alpha(a_i,\,a_{-i}),
  \qquad
  \Delta F_i=F_\alpha(a_i^*,a_{-i})-F_\alpha(a),
  \label{eq:pure_step}
\end{equation}
the move accepted iff $\Delta F_i>\eps$. On the pure restriction of
the induced exact potential game $([n],\{\Delta(A_i)\},\{U_i\})$
(Theorem~\ref{thm:potential_equiv}) this is best-response dynamics under
the potential $\prem F_\alpha^0$ (equivalently
$\frac{\prem}{1-n\prem(\alpha-1)}F_\alpha$ up to an additive constant),
so each accepted update strictly raises the common potential.

Each accepted update raises $F_\alpha$ strictly, so no profile is
visited twice: on the finite set $A$ the walk ends within $|A|-1$
accepted moves, at a profile where no pure deviation improves
$F_\alpha$, which is \eqref{eq:pure_wse}. At $\eps>0$ the counting
argument of Theorem~\ref{thm:conv}(b) uses two facts: an accepted
update raises $F_\alpha$ by more than $\eps$, and the range of
$F_\alpha$ is at most $2\alpha\,nU_{\max}$. Neither involves mixing, so the
bound $K^*$ carries over verbatim and the output is a pure
$\eps$-WSE. From a pure Nash start the run does not lose welfare, by
the argument of Proposition~\ref{prop:welfare}: at a pure NE
$R(x_{NE})=0$, the run is monotone in $F_\alpha$ (and hence in $F_\alpha^0$
by~\eqref{eq:Fa_affine}), and $R(\hat a)\ge 0$
everywhere, whence $\SW(\hat a)\geq\SW(x_{NE})$ directly for every valid $\prem>0$.

The vertex check is cheap per step: at a pure profile the statistics
$\{c_i,\{d_{ij}\}_{j\neq i},k_i\}$ of Appendix~\ref{app:lp} are direct
payoff lookups, so the coordinate comparison requires only
polynomially many local payoff evaluations rather than the full joint
action table scan a mixed profile needs. Cheap per step does not mean cheap overall: finding a
pure WSE is PLS-complete (Theorem~\ref{thm:pls}), so the
restriction buys no tractability, and the $|A|-1$ walk bound is
exponential in $n$.

\paragraph{The restriction on the worked example.}
At $\alpha{=}2$ the restriction bites on the game of
Section~\ref{sec:demo3}: pure BlockAscent halts where the coordinate LP
would move, and a pure WSE need not be a WSE on a pure profile. From the Nash $(b,a)$, pure BlockAscent
follows Table~\ref{tab:demo3_traj} for two steps; the vertex check
then returns $c$, and the walk halts at $(c,c)$ with baseline $F_2^0{=}23$,
short of the interior coordinate maximum $24.5$ (Example~\ref{ex:exp2_lp}); all nine
pure starts, under player order $1,2$ and the stated update rule,
halt at this same profile, the game's unique pure WSE. Yet at $\alpha{=}2$ no pure profile is a WSE: the
maximizer of the $a$--$c$ edge is the interior mix $p=\Pr(c)=\tfrac14$
of Example~\ref{ex:exp2_lp}, which beats $(c,c)$ throughout
$\alpha>\tfrac43$. The boundary is exact, $(c,c)\in WSE_\alpha$ iff
$\alpha\leq\tfrac43$, and $\tfrac43$ lies inside the empirical band
$\alpha\approx1.1$--$1.5$ of Section~\ref{sec:framework}: at the
band's top $\alpha{=}1.5$ the vertex check certifies a profile one
coordinate LP step overturns. On a game whose coordinate maxima all
sit at vertices the restriction recovers the full theory:
the vertex check and the coordinate LP return the same move at every
step, and a pure WSE is a WSE on a pure profile.

\section{Protocol Proofs and Extensions}
\label{app:mixed_impl}

This appendix proves the incentive and potential-game guarantees of the
conditional subsidy protocol of Section~\ref{sec:framework}
(Lemma~\ref{lem:compliance} and Theorem~\ref{thm:potential_equiv}) and
analyzes two structural extensions: heterogeneous concave utility of money
and the $\alpha<1$ regime. We assume payoffs are publicly known, the
coordinator commits to rule~\eqref{eq:subsidy_protocol}, private action draws
$r_i\sim x_i$ are independent across players, and executed actions are
verifiable. (Comparisons with $k$-implementation and
correlated devices appear in Appendix~\ref{app:related_ext}.)

\subsection{Action compliance and potential equivalence}

First verify the nonnegativity bound behind~\eqref{eq:C_shift}. Given
any publicly computable payoff bounds $\underline{u}_i \le u_i(a) \le \overline{u}_i$
for all $i\in[n]$ and $a\in A$ (the tight bounds
$\underline{u}_i=\min_{a\in A} u_i(a)$ and
$\overline{u}_i=\max_{a\in A} u_i(a)$ for explicit tables, or uniform
bounds $\pm U_{\max}$ under $|u_i(a)|\le U_{\max}$), every
$x\in\mathcal{X}$ satisfies $\SW(x)\ge\sum_{i=1}^n\underline{u}_i$ and
$B(x)\le\sum_{i=1}^n\overline{u}_i$. Because
$F_\alpha^0(x)=\alpha\,\SW(x)-(\alpha-1)B(x)$ with $\alpha\ge 1$, the
shift constant~\eqref{eq:C_shift} satisfies
\begin{equation}
\label{eq:C_nonneg}
\begin{aligned}
F_\alpha^0(x) + C_\alpha
&= \alpha\Bigl(\SW(x)-\sum_{i=1}^n\underline{u}_i\Bigr)\\
&\quad + (\alpha-1)\Bigl(\sum_{i=1}^n\overline{u}_i - B(x)\Bigr)
\ge 0
\end{aligned}
\end{equation}
for every $x\in\mathcal{X}$, whence $F_\alpha^0(x)+C_\alpha+1\ge 1$
everywhere on $\mathcal{X}$.

\begin{proof}[Proof of Lemma~\ref{lem:compliance}]
Fix $\alpha\ge 1$, valid $\prem>0$ ($n\prem(\alpha-1)<1$), profile $x\in\mathcal{X}$, player~$i$,
and any private draw $r_i\in\mathrm{supp}(x_i)$. Under others'
compliance ($a_j=r_j\sim x_j$ independently for $j\neq i$), the opponents'
executed distribution conditional on $r_i$ is $x_{-i}$. Complying with
$a_i=r_i$ under rule~\eqref{eq:subsidy_protocol} yields expected payoff
\begin{equation}
\label{eq:ic_obey}
u_i(r_i,x_{-i}) + t_i(r_i,r_i;x)
= BR_i(x_{-i}) + \prem\bigl(F_\alpha^0(x)+C_\alpha+1\bigr),
\end{equation}
and taking expectation over $r_i\sim x_i$ yields player~$i$'s expected transfer
\begin{equation}
\label{eq:obedience_pay}
\E_{r_i\sim x_i}[t_i(r_i,r_i;x)]
= BR_i(x_{-i}) - u_i(x) + \prem\bigl(F_\alpha^0(x)+C_\alpha+1\bigr).
\end{equation}
Summing~\eqref{eq:obedience_pay} across $i=1,\ldots,n$ directly yields
the total expected subsidy~\eqref{eq:S},
$S(x)=R(x)+n\prem(F_\alpha^0(x)+C_\alpha+1)\ge n\prem>0$ (which converges to
$R(x)$ as $\prem\to 0^+$), and substituting~\eqref{eq:S} into
$F_\alpha(x)=\SW(x)-(\alpha-1)S(x)$ directly implies the affine
identity~\eqref{eq:Fa_affine}:
\begin{align*}
F_\alpha(x)
&=\SW(x)-(\alpha-1)\bigl[R(x)+n\prem\bigl(F_\alpha^0(x)+C_\alpha+1\bigr)\bigr] \\
&= F_\alpha^0(x)-n\prem(\alpha-1)\bigl(F_\alpha^0(x)+C_\alpha+1\bigr) \\
&= \bigl(1-n\prem(\alpha-1)\bigr)F_\alpha^0(x)-n\prem(\alpha-1)(C_\alpha+1).
\end{align*}
Any action $a_i'\neq r_i$ forfeits the payment ($t_i(r_i,a_i';x)=0$) and
yields $u_i(a_i',x_{-i})\le BR_i(x_{-i})$. By~\eqref{eq:C_nonneg},
compliance strictly beats $a_i'$ by at least
$\prem(F_\alpha^0(x)+C_\alpha+1)\ge \prem>0$.
Consequently, any randomized deviation rule
$\phi_i:\mathrm{supp}(x_i)\to\Delta(A_i)$ assigning positive probability
to $\{a_i'\neq r_i\}$ strictly loses expected payoff relative to compliance.
(As noted in Section~\ref{sec:framework}, this is Bayesian Nash equilibrium
implementation, not dominant-strategy or unique implementation: other
execution equilibria such as mutual defection in the Prisoner's Dilemma may
coexist.) Without subsidies, compliance after every $r_i\in\mathrm{supp}(x_i)$
is optimal iff every action in $\mathrm{supp}(x_i)$ already attains
$BR_i(x_{-i})$, i.e.\ iff $x\in NE(G)$.
\end{proof}

\begin{proof}[Proof of Theorem~\ref{thm:potential_equiv}]
Under action compliance, summing over $r_i\sim x_i$
in~\eqref{eq:ic_obey} gives player~$i$'s expected strategy-choice payoff:
\begin{equation*}
U_i(x) = BR_i(x_{-i}) + \prem\bigl(F_\alpha^0(x)+C_\alpha+1\bigr).
\end{equation*}
Since $BR_i(x_{-i})$ depends only on $x_{-i}$, for every unilateral
deviation $x_i'\in\Delta(A_i)$ we have, by~\eqref{eq:Fa_affine} and
$1-n\prem(\alpha-1)>0$,
\begin{equation*}
\begin{aligned}
&U_i(x_i',x_{-i}) - U_i(x_i,x_{-i})\\
&\quad= \prem\bigl[F_\alpha^0(x_i',x_{-i})-F_\alpha^0(x_i,x_{-i})\bigr] \\
&\quad= \frac{\prem}{1-n\prem(\alpha-1)}\bigl[F_\alpha(x_i',x_{-i})-F_\alpha(x_i,x_{-i})\bigr].
\end{aligned}
\end{equation*}
Thus $([n],\{\Delta(A_i)\},\{U_i\})$ is an exact potential game over
$\mathcal{X}=\prod_i\Delta(A_i)$ with potential $\prem F_\alpha^0$
(equivalently $\frac{\prem}{1-n\prem(\alpha-1)}F_\alpha$ up to an additive
constant). Hence
$x^*\in WSE_\alpha(G)$ iff $x^*$ is a pure-strategy Nash equilibrium of
$([n],\{\Delta(A_i)\},\{U_i\})$, and $x^*$ is an $\eps$-WSE iff it is a
$\bigl(\frac{\prem}{1-n\prem(\alpha-1)}\eps\bigr)$-NE of this potential game.
\end{proof}

\subsection{Heterogeneous concave utility of money}
\label{app:concave_money}

Suppose player~$i$'s payoff with monetary transfer $t_i\ge 0$ is
$\widetilde{u}_i(a,t_i)=u_i(a)+h_i(t_i)$, where each $h_i:[0,\infty)\to[0,\overline{h}_i)$
is strictly increasing, concave, and normalized by $h_i(0)=0$ (heterogeneous
diminishing marginal utility of money). Using a small utility-unit
compliance margin $\bar{\prem}>0$ (distinct from the quasilinear bonus
scale $\prem$) and assuming $g_i(r_i,x_{-i})+\bar{\prem}\in\mathrm{ran}(h_i)$
for all $r_i\in A_i$ and $x_{-i}$ (where
$g_i(r_i,x_{-i}):=BR_i(x_{-i})-u_i(r_i,x_{-i})\ge 0$), the minimal dollar
payment delivering strict compliance margin $\bar{\prem}$ for $a_i=r_i$ after $r_i$ is
\begin{equation*}
t_i^{\min}(r_i;x) = h_i^{-1}\bigl(g_i(r_i,x_{-i}) + \bar{\prem}\bigr).
\end{equation*}
Because $h_i$ is strictly increasing and concave, $h_i^{-1}$ is strictly
increasing and convex on $[0,\overline{h}_i)$. Fix player~$k$ and $x_{-k}$.
Player~$k$'s own expected payment
$\sum_{r_k}x_k(r_k)\,h_k^{-1}(g_k(r_k,x_{-k})+\bar{\prem})$ is linear in $x_k$.
For every opponent $j\neq k$ and action $r_j\in A_j$, $x_k\mapsto g_j(r_j,x_{-j})
=BR_j(x_{-j})-u_j(r_j,x_{-j})$ is convex in $x_k$ (Lemma~\ref{lem:block});
composing a convex function with the nondecreasing convex function $h_j^{-1}$
preserves convexity, so $x_k\mapsto t_j^{\min}(r_j;x)$ is convex in $x_k$.
Hence total expected dollar outlay
$S(x)=\sum_i\E_{r_i\sim x_i}[t_i^{\min}(r_i;x)]$ remains block convex, and
$F_\alpha(x)=\SW(x)-(\alpha-1)S(x)$ remains \emph{block concave} for all
$\alpha\ge 1$.

Three structural caveats separate this setting from the quasilinear baseline:
(i)~the coordinate step becomes a nonlinear convex program rather than
LP~\eqref{eq:lp}, so the polynomial-bit LP guarantees of
Theorem~\ref{thm:conv} require nonlinear convex tolerances;
(ii)~equal-weight tax cancellation $(\alpha-1)S$ reflects dollar budget
cost relative to utility welfare rather than player-varying marginal
utilities $h_i'(t_i)$; and
(iii)~inserting an endogenous bonus $\bar{\prem}(F_\alpha^0+C_\alpha+1)$ inside
$h_i^{-1}$ couples $g_i$ and $F_\alpha^0$ nonlinearly, breaking the additive
exact potential equivalence of Theorem~\ref{thm:potential_equiv}.

\subsection{The \texorpdfstring{$\alpha < 1$}{alpha < 1} regime}
\label{app:alpha_lt1}

The restriction $\alpha\ge 1$ in the main paper reflects standard public-finance
shadow costs (MCPF $\ge 1$, Section~\ref{sec:framework}), not a breakdown
of equilibrium existence. With total exploitability
$R(x)=B(x)-\SW(x)\ge 0$, both $R(x)$ and the $\prem\to 0^+$ baseline
$F_\alpha^0(x)=\SW(x)+(1-\alpha)R(x)$ remain continuous and bounded
on the compact set $\mathcal{X}$. Moreover, redefining
$C_\alpha:=-\sum_{i=1}^n\underline{u}_i$ for $\alpha<1$ (distinct from~\eqref{eq:C_shift}) ensures
$F_\alpha^0(x)+C_\alpha\ge \SW(x)-\sum_{i=1}^n\underline{u}_i\ge 0$ for every $\alpha<1$, so
$F_\alpha^0(x)+C_\alpha+1\ge 1$, rule~\eqref{eq:subsidy_protocol} preserves strict compliance for all
$\prem>0$, and the affine identity~\eqref{eq:Fa_affine}
retains strictly positive slope $1-n\prem(\alpha-1)=1+n\prem(1-\alpha)>1>0$ for
every $\prem>0$ (no upper bound on $\prem$ is needed when $\alpha<1$).
Hence both $S(x)$ and $F_\alpha(x)$ remain continuous and bounded on
$\mathcal{X}$, so a global maximizer (and hence WSE) still exists for
every $\alpha<1$. (Unbounded objectives arise only if
transfers are unconstrained free variables rather than minimal
incentive-compatible payments, while aggregate inflationary effects lie
outside a partial-equilibrium game.) Structurally, however, $\alpha<1$
reverses curvature: $F_\alpha^0$ (and hence $F_\alpha$) places a positive
weight $+(1-\alpha)>0$ on the block-convex exploitability $R(x)$, turning
$F_\alpha$ \emph{block convex} in each $x_i$. Maximizing $F_\alpha$
therefore rewards artificial exploitability rather than penalizing it,
and each coordinate maximum shifts from LP~\eqref{eq:lp} to pure-action
vertices.

\end{document}